\documentclass[12pt]{article}

\usepackage[margin=1in]{geometry}

\usepackage{titlesec}

\titleformat{\section}
  {\normalfont\large\bfseries}
  {\thesection}{1em}{}

\titleformat{\subsection}
  {\normalfont\normalsize\bfseries}
  {\thesubsection}{1em}{}

\usepackage{setspace}
\usepackage{graphicx}
\usepackage{float}
\usepackage{booktabs}
\usepackage{threeparttable}
\usepackage{multirow}
\usepackage[table]{xcolor}
\usepackage{array}
\newcolumntype{R}[1]{>{\raggedleft\arraybackslash}p{#1}}

\usepackage{amsmath}
\usepackage{amsthm}
\usepackage{newtxtext}
\usepackage{newtxmath}

\newtheorem{theorem}{Theorem}
\newtheorem{proposition}{Proposition}
\newtheorem{corollary}{Corollary}
\newtheorem{lemma}{Lemma}

\newtheorem{assumption}{Assumption}

\usepackage{enumitem}
\usepackage[colorinlistoftodos]{todonotes}

\usepackage{natbib}

\usepackage[hang,flushmargin]{footmisc}

\newcommand{\runinhead}[1]{%
  \par\noindent{\normalfont\normalsize\bfseries #1}\enspace
}

\usepackage{titling}
\pretitle{\begin{center}\Large\bfseries}
\posttitle{\par\end{center}\vspace{-0.6em}}
\preauthor{\begin{center}\large}
\postauthor{\par\end{center}\vspace{-0.6em}}
\predate{\begin{center}\large}
\postdate{\par\end{center}\vspace{-1.0em}}

\usepackage[hypertexnames=false,colorlinks=true,linkcolor=blue,citecolor=blue,urlcolor=blue]{hyperref}

\title{Factor-Augmented Local Projections with External Instruments
\thanks{
I am grateful to Daniel J. Lewis, Raffaella Giacomini, and Morten O. Ravn for their guidance and support throughout this project. I thank Wei Cui, Ben Deaner, Stephen Hansen, Franck Portier, Martin Weidner, and Andrei Zeleneev for helpful discussions and feedback. I also thank my colleagues and seminar participants at UCL, as well as participants at IAAE 2026 and ESEM 2026, for their comments and suggestions. All errors are my own.
}}

\author{
Zhan Shi\thanks{Email: zhan.shi.22@ucl.ac.uk} \\
University College London
}

\date{December 21, 2026}

\begin{document}
\maketitle

\begin{abstract}
\small
\setstretch{1.15}

This paper studies factor-augmented local projections with external instruments (FA-LP-IV) in a dynamic factor model in which the outcome, the policy variable, and the controls are all measured with error. The two-step FA-LP-IV estimator, based on principal components and two-stage least squares, is consistent and asymptotically normal, unaffected in the limit by factor estimation error. Relative to standard LP-IV, factor augmentation weakens the exogeneity condition required for identification, makes the heteroskedasticity-robust standard error sufficient for valid inference without lag augmentation while improving efficiency, and increases effective instrument strength. These results hold even when the LP-IV controls, if measured without error, carry the same information as the factors and thus go beyond the usual informational motivation for factor augmentation. Monte Carlo simulations demonstrate these advantages at a realistic sample size. In an empirical application, factor augmentation shortens confidence intervals for the price-level response to monetary policy shocks by 21\%--38\% relative to LP-IV, whereas adding more observable controls to LP-IV further widens its confidence intervals and substantially weakens the instrument.

\vspace{0.5em}\noindent


\end{abstract}

\newpage
\section{Introduction}

Local projections (LPs; \citealp{jorda2005}) have become a popular tool for estimating impulse response functions (IRFs) because of their simplicity, flexibility, and robustness to misspecification \citep{MoPQW2026}. Their use has grown further as narrative, high-frequency identification (HFI), and natural language processing methods have made direct measures of structural shocks widely available \citep[e.g.,][]{ad2024,dm2026}.\footnote{Narrative measures include \cite{rr2004} and \cite{ramey2011}; high-frequency measures include \cite{gk2015}, \cite{ns2018_info}, and \cite{jk2020}. Applications now extend well beyond monetary policy; see, for example, \cite{bk2026}.} Because these measures capture the true shock only with error, \cite{mr2013} and \cite{sw2018} argue that they are better used as instruments, which motivates LPs with external instruments (LP-IV). Yet such instruments are rarely exogenous unconditionally: HFI monetary policy surprises, for example, are predictable from information available before the announcement \citep{mr2021,bs2023,bs2023reassessment}. Researchers therefore condition on increasingly rich sets of controls,\footnote{\cite{Angrist2018} emphasize that LPs identify causal effects only under unconfoundedness, which, like conditional exogeneity of the instrument, becomes more plausible as the conditioning set grows richer.} but short macroeconomic samples limit how many controls LP-IV can include.

Factor models provide a way to accommodate high-dimensional covariates. In addition to the well-known informational advantage, factors address a measurement problem \citep{BBE2005,fg2010}. Concepts such as economic activity or the price level correspond to no single series, and each series measures them with error: industrial production and real GDP, for instance, are both imperfect measures of output. Factors extracted from a large data set average out such series-specific noise.\footnote{Unlike sparse methods such as the LASSO, factor models allow many series to contribute modestly, consistent with the limited empirical support for sparsity in macroeconomic data \citep{glp2021}; they also forecast well relative to other penalized regressions \citep{pmds2022}.} Accordingly, \cite{sw2018} suggest using lagged factors as controls in LP-IV, and \cite{abt2016} augment LPs with factors to estimate the effects of monetary and credit policy shocks in the UK.\footnote{\cite{abt2016} introduced factor-augmented local projections (FALP), which they originally estimated by OLS. In their 2024 revision, they also use IV with identification through heteroskedasticity as a robustness check.} \cite{sw2018} argue that doing so makes instrument validity more plausible and may reduce standard errors, addressing a key weakness of LPs relative to vector autoregressions (VARs) in finite samples \citep{lpw2024,mpew2025}. These benefits, however, have not been examined formally, and the case for them rests mainly on information. Two questions therefore remain open in the literature, both in theory and for practitioners. First, is factor-augmented LP-IV (FA-LP-IV) valid when the factors must be estimated: does it identify the dynamic causal effect, and how should inference be conducted? Second, does recovering the conditioning state through factors, rather than proxying it with noisy observables, improve identification and estimation precision even when the two carry the same information, and, if so, are these gains large enough to matter in practice?

To answer these questions, this paper studies factor-augmented LP-IV in a dynamic factor model in which the outcome, the policy variable, and the controls are all measured with error. Estimation follows a simple two-step procedure: factors are first extracted from a large panel by principal component analysis (PCA) and then included as controls in an LP estimated by two-stage least squares (2SLS). I show that the FA-LP-IV estimator is consistent and asymptotically normal as $N,T\rightarrow\infty$ with $\sqrt{T}/N\rightarrow 0$.\footnote{This regime, adopted from \cite{BaiNg2006}, requires the cross-section to be large relative to the square root of the sample length. The result extends \cite{BaiNg2006} to a setting in which the regressor of interest is endogenous and in which the outcome and policy variables belong to the panel from which the factors are extracted, and are therefore also measured with error.} First-step estimation error thus does not affect the limiting distribution. This matters in practice because researchers can treat estimated factors as observed controls, without correcting standard errors for generated regressors.

I next compare FA-LP-IV with LP-IV using noisy controls. As discussed earlier, factor augmentation is usually preferable because of its ability to capture more information and to average out noise, while the former has been widely recognized \citep[e.g.,][]{BBE2005,sw2018}. So this paper sheds light on the measurement problem. Throughout, I assume that the LP-IV controls, if measured without error, would span the same space as the true factors, so that every difference between them arises from the noise.\footnote{This informational equivalence condition is formalized in Assumption~\ref{as: informational equivalence} and discussed in Section~\ref{sec: FA-LP vs LP}. In practice, factors summarize far more series than any LP-IV specification includes, so this comparison understates the advantages of factor augmentation.} In other words, this paper aims to answer whether factor augmentation remains preferable if LP-IV is able to include every relevant covariate despite being measured with error, possibly all observables used to extract factors in FA-LP-IV.

FA-LP-IV has three advantages relative to LP-IV with controls measured with error. First, it identifies the dynamic causal effect under weaker exogeneity conditions on the instrument. When the number of factors is known and sufficient lags are included, the factors constitute the true conditioning set, spanning all variation in the outcome and policy variables driven by past structural shocks. Therefore, the lag exogeneity of the instrument is no longer needed. In contrast, noisy controls absorb only part of the variation driven by past shocks, so the LP-IV regression error retains a combination of past structural shocks and of the measurement errors in the controls. Consequently, an instrument contaminated by past shocks is correlated with this error, and LP-IV generically fails to identify the dynamic causal effect. Given the evidence that HFI monetary policy surprises are predictable, this failure is an important concern in empirical work.

Second, factor augmentation simplifies inference and improves estimation precision. Although the FA-LP-IV regression error is serially correlated at horizons $h\geq1$, the IV scores are serially uncorrelated if the past-shock contamination in the instrument can be eliminated by factors, since the residualized regression error contains neither the contemporaneous target shock nor any past structural shock. Eicker--Huber--White (EHW) heteroskedasticity-robust standard errors therefore deliver correct asymptotic coverage. This result parallels \cite{mp2021}, with the factors playing the role of lag augmentation. By contrast, EHW confidence intervals for LP-IV have incorrect coverage when the instrument is contaminated by past shocks except for the knife-edge case. Because noisy controls need not span the relevant past-shock components, the residualized instrument can remain correlated with the LP-IV regression error. In that case, the LP-IV estimator is inconsistent. Its confidence intervals are then centered at the wrong value and mechanically fail to achieve correct coverage. Even under the stronger assumption that the instrument is free of past-shock contamination, so that LP-IV is consistent, EHW inference can remain invalid since the past shocks left in the LP-IV regression error by the noisy controls make the IV scores serially correlated.

Although I find that augmenting LP-IV with the first $h$ lags of the instrument restores the validity of inference using EHW heteroskedasticity-robust standard errors, the FA-LP-IV estimator is asymptotically more efficient than the instrument-augmented LP-IV (aLP-IV) estimator whenever the measurement errors in the outcome and policy variables are unpredictable from past information.\footnote{A direct comparison with LP-IV without instrument augmentation is challenging. Its asymptotic variance is a long-run variance whose autocovariance terms may be negative and partly offset a larger contemporaneous variance, so no general ranking is established theoretically. Section~\ref{sec: simulations} therefore compares the two numerically in an empirically calibrated simulation study.} This gain complements existing approaches that improve the efficiency of LP estimators through smoothness restrictions \citep{bb2019}, generalized least squares \citep{lusompa2023}, Bayesian methods \citep{fmr2025,hmp2025}, averaging over subsets of controls \citep{VDB2026}, or combining LPs with VARs \citep{chen2026,nb2026}. Factor augmentation instead recovers the conditioning set more accurately compared to noisy observables, offering a distinct route to more precise LP estimates.

Third, factor augmentation increases the effective instrument strength. Under weak-instrument asymptotics, in which the first-stage coefficient is local to zero, FA-LP-IV with estimated factors has a larger concentration parameter than LP-IV given linearly unpredictable measurement error in policy variables. Noisy controls leave part of the predictable variation in the policy variable unexplained, which inflates the first-stage residual variance. Factors remove this variation without diluting the identifying signal of the instrument. The gain is valuable because instruments in macroeconomic applications are often weak \citep{ass2019,lm2026}. Moreover, if the measurement errors in the outcome and policy variables follow autoregressive processes \citep{sw2016,lpw2024}, adding lags of these two variables as controls in FA-LP-IV preserves the efficiency gain and the stronger identification from factor augmentation without requiring the measurement errors to be unpredictable.

Monte Carlo simulations show that these advantages are quantitatively important at realistic sample sizes. Following \cite{lpw2024}, I simulate from an empirically calibrated dynamic factor model and estimate the response of inflation to a monetary policy shock. When the instrument is contaminated by past structural shocks, relative to LP-IV with noisy controls, factor augmentation reduces the absolute bias at every reported horizon and raises the coverage of confidence intervals (CIs). It also makes the estimator more precise, lowering the standard deviation by 21\%--25\% and the root mean squared error (RMSE) by 23\%--31\%. These gains are robust to selecting the number of factors through various information criteria of \cite{BaiNg2002} and to moderate deviations from the true number of factors. Moreover, FA-LP-IV delivers the most balanced performance among high-dimensional alternatives, including random subspace LPs \citep{VDB2026}, post-LASSO, and one-covariate-at-a-time multiple testing (OCMT) \citep{CKP2018}.

In an empirical application, I use FA-LP-IV to estimate the effects of a monetary policy shock on output, prices, and credit spreads, instrumenting the policy rate with HFI monetary policy surprises. The benchmark LP-IV specification follows \cite{gk2015} in its choice of controls and lags. Factor augmentation shortens the CIs for the response of prices by 21\%--38\% across horizons. These efficiency gains are economically consequential, not merely statistical. Under LP-IV, the responses of industrial production and the consumer price index (CPI) are statistically insignificant at almost all horizons, even at the 68\% confidence level. Under FA-LP-IV, the CPI declines significantly between 8 and 20 months after a contractionary shock. Importantly, these advantages cannot be replicated by simply expanding the set of controls in LP-IV. The additional controls bring in more noise than information: the LP-IV CIs widen further, and the first-stage $F$-statistics drop to only 5--7 at long horizons, below the conventional weak-instrument threshold.

The remainder of the paper is organized as follows. Section~\ref{sec: FA-LP} introduces FA-LP-IV, the two-step estimation procedure, and its asymptotic theory. Section~\ref{sec: FA-LP vs LP} compares FA-LP-IV with LP-IV in terms of identification, inference, efficiency, and instrument strength. Section~\ref{sec: simulations} presents the simulation evidence, and Section~\ref{sec: applications} applies FA-LP-IV to the effects of monetary policy. Section~\ref{sec: conclusions} concludes.

Henceforth, $\otimes$ denotes the Kronecker product, $\|\cdot\|$ the Euclidean norm for vectors and the Frobenius norm for matrices, $\operatorname{plim}$ the probability limit, $\overset{p}{\rightarrow}$ convergence in probability, $\overset{d}{\rightarrow}$ convergence in distribution, and $\mathcal{P}(a_t|b_t)$ the linear projection of $a_t$ onto $b_t$.

\section{Factor-Augmented Local Projection with External Instruments}\label{sec: FA-LP}

\subsection{Model}

Suppose that one observes a large panel of time series with a factor structure,
\begin{equation}\label{eq: DFM measure}
    X_t = \Lambda f_t + v_t,
\end{equation}
where $X_t$ is an $N \times 1$ vector of observables at time $t$, $f_t$ is an $N_f \times 1$ vector of unobserved common factors, and $v_t$ is an $N \times 1$ vector of mean-zero measurement errors in $X_t$. The cross-sectional dimension $N$ is allowed to grow with the sample size $T$.

In the literature, $v_t$ is often referred to as the idiosyncratic component, comprising measurement error and series-specific variation. When the impact of aggregate structural shocks is the focus, as in this paper, everything other than the common components can be viewed as measurement error. For example, a researcher may care about how inflation responds to a monetary policy shock, not about variation specific to the federal funds rate. When series-specific variation is itself of interest, e.g. sectoral shocks \citep{FoersterSarteWatson2011,Atalay2017} or idiosyncratic volatility in asset returns \citep{AHXZ2006,HKLV2016}, the term idiosyncratic component should be more appropriate.

\begin{assumption}\label{as: factor dynamics}
    The factor process is covariance stationary and admits a finite-order VAR($p$) representation
    \begin{equation}
    \label{eq: factor dynamics}
        f_t = \sum_{l=1}^p C_l f_{t-l} + G \epsilon_t,
    \end{equation}
    where $\det(I_{N_f}-\sum_{l=1}^{p}C_lz^l)\neq0$ for all $|z|\leq1$, $G$ is nonsingular, $\mathbb{E}[\epsilon_{i,t}\mid\{\epsilon_{j,s}\}_{(j,s)\neq(i,t)}]=0$ for all $i=1,\dots,N_f$ and $t$, $\mathbb{E}[\epsilon_t\epsilon_t']=\Sigma_{\epsilon\epsilon}$ is positive definite, and $\{\epsilon_t\}$ is independent of $\{v_t\}$.
\end{assumption}

Equations \eqref{eq: DFM measure} and \eqref{eq: factor dynamics} constitute a dynamic factor model (DFM); see \cite{sw2016} for a comprehensive discussion. The DFM is a natural description of macroeconomic data. First, a small number of factors fits a large panel of macroeconomic series well.\footnote{In the 207-series U.S.\ panel of \cite{sw2016}, eight factors explain 81\% of the variation in GDP growth and 93\% of the variation in nonfarm employment growth, although neither series is used to estimate the factors. \cite{acd2020} find that a single dominant shock accounts for most business-cycle comovement among macroeconomic aggregates.} Second, this structure is consistent with dynamic equilibrium macroeconomic theories.\footnote{The solution of a linearized dynamic stochastic general equilibrium (DSGE) model is a state-space model in which a few state variables, driven by a few structural shocks, govern all observables, each measured with error \citep{bg2006,cj2022}.} The matrix $G$ determines how the structural shocks $\epsilon_t$ affect the latent factors and, through them, the observed series. 

The structural shocks are assumed to be mean independent of all past, future, and other contemporaneous shocks. Analogously to \cite{mp2021}, this assumption allows for some forms of conditional heteroskedasticity and holds trivially when $\epsilon_t$ is i.i.d. with mutually independent, mean-zero components, although it is stronger than the usual martingale difference assumption. The finite-order VAR in \eqref{eq: factor dynamics} can be relaxed to an infinite-order (Wold) representation under additional conditions and, more generally, to any model in which finitely many factor lags span the component of the outcome and policy variables driven by past structural shocks.

The factor-augmented local projection (FA-LP) is
\begin{equation}\label{eq: true_FA-LP}
    y_{t+h} = \beta_h x_t + \alpha_h' F_t + e_{t+h},
\end{equation}
where $y_t$ and $x_t$ are the scalar outcome and policy variables, both of which are elements of $X_t$ and thus have measurement errors $v_{y,t}$ and $v_{x,t}$, $F_t = (f_{t-1}', \dots, f_{t-p}')'$ is an $N_F \times 1$ vector with $N_F = pN_f$, and $e_{t+h}$ is the error term. The parameter of interest, $\beta_h$, is the impulse response of $y$ to $x$ at a fixed horizon $h$.

Directly regressing $y_{t+h}$ on $x_t$ while controlling for the factors $F_t$ may be problematic because $x_t$ is endogenous. Specifically, $y_{t+h}$ and $x_t$ are simultaneously determined by some structural shocks at time $t$ that are contained in the error $e_{t+h}$, and $x_t$ is measured with error. This paper therefore considers using an external instrument $z_t$ that is correlated with the shock of interest $\epsilon_{1,t}$. Let $\epsilon_{-1,t}$ denote the vector of structural shocks other than $\epsilon_{1,t}$. Throughout the paper, I focus on the case of a single policy variable and a scalar instrument, as in the majority of papers, so that the model is just identified. Following \cite{sw2018}, I adopt the unit-effect normalization, under which a one-unit increase in $\epsilon_{1,t}$ raises $x_t$ by one unit on impact. Let $\tilde{z}_{F,t} = z_t - \mathcal{P}(z_t|F_t)$ and $\sigma_1^2=\mathbb{E}[\epsilon_{1,t}^2]$.

\begin{assumption}\label{as: IV in FA-LP-IV}
    The instrument satisfies:
    \begin{enumerate}
[
label=(\roman*),
leftmargin=*,
itemsep=0.8em,
topsep=0em,
parsep=0pt
]
    \item $\mathbb{E}[\tilde{z}_{F,t}\epsilon_{1,t}] = \kappa \neq 0$ \, (relevance);
    \item $\mathbb{E}[\tilde{z}_{F,t}\epsilon_{-1,t}] = 0$ \, (contemporaneous exogeneity);
    \item $\mathbb{E}[\tilde{z}_{F,t}\epsilon_{t+j}] = 0$ for $j=1,\dots,h$ \, (lead exogeneity);
    \item $\mathbb{E}[\tilde{z}_{F,t}v_{x,t}] = 0$ and $\mathbb{E}[\tilde{z}_{F,t}v_{y,t+h}] = 0$ \, (measurement error exogeneity).
    \end{enumerate}
\end{assumption}

Assumption \ref{as: IV in FA-LP-IV} is more general than the conditions typically imposed on LP-IV in two respects. First, the instrument can be contaminated by any past structural shock, not only by lags of the target shock, which is the case discussed in \cite{sw2018} and simulated by \cite{lpw2024}.\footnote{\cite{sw2018} note that the instrument of \cite{gk2015} is likely correlated with both $\epsilon_{1,t}$ and $\epsilon_{1,t-1}$, and recommend controlling for lags of the instrument. \cite{lpw2024} in their simulations specify $z_t = \rho_z z_{t-1} + \epsilon_{1,t} + \nu_t$, where $\nu_t$ is noise.} This weaker assumption is consistent with the empirical evidence. For example, \cite{bs2023} show that HFI monetary policy surprises are predictable from lagged macroeconomic and financial data, most notably stock returns over the preceding months, which points to contamination by past non-monetary shocks. 

Second, the factors $F_t$ need not eliminate this contamination. Although the residualized instrument is allowed to be correlated with past shocks, lag exogeneity ($\mathbb{E}[\tilde{z}_{F,t}\epsilon_{t-l}]=0$ for $l>0$) is not necessary for identification in FA-LP-IV because, under Assumption~\ref{as: factor dynamics}, $F_t$ spans the component of $y_{t+h}-\beta_hx_t$ driven by past structural shocks. Additionally, this assumption could be further relaxed to allow the instrument to load on other contemporaneous shocks by imposing timing restrictions.\footnote{In that case, $p$ lags of $f_t$ are no longer sufficient controls; additional factors that span the relevant contemporaneous shocks are required. In practice, one can extract them from a group of slow-moving series, as discussed in \cite{BBE2005} and \cite{sw2016}.} Exogeneity conditions on measurement errors are also needed due to the presence of measurement error in the outcome and the policy variable.

\subsection{Estimation: A Simple Two-Step Procedure}

Stacking observations, equation \eqref{eq: DFM measure} can be written as $X = f \Lambda' + v$, where $X = (X_1,\dots,X_T)'$ is the $T \times N$ data matrix, $f = (f_1, \ldots, f_T)'$ is the $T \times N_f$ matrix of factors, $\Lambda = (\lambda_1, \ldots, \lambda_N)'$ is the $N \times N_f$ matrix of factor loadings, and $v$ is the $T \times N$ matrix of idiosyncratic components.

FA-LP-IV is estimated in two steps. In the first step, the factor estimates solve
\begin{equation}\label{eq: PCA procedure}
    \min_{f_1,\ldots,f_T,\,\Lambda}\; \frac{1}{NT}\sum_{t=1}^{T}(X_t - \Lambda f_t)'(X_t - \Lambda f_t)
    \quad \text{subject to} \quad \frac{f'f}{T} = I_{N_f}.
\end{equation}
The normalization, $f'f/T = I_{N_f}$, follows \cite{BaiNg2002,BaiNg2006}. In fact, $\Lambda'\Lambda/N=I_{N_f}$ could also be used because both normalizations yield estimated factors that span the same space; see \cite{BaiNg2002} for a detailed discussion. Particularly, since FA-LP-IV uses the factors only as controls, the choice of normalization does not affect the FA-LP-IV estimator of the impulse response $\beta_h$. Under the normalization in equation \eqref{eq: PCA procedure}, the estimated factor matrix $\hat{f}=(\hat{f}_1,\ldots,\hat{f}_T)'$ equals $\sqrt{T}$ times the eigenvectors of $(NT)^{-1}XX'$ associated with its $N_f$ largest eigenvalues, and the estimated loadings are $\hat{\Lambda}=T^{-1}X'\hat{f}$.

In the second step, the estimated factors replace the latent factors in equation \eqref{eq: true_FA-LP}:
\begin{equation}\label{eq: FA-LP}
    y_{t+h} = \beta_h x_t + \alpha_{F,h}' \hat{F}_t + e_{t+h}^{FA},
\end{equation}
where $\hat{F}_t = (\hat{f}_{t-1}', \dots, \hat{f}_{t-p}')'$, $\alpha_{F,h}' = \alpha_h'H_F^{-1}$ and $e_{t+h}^{FA}$ is the error term. The FA-LP-IV estimator $\hat{\beta}_{h,IV}^{FA}$ is the 2SLS estimator of $\beta_h$ in equation \eqref{eq: FA-LP}, with $z_t$ instrumenting $x_t$.

\subsection{Consistency and Asymptotic Normality of the FA-LP-IV Estimator}

To study the asymptotic behavior of the FA-LP-IV estimator, I impose the regularity conditions in Assumption \ref{as: IV Regression}, which retain an approximate factor model that permits weak cross-sectional and serial dependence in the measurement errors. For brevity, the full statement of Assumption \ref{as: IV Regression} is given in Appendix \ref{apx: additional assumptions}. The first four parts of this assumption closely follow \cite{BaiNg2006} with two main differences. One is that this paper takes the factor loadings to be deterministic, instead of allowing for stochastic loadings, so that the target impulse response $\beta_h$ is fixed. Another is an additional restriction on measurement errors in the outcome and policy variables. This paper allows $x_t$ and $y_t$ to be in the large panel $X_t$ from which the factors are extracted. In fact, there is little reason to exclude them in most macroeconomic studies. When factors are used to span the space of aggregate structural shocks, series such as the CPI and the federal funds rate are among the most informative about the macroeconomic state. But this case is not covered by \cite{BaiNg2006}. They assume regressors and the regression error are independent of measurement errors, which cannot be satisfied due to the presence of measurement error in $x_t$. The last part of Assumption \ref{as: IV Regression} adapts the regression condition of \cite{BaiNg2006} to the IV setting.

Let $\hat{V}$ be the $N_f \times N_f$ diagonal matrix of the $N_f$ largest eigenvalues of $(NT)^{-1} XX'$, and define the rotation matrices $H = \hat{V}^{-1} (NT)^{-1}(\hat{f}'f)(\Lambda'\Lambda)$ and $H_F = I_p \otimes H$. Let $m_t=(x_t,F_t')'$ and $D_t=(z_t,F_t')'$ collect the regressors and instruments in equation \eqref{eq: true_FA-LP}, with cross-moment matrix $\Sigma_{mD} = \operatorname{plim} T^{-1}\sum_{t=1}^{T}m_tD_t'$ and long-run variance $\Omega_{De,h}$ of $D_te_{t+h}$ (both defined formally in Assumption~\ref{as: IV Regression}). Let $\hat{\psi}_{IV} = (\hat{\beta}_{h,IV}^{FA}, \hat{\alpha}_{F,h}')'$ denote the 2SLS estimator of $\psi = (\beta_h, \alpha_h'H_{F}^{-1})'$.

\begin{theorem}\label{theorem: Consistency and Asymptotic Normality of FA-LP-IV estimator}
    Under Assumptions \ref{as: factor dynamics}, \ref{as: IV in FA-LP-IV} and \ref{as: IV Regression}, as $N,T\rightarrow\infty$ with $\sqrt{T}/N \rightarrow 0$,
    \begin{equation}\label{eq: Consistency and Asymptotic Normality of FA-LP-IV estimator}
         \sqrt{T}(\hat{\psi}_{IV} - \psi) \overset{d}{\rightarrow} \mathcal{N}(0, \Sigma_{\psi}^{IV}),
    \end{equation}
    where $\Sigma_{\psi}^{IV} = {\Phi_0'}^{-1} \Sigma_{Dm}^{-1} \Omega_{De,h} \Sigma_{mD}^{-1} \Phi_0^{-1}$, $\Phi_0 = \operatorname{diag}(1,I_p \otimes V^{-1}Q\Sigma_{\Lambda})$, $V = \operatorname{plim}\, \hat{V}$, $Q = \operatorname{plim}\, T^{-1}\hat{f}'f$, and $\Sigma_{\Lambda}=\lim_{N\rightarrow\infty}N^{-1}\Lambda'\Lambda$.
\end{theorem}

\begin{proof}
    See Appendix \ref{apx: proof of theorem Consistency and Asymptotic Normality of FA-LP-IV estimator}.
\end{proof}

Theorem \ref{theorem: Consistency and Asymptotic Normality of FA-LP-IV estimator} shows that first-step estimation error is asymptotically negligible: the limiting distribution of $\hat{\beta}_{h,IV}^{FA}$ is the same as if the factors were observed.\footnote{The first diagonal entry of $\Sigma_{\psi}^{IV}$ equals $[\Sigma_{Dm}^{-1}\Omega_{De,h}\Sigma_{mD}^{-1}]_{11}$, the asymptotic variance of the oracle FA-LP-IV estimator that uses the true factors $F_t$.} The two-step procedure therefore requires no adjustment of standard errors for generated regressors.\footnote{The rotation affects only the coefficients on the factors. Since the factors are identified only up to rotation, $\hat{\alpha}_{F,h}'-\alpha_h'H_F^{-1}\overset{p}{\rightarrow}0$.} The result is also useful beyond LPs. In structural equations estimated by IV, such as the Phillips curve, \cite{lm2024} show that informative controls improve estimation; Theorem \ref{theorem: Consistency and Asymptotic Normality of FA-LP-IV estimator} suggests that factors estimated from a large panel can serve as such controls without selecting among many individual series.

\section{Advantages of Factor Augmentation: FA-LP-IV versus LP-IV}\label{sec: FA-LP vs LP}

The standard LP-IV is given by
\begin{equation}\label{eq: LP}
    y_{t+h} = \beta_h^{LP} x_t + \gamma_w' w_t + e_{t+h}^{LP},
\end{equation}
where $w_t$ is an $N_w \times 1$ vector of observed controls with coefficients $\gamma_w$,\footnote{In applications, $w_t$ typically contains lags of $y_t$, $x_t$, and other macroeconomic aggregates, and may also include variables that are contemporaneously correlated with $x_t$.} and $e_{t+h}^{LP}$ is the error term. As in FA-LP-IV, $\beta_h$ is estimated by 2SLS with $z_t$ as the instrument for $x_t$.

A direct comparison between FA-LP-IV and LP-IV would conflate two distinct channels. The first is information. Short samples limit how many controls LP-IV can include, whereas factors extracted from a large panel typically summarize more information than any feasible set of observables. The second channel, which is the focus of this paper, is measurement. Observed controls measure the underlying macroeconomic state with error, while factors average this error out. To isolate the second channel, this paper compares FA-LP-IV with an LP-IV benchmark whose controls, if measured without error, are informationally equivalent to the factors.

\begin{assumption}\label{as: informational equivalence}
    Suppose Assumption \ref{as: factor dynamics} holds. Let $s_t=\bar{S}X_t$ be a fixed-dimensional subset of $X_t$, where $\bar{S}$ is a selection matrix, and let $w_t = (s_{t-1}', \dots, s_{t-p}')'$, with true values $w_t^* = w_t - v_{w,t} = (I_p \otimes \bar{S}\Lambda)F_t$ where $v_{w,t}$ stacks the corresponding measurement errors. The selection satisfies
    \begin{equation}\label{eq: informational equivalence}
        \operatorname{rank}(\bar{S} \Lambda) = N_f.
    \end{equation}
\end{assumption}

Assumption \ref{as: informational equivalence} ensures that the error-free controls $w_t^*$ span the same linear space as the lagged factors $F_t$.\footnote{Since $w_t^* = (I_p \otimes \bar{S}\Lambda)F_t$ and $\bar{S}\Lambda$ has full column rank, $w_t^*$ and $F_t$ span the same linear space. In particular, $\alpha_h'F_t=\gamma'w_t^*$ for some coefficient vector $\gamma$, so that, absent measurement error, LP-IV and FA-LP-IV would condition on the same information.} This condition requires only that $s_t$ contain at least $N_f$ series with linearly independent loadings, and for any given $N$, the rank condition holds trivially when $s_t$ includes all $N$ series. In the absence of measurement error, FA-LP-IV and LP-IV therefore condition on the same information, and every difference between them stems from measurement error in $w_t$. In fact, this assumption is conservative. Because, in practice, factors extracted from large datasets are able to summarize far more series than LP-IV can include so the advantages of FA-LP-IV illustrated in this paper would be even more pronounced.\footnote{Allowing the factors to carry more information would strengthen, rather than weaken, the results below. For example, if the observed controls omit a factor that drives both the outcome and the instrument, LP-IV leaves its effect in the regression error, which makes lag exogeneity more likely to fail and inflates the variance of the estimator. FA-LP-IV controls for that factor directly.}

\subsection{Weaker Exogeneity Requirements for IV}

Because of measurement error, even the oracle selection of controls in Assumption \ref{as: informational equivalence} generally cannot span the same linear space as the true factors. As a consequence, FA-LP-IV identifies $\beta_h$ under weaker exogeneity conditions on the instrument than LP-IV. Let $\tilde{z}_{w,t}$, $\tilde{x}_{w,t}$, and $\tilde{e}_{t+h}^{LP}$ denote the residuals from projecting $z_t$, $x_t$, and $e_{t+h}^{LP}$ on $w_t$, respectively. By Assumption \ref{as: informational equivalence}, $\alpha_h'F_t=\gamma'w_t^*$.

\begin{proposition}\label{ps: weaker exogeneity requirement for IV}
    Suppose Assumptions \ref{as: IV in FA-LP-IV} and \ref{as: informational equivalence} hold, and $\mathbb{E}[\tilde{x}_{w,t}\tilde{z}_{w,t}]\neq 0$.
    \begin{equation}
        \beta_h^{LP} = \beta_h 
        \quad \textit{if and only if} \quad 
        \mathbb{E}\Bigl[(v_{y,t+h}-\beta_hv_{x,t}+\gamma'w_t^*)\tilde{z}_{w,t}\Bigr]=0.
    \end{equation}
\end{proposition}

\begin{proof}
    See Appendix \ref{apx: proof of proposition weaker exogeneity requirement for IV}.
\end{proof}

Proposition~\ref{ps: weaker exogeneity requirement for IV} implies that LP-IV with noisy controls requires additional exogeneity conditions for identification than FA-LP-IV when the instrument is contaminated by past structural shocks. Specifically, since $w_t^*$ is a linear combination of $\{\epsilon_{t-1},\epsilon_{t-2},\dots\}$, LP-IV generally requires lag exogeneity, $\mathbb{E}[\tilde{z}_{w,t}\epsilon_{t-l}]=0$ for $l>0$. Moreover, projecting $z_t$ on $w_t$ introduces the measurement error $v_{w,t}$ into $\tilde{z}_{w,t}$, so exogeneity with respect to measurement errors generally requires additional orthogonality restrictions between $(v_{y,t+h},v_{x,t})$ and $v_{w,t}$. Identification can still hold in the knife-edge case in which violations of these restrictions exactly offset each other.

\runinhead{Example.} To illustrate, consider the instrument
\begin{equation}\label{eq: IV representation in general}
    z_t = \kappa_e \epsilon_{1,t} + g(\epsilon_{t-1},\epsilon_{t-2},\dots) + \eta_t^z,
\end{equation}
where $\kappa_e\neq0$, $g(\cdot)$ is a function of past structural shocks, and $\{\eta_t^z\}$ is a mean-zero i.i.d.\ process independent of $\{(\epsilon_t',v_t')'\}$.

Under Assumption \ref{as: factor dynamics}, this instrument satisfies Assumption \ref{as: IV in FA-LP-IV} with $\kappa=\kappa_e\sigma_1^2$, even when $F_t$ does not span $g(\cdot)$. With noisy controls, $g(\cdot)-\mathcal{P}(g(\cdot)|w_t)$ can remain correlated with past shocks and with $v_{w,t}$. By Proposition~\ref{ps: weaker exogeneity requirement for IV}, the following conditions are sufficient for LP-IV to identify $\beta_h$.

\begin{assumption}\label{as: IV in LP-IV}
    The instrument satisfies:
    \begin{enumerate}
[
label=(\roman*),
leftmargin=*,
itemsep=0.8em,
topsep=0em,
parsep=0pt
]
    \item $\mathbb{E}[\tilde{z}_{w,t}\epsilon_{1,t}] = \kappa \neq 0$ \, (relevance);
    \item $\mathbb{E}[\tilde{z}_{w,t}\epsilon_{-1,t}] = 0$ \, (contemporaneous exogeneity);
    \item $\mathbb{E}[\tilde{z}_{w,t}\epsilon_{t+j}] = 0$ for $j=1,\dots,h$ \, (lead exogeneity);
    \item $\mathbb{E}[\tilde{z}_{w,t}\epsilon_{t-l}] = 0$ for $l>0$ \, (lag exogeneity);
    \item $\mathbb{E}[\tilde{z}_{w,t}v_{x,t}] = 0$ and $\mathbb{E}[\tilde{z}_{w,t}v_{y,t+h}] = 0$ \, (measurement error exogeneity).
    \end{enumerate}
\end{assumption}

It is worth noting that $\mathbb{E}[v_{y,t+h}v_{w,t}]=0$ and $\mathbb{E}[v_{x,t}v_{w,t}]=0$ are sufficient for part (v) of Assumption \ref{as: IV in LP-IV}, whereas FA-LP-IV imposes neither restriction under Assumption \ref{as: factor dynamics}.

\subsection{Valid Heteroskedasticity-Robust Inference and Efficiency Gains}

In addition to weaker exogeneity conditions for identification, FA-LP-IV offers two advantages for inference: valid heteroskedasticity-robust inference and efficiency improvement. By Proposition \ref{ps: weaker exogeneity requirement for IV}, LP-IV is generically inconsistent when the instrument is contaminated by past structural shocks, so its confidence intervals are centered at the wrong value and have incorrect asymptotic coverage. Rather than relying on this mechanical failure, this paper goes further and considers the case most favorable to LP-IV by imposing the following assumption, in which the instrument is free of such contamination and both estimators are consistent and asymptotically normal.

\begin{assumption}\label{as: IV restrict}
    The instrument satisfies:
    \begin{enumerate}[label=(\roman*),leftmargin=*,itemsep=0.2em,topsep=0pt]
        \item $\mathbb{E}[\tilde{z}_{F,t}\epsilon_{1,t}]=\kappa\neq0$ and
              $\mathbb{E}\bigl[\tilde{z}_{F,t}\mid\{\epsilon_{j,s}\}_{(j,s)\neq(1,t)},\{v_s\}_s,\{\tilde{z}_{F,s}\}_{s\neq t}\bigr]=0$;
        \item $\mathcal{P}(z_t|F_t)=0$.
    \end{enumerate}
\end{assumption}

Part (i) of Assumption~\ref{as: IV restrict} strengthens the orthogonality conditions in Assumption~\ref{as: IV in FA-LP-IV} to mean independence, and also restricts that $\tilde{z}_{F,t}$ is serially uncorrelated. Part (ii) gives $z_t=\tilde{z}_{F,t}$. Since $w_t$ depends only on past shocks and measurement errors, part (i) then implies $\mathcal{P}(z_t|w_t)=0$. Hence
\begin{equation}\label{eq: residualized IV}
    \tilde{z}_{w,t}=\tilde{z}_{F,t}=z_t,
\end{equation}
and Assumption~\ref{as: IV in LP-IV} also holds, including the lag exogeneity condition. In the example in equation \eqref{eq: IV representation in general}, taking expectations conditional on past shocks in part (i) gives $g(\cdot)=\mathcal{P}(z_t|F_t)$ almost surely. Thus FA-LP-IV allows a nonzero past-shock component whenever $F_t$ linearly spans it. Imposing part (ii) for LP-IV implies $g(\cdot)=0$.

The Eicker--Huber--White (EHW) heteroskedasticity-robust standard errors for $\hat{\beta}_{h,IV}^{FA}$ and $\hat{\beta}_{h,IV}^{LP}$ are
\begin{align}
    \widehat{\operatorname{se}}_{\operatorname{EHW}}(\hat{\beta}_{h,IV}^{FA})
    &=
    \frac{\bigl[\sum_{t=1}^{T-h}(\hat{\tilde{z}}_{F,t}\hat{\tilde{e}}_{t+h}^{FA})^2\bigr]^{1/2}}
    {\bigl|\sum_{t=1}^{T-h}\hat{\tilde{z}}_{F,t}\hat{\tilde{x}}_{F,t}\bigr|},
    \label{eq: FA-LP-IV EHW standard error} \\
    \widehat{\operatorname{se}}_{\operatorname{EHW}}(\hat{\beta}_{h,IV}^{LP})
    &=
    \frac{\bigl[\sum_{t=1}^{T-h}(\hat{\tilde{z}}_{w,t}\hat{\tilde{e}}_{t+h}^{LP})^2\bigr]^{1/2}}
    {\bigl|\sum_{t=1}^{T-h}\hat{\tilde{z}}_{w,t}\hat{\tilde{x}}_{w,t}\bigr|},
    \label{eq: LP-IV EHW standard error}
\end{align}
where $\hat{\tilde{z}}_{F,t}$ and $\hat{\tilde{x}}_{F,t}$ are the residuals from regressing $z_t$ and $x_t$ on $\hat{F}_t$, $\hat{\tilde{e}}_{t+h}^{FA}$ is the FA-LP-IV residual, and $\hat{\tilde{z}}_{w,t}$, $\hat{\tilde{x}}_{w,t}$, and $\hat{\tilde{e}}_{t+h}^{LP}$ are defined analogously with $w_t$ in place of $\hat{F}_t$. Their population counterparts are $\tilde{z}_{F,t}$, $\tilde{x}_{F,t}=x_t-\mathcal{P}(x_t|F_t)$, and $\tilde{e}_{t+h}^{FA}$, and analogously for LP-IV. 

For $\tau\in(0,1)$, the corresponding $1-\tau$ confidence intervals are
\begin{align}
    \hat{C}_{IV}^{FA}(h,\tau)
    &=
    \Bigl[\hat{\beta}_{h,IV}^{FA}-c_{1-\tau/2}\,\widehat{\operatorname{se}}_{\operatorname{EHW}}(\hat{\beta}_{h,IV}^{FA}),\;
          \hat{\beta}_{h,IV}^{FA}+c_{1-\tau/2}\,\widehat{\operatorname{se}}_{\operatorname{EHW}}(\hat{\beta}_{h,IV}^{FA})\Bigr],
    \label{eq: FA-LP-IV EHW confidence interval} \\
    \hat{C}_{IV}^{LP}(h,\tau)
    &=
    \Bigl[\hat{\beta}_{h,IV}^{LP}-c_{1-\tau/2}\,\widehat{\operatorname{se}}_{\operatorname{EHW}}(\hat{\beta}_{h,IV}^{LP}),\;
          \hat{\beta}_{h,IV}^{LP}+c_{1-\tau/2}\,\widehat{\operatorname{se}}_{\operatorname{EHW}}(\hat{\beta}_{h,IV}^{LP})\Bigr],
    \label{eq: LP-IV EHW confidence interval}
\end{align}
where $c_{1-\tau/2}$ is the $(1-\tau/2)$ quantile of the standard normal distribution.

\begin{proposition}\label{ps: valid EHW inference IV}
Suppose Assumptions \ref{as: factor dynamics}, part (i) of \ref{as: IV restrict} and \ref{as: IV Regression} hold. As $N,T\rightarrow\infty$ with $\sqrt{T}/N\rightarrow0$,
\begin{equation}\label{eq: FA-LP-IV EHW coverage}
    \mathbb{P}\left(
        \beta_h\in\hat{C}_{IV}^{FA}(h,\tau)
    \right)
    \rightarrow 1-\tau.
\end{equation}
However, even if in addition Assumptions \ref{as: informational equivalence}, part (ii) of \ref{as: IV restrict} and \ref{as: LP-IV Regression} hold, as $T \rightarrow \infty$,
\begin{equation}\label{eq: LP-IV EHW coverage}
    \mathbb{P}\left(
        \beta_h\in\hat{C}_{IV}^{LP}(h,\tau)
    \right)
    \rightarrow 1-\tau_h,
\end{equation}
where $\tau_h \neq \tau$ for $h \geq 1$ if
$
    \sum_{l=1}^{h}
    \operatorname{Cov}\left(
        \tilde{z}_{w,t}\tilde{e}_{t+h}^{LP},
        \tilde{z}_{w,t-l}\tilde{e}_{t+h-l}^{LP}
    \right)
    \neq0
$.
\end{proposition}

\begin{proof}
    See Appendix \ref{apx: proof of proposition valid EHW inference IV}.
\end{proof}

Proposition \ref{ps: valid EHW inference IV} shows that EHW standard errors deliver correct asymptotic coverage for FA-LP-IV even when the regression errors are serially correlated at horizons $h\geq1$. Under part (i) of Assumption~\ref{as: IV restrict}, the IV scores $\tilde{z}_{F,t}\tilde{e}_{t+h}^{FA}$ are serially uncorrelated at all positive lags. The logic parallels \cite{mp2021}, with the lagged factors playing the role of the additional lags.

Even when LP-IV is consistent under the additional assumptions in Proposition \ref{ps: valid EHW inference IV}, noisy controls can leave past structural shocks in the regression error.\footnote{Assumption~\ref{as: LP-IV Regression} is the LP-IV analog of Assumption~\ref{as: IV Regression}, with $w_t$ in place of $F_t$. See Appendix~\ref{apx: additional assumptions}.} The LP-IV scores can therefore be serially correlated up to lag $h$, and EHW coverage is incorrect if these autocovariances have a nonzero sum.\footnote{At $h=0$, EHW standard errors are valid for both estimators.} Heteroskedasticity- and autocorrelation-robust (HAR) inference allows for this correlation but requires a bandwidth for long-run variance estimation. \cite{llsw2018} provide practical recommendations, but I show that a simpler remedy avoids this choice: augmenting the LP-IV controls with the first $h$ lags of the instrument. Intuitively, the autocovariance of the LP-IV scores at lag $l\leq h$ arises because the regression error is correlated with the lagged instrument $z_{t-l}$, and controlling for $z_{t-l}$ removes this correlation.

Let $w_t^a=(w_t',z_{t-1},\dots,z_{t-h})'$, and let $\hat{\beta}_{h,IV}^{aLP}$ and $e_{t+h}^{aLP}$ denote the estimator and the error term of the instrument-augmented LP-IV (aLP-IV), which replaces $w_t$ with $w_t^a$ in equation \eqref{eq: LP}. The EHW standard error and the corresponding $1-\tau$ confidence interval are
\begin{align}
    \widehat{\operatorname{se}}_{\operatorname{EHW}}(\hat{\beta}_{h,IV}^{aLP})
    &=
    \frac{\bigl[\sum_{t=1}^{T-h}(\hat{\tilde{z}}_{w^a,t}\hat{\tilde{e}}_{t+h}^{aLP})^2\bigr]^{1/2}}
    {\bigl|\sum_{t=1}^{T-h}\hat{\tilde{z}}_{w^a,t}\hat{\tilde{x}}_{w^a,t}\bigr|},
    \label{eq: aLP-IV EHW standard error} \\
    \hat{C}_{IV}^{aLP}(h,\tau)
    &=
    \Bigl[\hat{\beta}_{h,IV}^{aLP}-c_{1-\tau/2}\,\widehat{\operatorname{se}}_{\operatorname{EHW}}(\hat{\beta}_{h,IV}^{aLP}),\;
          \hat{\beta}_{h,IV}^{aLP}+c_{1-\tau/2}\,\widehat{\operatorname{se}}_{\operatorname{EHW}}(\hat{\beta}_{h,IV}^{aLP})\Bigr],
    \label{eq: aLP-IV EHW confidence interval}
\end{align}
where $\hat{\tilde{z}}_{w^a,t}$, $\hat{\tilde{x}}_{w^a,t}$, and $\hat{\tilde{e}}_{t+h}^{aLP}$ are defined analogously to their LP-IV counterparts, with $w_t^a$ in place of $w_t$.

\begin{corollary}\label{corollary: valid EHW inference aLP-IV}
Suppose Assumptions \ref{as: informational equivalence} and \ref{as: IV restrict} hold, and Assumption \ref{as: LP-IV Regression} holds with $w_t^a$ and $e_{t+h}^{aLP}$ in place of $w_t$ and $e_{t+h}^{LP}$. In addition, assume $\mathbb{E}[z_t\epsilon_{1,t}\mid\{\epsilon_{j,s}\}_{(j,s)\neq(1,t)},\{v_s\}_s,\{z_s\}_{s\neq t}]=\kappa$. As $T \rightarrow \infty$,
\begin{equation}\label{eq: aLP-IV EHW coverage}
    \mathbb{P}\left(
        \beta_h\in\hat{C}_{IV}^{aLP}(h,\tau)
    \right)
    \rightarrow 1-\tau.
\end{equation}
\end{corollary}

\begin{proof}
    See Appendix \ref{apx: proof of corollary: valid EHW inference aLP-IV}.
\end{proof}

The additional moment condition in Corollary~\ref{corollary: valid EHW inference aLP-IV} requires the conditional covariance between $z_t$ and $\epsilon_{1,t}$ to be constant given all other structural shocks, all measurement errors and instruments at all other dates. In the example in equation \eqref{eq: IV representation in general} with $g(\cdot)=0$, this condition reduces to conditional homoskedasticity of the target shock, $\mathbb{E}[\epsilon_{1,t}^2\mid\{\epsilon_{j,s}\}_{(j,s)\neq(1,t)}]=\sigma_1^2$. While instrument augmentation makes EHW inference valid for LP-IV, FA-LP-IV can be asymptotically more efficient than aLP-IV when measurement errors are unpredictable, as the following corollary shows. Let $\operatorname{aVar}(\cdot)$ denote the asymptotic variance.

\begin{corollary}\label{corollary: efficieny gains of FA-LP relative to aLP-IV}
    Suppose Assumptions \ref{as: informational equivalence}, \ref{as: IV restrict}, and \ref{as: IV Regression} hold, and Assumption \ref{as: LP-IV Regression} holds with $w_t^a$ and $e_{t+h}^{aLP}$ in place of $w_t$ and $e_{t+h}^{LP}$. In addition, assume $\mathbb{E}[(z_t\epsilon_{1,t}, \, z_t^2)'\mid\{\epsilon_{j,s}\}_{(j,s)\neq(1,t)},\{v_s\}_s,\{z_s\}_{s\neq t}]=(\kappa, \, \mathbb{E}[z_t^2])'$. As $N,T\rightarrow\infty$ with $\sqrt{T}/N\rightarrow0$,
    \begin{equation}
        \operatorname{aVar}(\hat{\beta}_{h,IV}^{FA})\leq\operatorname{aVar}(\hat{\beta}_{h,IV}^{aLP})
    \end{equation}
    if and only if
    \begin{equation}\label{eq: iff condition for efficiency gains of FA-LP-IV than aLP_IV}
        \mathbb{E}[(\gamma'w_t^*)^2]-\mathbb{E}\bigl[\{\mathcal{P}(y_{t+h}-\beta_hx_t|w_t^a)\}^2\bigr]\geq0.
    \end{equation}
    In particular, if $v_{y,t+h}$ and $v_{x,t}$ are linearly unpredictable from $w_t^a$, condition \eqref{eq: iff condition for efficiency gains of FA-LP-IV than aLP_IV} always holds, and the inequality is strict if and only if $\gamma'w_t^*\neq\mathcal{P}(\gamma'w_t^*|w_t^a)$.
\end{corollary}

\begin{proof}
    See Appendix \ref{apx: proof of corollary: efficieny gains of FA-LP relative to aLP-IV}.
\end{proof}

Corollary~\ref{corollary: efficieny gains of FA-LP relative to aLP-IV} gives a necessary and sufficient condition for $\hat{\beta}_{h,IV}^{FA}$ to be asymptotically at least as efficient as $\hat{\beta}_{h,IV}^{aLP}$.\footnote{Corollary~\ref{corollary: efficieny gains of FA-LP relative to aLP-IV} additionally requires the conditional variance of $z_t$ to be constant given the same variables as in Corollary~\ref{corollary: valid EHW inference aLP-IV}. In the example in equation \eqref{eq: IV representation in general} with $g(\cdot)=0$, both moment conditions follow from the same conditional homoskedasticity condition on the target shock, $\mathbb{E}[\epsilon_{1,t}^2\mid\{\epsilon_{j,s}\}_{(j,s)\neq(1,t)}]=\sigma_1^2$.} The condition holds whenever the measurement errors in $y_{t+h}$ and $x_t$ are linearly unpredictable from $w_t^a$. Additionally, since the controls $w_t$ are measured with error, $\gamma'w_t^*$ generically differs from $\mathcal{P}(\gamma'w_t^*|w_t^a)$, so the efficiency gain of FA-LP-IV over aLP-IV is strict. It is worth noting that linear unpredictability of $v_{y,t+h}$ and $v_{x,t}$ is sufficient but not necessary for this gain. When these measurement errors are persistent \citep{sw2016,lpw2024}, the efficiency gain can be retained by adding lags of $x_t$ and $y_t$ as controls in FA-LP-IV, as discussed in Section \ref{subsec: Extension: Observables in FA-LP-IV as Additional Controls}.

The direct comparison with LP-IV without instrument lags is complicated, even when $v_{y,t+h}$ and $v_{x,t}$ are linearly unpredictable from past information. The long-run variance of $\hat{\beta}_{h,IV}^{LP}$ includes the autocovariances of the scores up to lag $h$, and these may sum to a negative value that partly offsets the larger contemporaneous variance. A smaller contemporaneous variance therefore need not imply a smaller asymptotic variance, so replacing noisy controls with estimated factors need not reduce the asymptotic variance of LP-IV with HAR inference. Nevertheless, I assess this comparison in the empirically calibrated Monte Carlo simulations of Section \ref{sec: simulations}.

\subsection{Stronger Identification}

In finite samples, ratio-based estimators such as 2SLS can perform poorly when instruments are weak \citep{ass2019}.\footnote{With weak instruments, the finite-sample distribution of 2SLS can be poorly approximated by the normal distribution, making conventional confidence intervals unreliable \citep{ns1990}. \cite{sw2000} extend weak-identification asymptotics to GMM and develop robust tests, whose confidence sets can be wide. Implications for impulse response estimators have received less attention; \cite{lm2026} study weak-instrument bias in impulse response estimators and propose a test based on the first-stage $F$-statistic.} This concern is especially relevant in macroeconomic applications, where samples are short, plausibly exogenous variation in aggregate variables is limited, and instruments are often only weakly correlated with the endogenous variable \citep{lm2026}.

Factor augmentation also helps in this setting. Replacing noisy controls with estimated factors can strengthen identification, as measured by the conventional concentration parameter \citep{ss1997,sy2005}.\footnote{The concentration parameter measures, in a statistical sense, how far the denominator of the 2SLS estimator is from zero. It equals zero when the instrument is irrelevant, and conventional asymptotic approximations become accurate as it grows large.} To capture weak identification in large samples, this paper considers the local-to-zero sequence $\pi=C_r/\sqrt{T}$ for a constant $0<C_r<\infty$, where $\pi=\mathbb{E}[x_tz_t]/\mathbb{E}[z_t^2]$ denotes the population first-stage coefficient. Let $x$, $Z$, $\hat{F}$ and $W$ stack $x_t$, $z_t$, $\hat{F}_t'$ and $w_t'$, and let $M_B=I_T-B(B'B)^{-1}B'$ for a matrix $B$ of full column rank. The first stages of FA-LP-IV and LP-IV are
\begin{align}
    x_t &= \pi z_t + \theta_{\hat{F}}'\hat{F}_t + \xi_{\hat{F},t},
    \label{eq: 1st stage for FA-LP-IV} \\
    x_t &= \pi z_t + \theta_W'w_t + \xi_{w,t},
    \label{eq: 1st stage for LP-IV}
\end{align}
where $\theta_{\hat{F}}=(\hat{F}'\hat{F})^{-1}\hat{F}'(x-\pi Z)$, $\theta_W=(W'W)^{-1}W'(x-\pi Z)$, and the residualized first-stage errors are $\tilde{\xi}_{\hat{F}}=M_{\hat{F}}(x-\pi Z)$ and $\tilde{\xi}_w=M_W(x-\pi Z)$. The concentration parameters of FA-LP-IV and LP-IV are
\begin{align}
    \mu_{\hat{F}}^2 &= \frac{\pi^2\tilde{Z}_{\hat{F}}'\tilde{Z}_{\hat{F}}}{\sigma_{\tilde{\xi}_{\hat{F}}}^2},
    \label{eq: concentration parameter FA-LP-IV} \\
    \mu_w^2 &= \frac{\pi^2\tilde{Z}_w'\tilde{Z}_w}{\sigma_{\tilde{\xi}_w}^2},
    \label{eq: concentration parameter LP-IV}
\end{align}
where $\tilde{Z}_{\hat{F}}=M_{\hat{F}}Z$, $\tilde{Z}_w=M_WZ$, $\sigma_{\tilde{\xi}_{\hat{F}}}^2=\tilde{\xi}_{\hat{F}}'\tilde{\xi}_{\hat{F}}/T$, and $\sigma_{\tilde{\xi}_w}^2=\tilde{\xi}_w'\tilde{\xi}_w/T$. Because $M_{\hat{F}}$ depends on $\hat{F}$ only through its column space, $\mu_{\hat{F}}^2$ is invariant to any rotation of the estimated factors. Recall from Assumption \ref{as: LP-IV Regression} that $m_{w,t}=(x_t,w_t')'$, $D_{w,t}=(z_t,w_t')'$ and their cross-moment matrix $\Sigma_{m_wD_w} = \operatorname{plim} T^{-1}\sum_{t=1}^{T}m_{w,t}D_{w,t}'$.

\begin{proposition}\label{proposition: stronger identification of FA-LP-IV than LP-IV}
    Suppose Assumptions \ref{as: informational equivalence}, \ref{as: IV restrict}, \ref{as: IV Regression}, and \ref{as: LP-IV Regression} hold along the local-to-zero sequence $\pi=C_r/\sqrt{T}$, allowing $\kappa$ in Assumption~\ref{as: IV restrict} to depend on $T$, and $\Sigma_{mD}$ and $\Sigma_{m_wD_w}$ to be singular in the limit. If in addition $v_{x,t}$ is linearly unpredictable from $w_t$, as $N,T\rightarrow\infty$ with $\sqrt{T}/N\rightarrow0$,
    \begin{equation}\label{eq: larger concentration parameter of FA-LP-IV than LP_IV}
        \operatorname{plim}\,\mu_{\hat{F}}^2\geq\operatorname{plim}\,\mu_w^2.
    \end{equation}
\end{proposition}

\begin{proof}
    See Appendix \ref{apx: proof of proposition: stronger identification of FA-LP-IV than LP-IV}.
\end{proof}

Proposition~\ref{proposition: stronger identification of FA-LP-IV than LP-IV} shows that FA-LP-IV with estimated factors has a weakly larger limiting concentration parameter than LP-IV if the measurement error in $x_t$ is linearly unpredictable from $w_t$. The two estimators share the same identifying signal because the instrument is orthogonal to both $F_t$ and $w_t$ by Assumption~\ref{as: IV restrict}. They differ only in the limiting variance of the residualized first-stage error. Whenever the noisy controls $w_t$ cannot fully capture the predictable component of $x_t$, $\mathcal{P}(x_t|F_t)$, part of it remains in the residualized first-stage error of LP-IV. Estimated factors consistently recover the factor space and remove this component, thereby reducing the first-stage error variance and strengthening identification.

This mechanism is closely related to \cite{lm2024}, who show that informative controls can raise the concentration parameter in SP-IV and suggest using lagged factors to exploit rich predictive information. Proposition \ref{proposition: stronger identification of FA-LP-IV than LP-IV} provides a formal justification for this choice in LP-IV when conventional controls are measured with error. Even when the error-free controls span the same space as the factors, recovering that space with factors can strengthen identification, and this gain is insensitive to factor estimation.

\subsection{Extension: Observables in FA-LP-IV as Additional Controls}
\label{subsec: Extension: Observables in FA-LP-IV as Additional Controls}

 The analysis thus far focused on FA-LP-IV specifications that include only lagged factors as controls, without including any observables. \cite{sw2018} suggest that including lagged values of the outcome $y_t$ and policy variable $x_t$ can reduce the variance of the regression error and thus improve estimator efficiency, particularly when $x_t$ and $y_t$ are highly persistent. 

Given the factor structure of observables, persistence of $x_t$ and $y_t$ may come from two sources, the common component and the measurement error. The former is already controlled in FA-LP-IV through $p$ lags of factors under Assumption \ref{as: factor dynamics}, while the latter is not. \cite{sw2016} state that measurement error could be serially correlated in general and specify an autoregressive process for it. Moreover, the calibration of \cite{lpw2024} shows the measurement error in the federal funds rate, the policy variable in their simulation studies, is highly persistent. The linear unpredictability conditions in Corollary~\ref{corollary: efficieny gains of FA-LP relative to aLP-IV} and Proposition~\ref{proposition: stronger identification of FA-LP-IV than LP-IV} may therefore fail.

By specifying dynamics of measurement error as in \cite{sw2016} and \cite{lpw2024}, this paper shows that one can include lags of the outcome and the policy variable in FA-LP-IV as additional controls to preserve the advantages of efficiency and effective strength of instrument without assuming linear unpredictability of measurement errors. The theoretical results are formally provided in Appendix \ref{apx: Auxiliary Lemmas and Additional Corollaries}.\footnote{Other theoretical results in this paper do not require unpredictability of measurement errors. That is, including additional observables as controls in FA-LP-IV does not affect the consistency and asymptotic normality of FA-LP-IV estimator, the weaker assumption for identification and valid heteroskedasticity-robust inference, under further regularity conditions that part \ref{as: BaiNg assumptions_reg} of Assumption \ref{as: IV Regression} holds for including these additional controls.}

\section{Simulations}\label{sec: simulations}

Following \cite{lpw2024}, I simulate data from a dynamic factor model (DFM) calibrated to the 207 quarterly U.S.\ macroeconomic series of \cite{sw2016}, spanning 1959Q1--2014Q4. The observables follow
\begin{equation}\label{eq: simulation factor structure}
    X_t=\Lambda f_t+v_t,
\end{equation}
where the $N_f=6$ factors follow a VAR(4),
\begin{equation}\label{eq: VAR(p_f)}
    f_t=\sum_{\ell=1}^{4}A_\ell f_{t-\ell}+G\epsilon_t,
    \qquad
    \epsilon_t\overset{\operatorname{i.i.d.}}{\sim}\mathcal{N}(0,I_{N_f}),
\end{equation}
estimated as a vector error correction model with cointegration rank two, and each idiosyncratic component follows an AR(4),
\begin{equation}\label{eq: AR(p_v)}
    v_{i,t}=\sum_{\ell=1}^{4}\rho_{i,\ell}v_{i,t-\ell}+\sigma_i\eta_{i,t},
    \qquad
    \eta_{i,t}\overset{\operatorname{i.i.d.}}{\sim}\mathcal{N}(0,1),
\end{equation}
with $\eta_{i,t}$ independent across series and of the structural shocks.\footnote{The non-stationary specification accommodates persistent variables in levels and cointegration among the factors. As in \cite{lpw2024}, the lag lengths are informed by the AIC, and the cointegration rank is selected by the Johansen maximum-eigenvalue test \citep{johansen1995}.} As in \cite{lpw2024}, the shock of interest $\epsilon_{1,t}$ is defined by the rotation of the structural shocks that maximizes the impact response of the federal funds rate to the first shock, while leaving the reduced-form residual covariance matrix unchanged.

The econometrician observes a noisy proxy for the shock of interest that is contaminated by past structural shocks:
\begin{equation}\label{eq: simulation instrument}
    z_t=\epsilon_{1,t}+c_1'\epsilon_{t-1}+c_2'\epsilon_{t-2}+\eta_t^z,
\end{equation}
where $\eta_t^z\overset{\operatorname{i.i.d.}}{\sim}\mathcal{N}(0,1)$ is independent of all structural shocks and idiosyncratic components.\footnote{I set $c_l=2^{-l}\operatorname{diag}(2,1,\dots,1)b$ for $l=1,2$, where $b\sim\mathcal{N}(0,I_{N_f})$ is drawn once and held fixed across replications. The contamination thus decays geometrically with the lag and loads more heavily on the past target shock.} These lagged shocks also influence the subsequent dynamics of the observables, creating a role for controls when isolating the response to the target shock of interest $\epsilon_{1,t}$.\footnote{Moreover, $\epsilon_{t-l}$ depends on $f_{t-l},\dots,f_{t-l-4}$, so the contamination does not lie in the linear span of the four factor lags used in FA-LP-IV.}

\subsection{Baseline Results: Performance at A Realistic Sample Size}

In the baseline experiment, the outcome $y_t$ is CPI inflation and the policy variable $x_t$ is the federal funds rate, so the target is the dynamic effect of monetary policy on inflation. FA-LP-IV includes four lags of inflation, federal funds rate and estimated factors as controls. The control variables in LP-IV follow common practice in the monetary policy literature: (1) industrial production and the unemployment rate for real activity; (2) the CPI and the real oil price for prices; (3) the federal funds rate; (4) the excess bond premium \citep{gk2015} and the S\&P 500 index for financial conditions; (5) Kilian's index of global real economic activity.

The sample size is $T=250$ quarters, comparable to postwar macroeconomic samples, and all results are based on $1{,}000$ Monte Carlo replications. Four methods are considered in the baseline experiment, including LP-IV, aLP-IV, FA-LP-IV and oracle FA-LP-IV at horizons $h=4,8,12,16,20$. Instead of using estimated factors, oracle FA-LP-IV includes true factors as controls. To evaluate the performance, the criteria are bias, standard deviation, and root mean squared error (RMSE); for inference, they are the coverage and average length of $95\%$ confidence intervals based on EHW and HAR standard errors.\footnote{RMSE $=\sqrt{\text{bias}^2+\text{std}^2}$ weights squared bias and variance equally. Researchers more concerned with bias can use alternative loss functions, as in \cite{lpw2024}. Since just-identified IV estimators need not possess finite-sample moments \citep{ak2024,lm2026}, the reported bias, standard deviation and RMSE are Monte Carlo summaries across replications and can be sensitive to extreme realizations. Nevertheless, the main finding is preserved using median bias.} Tables \ref{tab:baseline-estimation} and \ref{tab:baseline-inference} report the baseline results.

Table \ref{tab:baseline-estimation} shows that, when the instrument is contaminated by past structural shocks, FA-LP-IV estimates have smaller bias in magnitude than LP-IV estimates at every reported horizon. The bias reductions from factor augmentation are largest at $h=12$ and $h=16$, at $85.2\%$ and $79.5\%$. This pattern supports the mechanism underlying Proposition \ref{ps: weaker exogeneity requirement for IV}. Estimated factors capture the common variation associated with past shocks more effectively than the noisy observable controls in LP-IV. Controlling for this variation therefore reduces the correlation between the instrument and the LP regression error, so factor augmentation relaxes the lag-exogeneity restrictions needed for identification. Adding $h$ lags of the instrument also reduces the absolute bias at every horizon, but neither augmentation dominates: FA-LP-IV has smaller absolute bias at $h=8,12,16$, whereas aLP-IV performs better at $h=4,20$.

FA-LP-IV is also more precise than LP-IV. Quantitatively, it reduces the Monte Carlo standard deviation by $21.1\%$--$24.7\%$. Because these estimates are obtained by using estimated factors, the gains already account for the uncertainty from first-step factor extraction and removing such uncertainty yields further efficiency improvement. Together with the bias reductions, factor augmentation lowers the RMSE by $23.4\%$--$30.7\%$. Relative to aLP-IV, FA-LP-IV generally has lower dispersion and RMSE, although the differences are smaller and vary across horizons. FA-LP-IV thus shares with SLP \citep{bb2019}, BLP \citep{fmr2025}, RSLP \citep{VDB2026} and combining LPs with VARs \citep{chen2026,nb2026} the objective of improving the efficiency of LP estimators. Its gains, however, come from exploiting the factor structure to construct more informative controls within each horizon-specific regression.

Compared to using noisy controls in LP-IV, factor augmentation raises the first-stage $F$-statistic by approximately $12\%$--$13\%$ across horizons, indicating stronger conditional instrument relevance. By removing variation associated with past shocks while preserving the signal of the current target shock, estimated factors strengthen the relationship between the residualized instrument and the residualized policy variable. This is consistent with \cite{sw2018}, who emphasize that appropriate controls can improve first-stage relevance and precision, not only instrument validity. The usefulness of an external instrument therefore depends partly on the conditioning set, not solely on the properties of the instrument. Such improvements may be especially valuable when instrument relevance is limited, a possibility I examine in the empirical application. Higher first-stage $F$-statistics mitigate but do not eliminate weak-identification concerns, so weak-instrument tests and robust inference remain important in applications \citep{op2013,ass2019,dk2026}.

With EHW standard errors, FA-LP-IV delivers both higher coverage and shorter confidence intervals than LP-IV. Table \ref{tab:baseline-inference} shows that, relative to using noisy controls, factor augmentation raises coverage rates by $0.8$--$9.2$ percentage points and shortens the average confidence interval by $11.1\%$--$14.2\%$. When using HAR standard errors, the coverage rates in LP-IV increase significantly, while the improvements in aLP-IV and FA-LP-IV are marginal at most horizons. These findings are consistent with the theoretical results in this paper that the heteroskedasticity-robust standard error delivers better inference for aLP-IV and FA-LP-IV estimators compared to LP-IV. Adding lags of the instrument also substantially reduces the size distortion of LP-IV, although the resulting aLP-IV confidence intervals are wider than those of FA-LP-IV.

Nevertheless, coverage in FA-LP-IV remains below the nominal $95\%$ level at every horizon. Oracle FA-LP-IV using true factors yields similar coverage rates, suggesting that factor estimation error is not the main source of undercoverage. The baseline simulation design departs from the theoretical assumptions in two respects. The factors are nonstationary, and four factor lags do not span the past-shock component in equation \eqref{eq: simulation instrument}. As shown in Online Appendix \ref{online apx: additional simulation results}, replacing the cointegrated factor process with a stationary one while retaining the baseline instrument specification substantially improves EHW coverage in FA-LP-IV, which ranges from $94.5\%$ to $96.0\%$ at $T=250$. Undercoverage in LP-IV also disappears, but its EHW confidence intervals are approximately $32\%$--$36\%$ wider than those of FA-LP-IV across the reported horizons.

\begin{table}[!htbp]
    \centering
    \small
    \setlength{\tabcolsep}{2pt}
    \renewcommand{\arraystretch}{1.1}
    \begin{threeparttable}
        \caption{BASELINE: POINT ESTIMATES AND IV STRENGTH}
        \label{tab:baseline-estimation}
        \begin{tabular}{@{}lr*{7}{>{\centering\arraybackslash}p{1.6cm}}@{}}
            \toprule
            & & \multicolumn{4}{c}{Method} & \multicolumn{3}{c}{Diff Relative to LP-IV} \\
            \cmidrule(lr){3-6}\cmidrule(l){7-9}
            Statistic & $h$ & LP-IV & aLP-IV & FA-LP-IV & Oracle & aLP-IV & FA-LP-IV & Oracle \\
            \midrule
                        \multirow{5}{*}{Bias} & $4$ & $-0.13$ & $-0.07$ & $-0.07$ & $-0.07$ & $48.7\%$ & $43.8\%$ & $46.4\%$ \\
             & $8$  & $-0.14$ & $-0.08$ & $-0.06$ & $-0.06$ & $41.8\%$ & $55.1\%$ & $59.2\%$ \\
             & $12$ & $-0.09$ & $-0.05$ & $-0.01$ & $-0.02$ & $46.4\%$ & $85.2\%$ & $81.3\%$ \\
             & $16$ & $-0.06$ & $-0.02$ & $0.01$  & $0.00$  & $62.0\%$ & $79.5\%$ & $99.7\%$ \\
             & $20$ & $-0.04$ & $0.00$  & $0.03$  & $0.02$  & $94.9\%$ & $5.2\%$  & $42.3\%$ \\
            \addlinespace[0.6em]
            \multirow{5}{*}{Std.} & $4$ & $0.19$ & $0.15$ & $0.15$ & $0.13$ & $21.2\%$ & $22.7\%$ & $32.2\%$ \\
             & $8$  & $0.21$ & $0.16$ & $0.17$ & $0.14$ & $21.5\%$ & $21.1\%$ & $33.3\%$ \\
             & $12$ & $0.22$ & $0.17$ & $0.16$ & $0.14$ & $22.2\%$ & $24.7\%$ & $35.4\%$ \\
             & $16$ & $0.23$ & $0.18$ & $0.17$ & $0.15$ & $19.1\%$ & $23.2\%$ & $33.0\%$ \\
             & $20$ & $0.24$ & $0.20$ & $0.18$ & $0.15$ & $17.5\%$ & $23.9\%$ & $36.6\%$ \\
            \addlinespace[0.6em]
            \multirow{5}{*}{RMSE} & $4$ & $0.23$ & $0.16$ & $0.16$ & $0.14$ & $28.9\%$ & $28.8\%$ & $36.5\%$ \\
             & $8$  & $0.25$ & $0.18$ & $0.18$ & $0.15$ & $27.3\%$ & $30.1\%$ & $40.3\%$ \\
             & $12$ & $0.24$ & $0.18$ & $0.16$ & $0.14$ & $25.5\%$ & $30.7\%$ & $40.3\%$ \\
             & $16$ & $0.23$ & $0.18$ & $0.17$ & $0.15$ & $21.3\%$ & $25.7\%$ & $35.3\%$ \\
             & $20$ & $0.24$ & $0.20$ & $0.19$ & $0.15$ & $18.4\%$ & $23.4\%$ & $36.7\%$ \\
            \addlinespace[0.6em]
            \multirow{5}{*}{$F$-statistic} & $4$ & $21.99$ & $23.41$ & $24.86$ & $30.56$ & $6.5\%$ & $13.1\%$ & $39.0\%$ \\
             & $8$  & $21.32$ & $22.23$ & $24.06$ & $29.53$ & $4.3\%$  & $12.9\%$ & $38.5\%$ \\
             & $12$ & $20.72$ & $21.07$ & $23.27$ & $28.44$ & $1.7\%$  & $12.3\%$ & $37.3\%$ \\
             & $16$ & $20.07$ & $20.04$ & $22.50$ & $27.39$ & $-0.1\%$ & $12.1\%$ & $36.5\%$ \\
             & $20$ & $19.33$ & $18.84$ & $21.65$ & $26.33$ & $-2.5\%$ & $12.0\%$ & $36.2\%$ \\
            \bottomrule
        \end{tabular}
        \begin{tablenotes}[flushleft]
            \footnotesize
            \item \textit{Notes:} The four method columns report bias, standard deviation, root mean squared error, and first-stage $F$-statistics for LP-IV, aLP-IV, FA-LP-IV, and oracle FA-LP-IV, respectively, at horizons $h=4,8,12,16,20$. Oracle FA-LP-IV uses the true factors. The last three columns report percentage reductions in absolute bias, standard deviation, and root mean squared error, and percentage increases in the first-stage $F$-statistic, relative to LP-IV. Positive values indicate improvement. Results are based on 1000 Monte Carlo replications with a sample size of $T=250$, $N=207$ series, and $N_f=6$ factors.
        \end{tablenotes}
    \end{threeparttable}
\end{table}

\begin{table}[!htbp]
    \centering
    \small
    \setlength{\tabcolsep}{2pt}
    \renewcommand{\arraystretch}{1.1}
    \begin{threeparttable}
        \caption{BASELINE: CI COVERAGE AND LENGTH}
        \label{tab:baseline-inference}
        \begin{tabular}{@{}lr*{8}{>{\centering\arraybackslash}p{1.6cm}}@{}}
            \toprule
            & & \multicolumn{4}{c}{EHW} & \multicolumn{4}{c}{HAR} \\
            \cmidrule(lr){3-6}\cmidrule(l){7-10}
            Statistic & $h$ & LP-IV & aLP-IV & FA-LP-IV & Oracle & LP-IV & aLP-IV & FA-LP-IV & Oracle \\
            \midrule
            \multirow{5}{*}{Coverage} & $4$ & $77.3$ & $88.4$ & $84.9$ & $84.9$ & $85.8$ & $89.2$ & $88.0$ & $86.6$ \\
             & $8$  & $79.5$ & $89.6$ & $88.7$ & $89.2$ & $89.7$ & $89.8$ & $91.7$ & $90.8$ \\
             & $12$ & $84.3$ & $90.8$ & $92.2$ & $92.1$ & $90.6$ & $92.1$ & $93.8$ & $93.3$ \\
             & $16$ & $86.4$ & $89.7$ & $89.3$ & $91.2$ & $93.1$ & $91.6$ & $92.2$ & $92.6$ \\
             & $20$ & $86.9$ & $89.0$ & $87.7$ & $90.6$ & $92.0$ & $89.0$ & $90.0$ & $91.0$ \\
            \addlinespace[0.6em]
            \multirow{5}{*}{CI length} & $4$ & $0.53$ & $0.49$ & $0.47$ & $0.42$ & $0.64$ & $0.52$ & $0.53$ & $0.45$ \\
             & $8$  & $0.59$ & $0.54$ & $0.51$ & $0.45$ & $0.73$ & $0.57$ & $0.58$ & $0.49$ \\
             & $12$ & $0.60$ & $0.55$ & $0.52$ & $0.47$ & $0.74$ & $0.58$ & $0.60$ & $0.52$ \\
             & $16$ & $0.61$ & $0.56$ & $0.54$ & $0.49$ & $0.76$ & $0.60$ & $0.62$ & $0.54$ \\
             & $20$ & $0.63$ & $0.58$ & $0.56$ & $0.50$ & $0.77$ & $0.61$ & $0.63$ & $0.54$ \\
            \bottomrule
        \end{tabular}
        \begin{tablenotes}[flushleft]
            \footnotesize
            \item \textit{Notes:} The table reports coverage rates and average lengths of nominal $95\%$ confidence intervals for LP-IV, aLP-IV, FA-LP-IV, and oracle FA-LP-IV at horizons $h=4,8,12,16,20$. Oracle FA-LP-IV uses the true factors. The first four method columns use Eicker--Huber--White (EHW) standard errors, and the last four use heteroskedasticity- and autocorrelation-robust (HAR) standard errors. Coverage is reported in percent. Results are based on 1000 Monte Carlo replications with a sample size of $T=250$, $N=207$ series, and $N_f=6$ factors.
        \end{tablenotes}
    \end{threeparttable}
\end{table}

\subsection{Additional Simulation Results: Number of Factors and High-dimensional Methods}

In the baseline comparison, FA-LP-IV uses six estimated factors, treating the true number of factors as known. In practice, researchers must choose the number of factors, and the performance of FA-LP-IV depends on this choice. I therefore select the number of factors using the information criterion of \cite{BaiNg2002}, and I also consider specifications with five and seven factors, which deliberately misspecify the true number. Tables \ref{tab:factor-count-estimation} and \ref{tab:factor-count-inference} in Appendix \ref{apx: additional simulation results} report the results.

Two findings emerge. First, selecting the number of factors by the Bai--Ng criterion yields performance close to the baseline.\footnote{There are several information criteria provided by \cite{BaiNg2002}. Following \cite{sw2016}, I use $IC_{p2}$ with penalty function $\frac{N+T}{NT} \ln{[\operatorname{min}(N,T)]}$. Nevertheless, using alternative information criteria makes no material difference and results are almost identical.} RMSE differs from the six-factor benchmark by less than $3\%$ at every reported horizon, coverage differs by at most $1.4$ percentage points, and average confidence intervals are slightly shorter, because the criterion tends to select more than six factors. The advantages documented in the baseline therefore do not depend critically on knowing the true number of factors, and the commonly used data-driven rule performs comparably.

Second, the precision and RMSE advantages of FA-LP-IV over LP-IV are robust to moderate misspecification of the number of factors. With five or seven factors, FA-LP-IV still has lower standard deviation and RMSE than LP-IV at every reported horizon. Underestimating the number of factors is, however, more costly than overestimating it. Relative to the six-factor specification of FA-LP-IV, using five factors raises the standard deviation by $5.9\%$--$9.9\%$ and RMSE by $4.2\%$--$21.8\%$, whereas seven factors change RMSE by less than $2.5\%$. Five factors also substantially worsen coverage at shorter horizons. Omitting relevant factors leaves part of the common component uncontrolled. As a result, the included factors do not span the past structural shocks in the regression error, a problem analogous to that caused by noisy controls in LP-IV. Even so, at most horizons the size distortions of LP-IV confidence intervals remain larger than those of FA-LP-IV with five factors.

Even with the same number of controls, estimated factors summarize information from the full data set and can therefore be more informative than the few observables used in LP-IV. To examine whether other methods for incorporating high-dimensional controls into LPs offer similar advantages, I compare FA-LP-IV with RSLP \citep{VDB2026}, post-LASSO, and one covariate at a time multiple testing (OCMT) \citep{CKP2018}. The candidate controls are four lags of all $207$ series, matching the lag length of FA-LP-IV, and four lags each of the outcome and policy variables are always included.\footnote{Following \cite{VDB2026}, RSLP averages $1000$ subspace estimates per replication, each containing $50$ additional lagged controls. Post-LASSO chooses the model size along the LARS path by five-fold cross-validation \citep{glp2021}, and OCMT screens controls individually using thresholds adjusted for multiple testing. Both selection procedures are applied once per replication to the first-stage regression, and the selected controls are used at all horizons for unpenalized IV estimation.} Tables \ref{tab:hd-methods-estimation} and \ref{tab:hd-methods-inference} in Appendix \ref{apx: additional simulation results} report the results.

As expected for a method designed to improve the efficiency of LPs, RSLP is more precise than FA-LP-IV, with standard deviations $29.6\%$--$35.5\%$ lower. Its absolute bias, however, is larger at every horizon except $h=8$, contributing to coverage rates of only $48.1\%$--$79.9\%$, far below both FA-LP-IV and the nominal $95\%$ level. OCMT has smaller absolute bias, particularly at longer horizons, but its greater dispersion raises RMSE by $92.0\%$--$466.8\%$ relative to FA-LP-IV.

FA-LP-IV generally outperforms post-LASSO in point estimation, with smaller absolute bias at every horizon except $h=4$ and lower standard deviation and RMSE at all horizons, although post-LASSO has first-stage $F$-statistics $2.6\%$--$4.2\%$ larger. For inference, post-LASSO is the only high-dimensional competitor with coverage broadly comparable to that of FA-LP-IV, but its average confidence intervals are $16.7\%$--$24.6\%$ wider. Overall, FA-LP-IV offers the preferable balance between point-estimation accuracy and reliable heteroskedasticity-robust inference.

Online Appendix \ref{online apx: additional simulation results} reports two further exercises, on the number of series used in PCA and on removing past-shock contamination from the instrument. First, a larger panel generally improves FA-LP-IV, particularly at $T=1000$, where $N=207$ yields smaller absolute bias, standard deviation, and RMSE, and higher coverage, than $N=50$ or $N=100$ at all horizons. This is consistent with the regime $\sqrt{T}/N\rightarrow0$, under which factor-estimation error is asymptotically negligible. Second, without past-shock contamination, the bias of LP-IV falls considerably, but FA-LP-IV retains its advantages in efficiency, RMSE, and instrument strength.

\section{Empirical Application in Monetary Policy Studies}\label{sec: applications}

This section applies FA-LP-IV to estimate the responses of U.S.\ macroeconomic aggregates and financial indicators to a monetary policy shock and compares them with conventional LP-IV estimates. Following \cite{gk2015}, the outcomes are the log industrial production (IP), the log CPI, and the excess bond premium (EBP), and the policy variable is the one-year government bond rate.\footnote{As documented by \cite{gk2015}, instrumented innovations in the one- and two-year government bond rates have stronger effects on longer-term interest rates than innovations in the federal funds rate. The one-year rate is also less subject to weak-instrument concerns.}
LP-IV controls for twelve lags of each of these observables. FA-LP-IV uses eight factors extracted by PCA from FRED-MD \citep{FRED-MD}, with the number of factors selected by the information criterion of \citet{BaiNg2002}.\footnote{Under the usual timing restriction that industrial production and consumer prices do not respond to a monetary policy shock within the same month, both LP-IV and FA-LP-IV include contemporaneous log IP and log CPI as controls. Following the discussion in Section~\ref{subsec: Extension: Observables in FA-LP-IV as Additional Controls}, FA-LP-IV also includes twelve lags of the outcome variable and twelve lags of the policy variable.} The sample consists of monthly data from March 1990 to September 2024 (415 observations). 

\begin{figure}[H]
    \centering
    \includegraphics[width=1\linewidth]{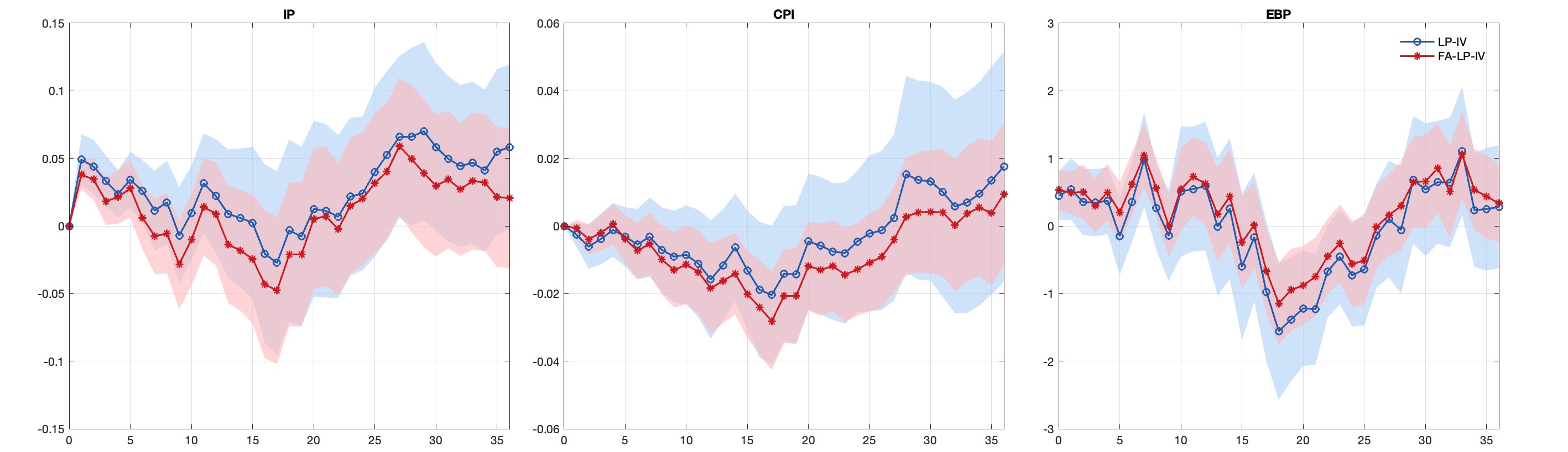}
    \caption{BASELINE IRFS COMPARISON}
    \label{fig: IRFs_NF8_Nv4}
\end{figure}

The instruments are HFI monetary policy surprises. The baseline instrument is the surprise series of \cite{jk2020}, which uses sign restrictions to remove the central bank information effect, a well-known source of contamination in estimates of the effects of monetary policy shocks. As a robustness check, I use the orthogonalized surprises of \cite{bs2023}. Figure \ref{fig: IRFs_NF8_Nv4} plots the baseline impulse responses up to 36 months. The red and blue lines are the FA-LP-IV and LP-IV point estimates, respectively, and the shaded bands of the same colors are $68\%$ pointwise confidence intervals constructed using EHW standard errors.\footnote{The ratio of confidence interval lengths is invariant to the confidence level. For example, if FA-LP-IV yields more precise estimates than LP-IV, as measured by shorter $68\%$ confidence intervals, the same conclusion holds at the $90\%$ and $95\%$ levels.}

FA-LP-IV yields a larger estimated decline in the CPI following a contractionary monetary policy shock than LP-IV, particularly at medium horizons. Both methods show an initial rise in industrial production, with imprecisely estimated responses at longer horizons. Proposition~\ref{ps: weaker exogeneity requirement for IV} shows that FA-LP-IV identifies the causal effect even when contamination by past shocks biases LP-IV. The modest differences between the two sets of point estimates therefore suggest that such contamination may be limited in the HFI surprises, measured in a 30-minute window around FOMC announcements.

Despite similar point estimates in the baseline, augmenting LP-IV with factors substantially improves the precision of the estimator, as measured by shorter confidence intervals. Specifically, the efficiency gains range from $20.55\%$ to $38.22\%$ for the CPI response, whereas the improvement for industrial production is smaller; see Table \ref{tab: IRFs_NF8_Nv4} in Appendix \ref{apx: additional application results}. Moreover, the efficiency gains of FA-LP-IV relative to LP-IV are robust across horizons. These results suggest that, empirically, including factors rather than potentially mismeasured observables makes LP-IV estimates more precise, particularly at long horizons, even after accounting for factor estimation uncertainty.

More importantly, this efficiency improvement is not only statistically meaningful but also economically relevant. Figure \ref{fig: IRFs_NF8_Nv4} shows that, under LP-IV, the responses of the price level to a monetary policy shock are not significant at almost all horizons, and the same holds for output. Such imprecision is a key concern of LPs relative to VARs in empirical macroeconomics, particularly in applications with short samples, because researchers cannot be conclusive about the effects of shocks even at the $68\%$ confidence level. In contrast, FA-LP-IV estimates indicate that a contractionary monetary policy shock significantly lowers the price level from about 8 to 20 months after the shock.

An alternative explanation is that factor augmentation improves efficiency simply because factors carry more information, rather than because they reduce the influence of measurement error in the observables. This concern is amplified in the baseline comparison, where the number of factors selected by the information criterion of \cite{BaiNg2002} exceeds the number of LP-IV controls. A common response is to expand the LP-IV control set. I therefore add the unemployment rate, the real oil price, the S\&P 500 index, and the trade-weighted U.S.\ dollar index;\footnote{In the specification with additional covariates, both LP-IV and FA-LP-IV also control for the contemporaneous unemployment rate.} Figure \ref{fig: IRFs_NF8_Nv8} and Table \ref{tab: IRFs_NF8_Nv8} in Appendix \ref{apx: additional application results} report the results.

Simply adding covariates does not replicate the role of factor augmentation. The additional observables could introduce more measurement error than relevant information, lowering the signal-to-noise ratio, so the efficiency loss of LP-IV becomes more pronounced. This suggests that factors not only bring new information, as the empirical literature expects, but also purge noise from macroeconomic observables. Nevertheless, adding observables brings the LP-IV point estimates closer to those of FA-LP-IV at several horizons.

A more severe consequence of expanding the LP-IV control set is weaker instrument relevance. Table \ref{tab: IRFs_NF8_Nv8} shows that the first-stage $F$-statistics of LP-IV with noisy controls are smaller than those of FA-LP-IV, especially at long horizons, where they fall to approximately 5 to 6 and the LP-IV confidence intervals therefore should be interpreted cautiously. Given that the LP-IV responses of prices and output are already statistically insignificant at most horizons, weak-instrument-robust inference offers little additional practical insight here, as it could widen the confidence intervals further.

I examine the robustness of these results along several dimensions. First, I reduce the number of factors in FA-LP-IV to four, below the number selected by the information criteria of \cite{BaiNg2002} and comparable to the number of controls in the baseline LP-IV. Second, because extreme observations during the COVID-19 pandemic may materially affect estimation \citep{lp2022}, I re-estimate the impulse responses using only observations before February 2020, instead of dummying out March to June 2020 as in the baseline.\footnote{\cite{lp2022} argue that it is preferable to control for the influence of extreme values during the pandemic period rather than treat them as regular observations. They also suggest that the ad hoc procedure of dummying out is acceptable for impulse response estimation but can be inappropriate for forecasting, because it understates uncertainty.} Third, I replace the surprises of \cite{jk2020} with the orthogonalized surprises of \cite{bs2023}. Most results are robust to all three cases; see Appendix \ref{online apx: application robustness}.

\begin{figure}[H]
    \centering
    \includegraphics[width=1\linewidth]{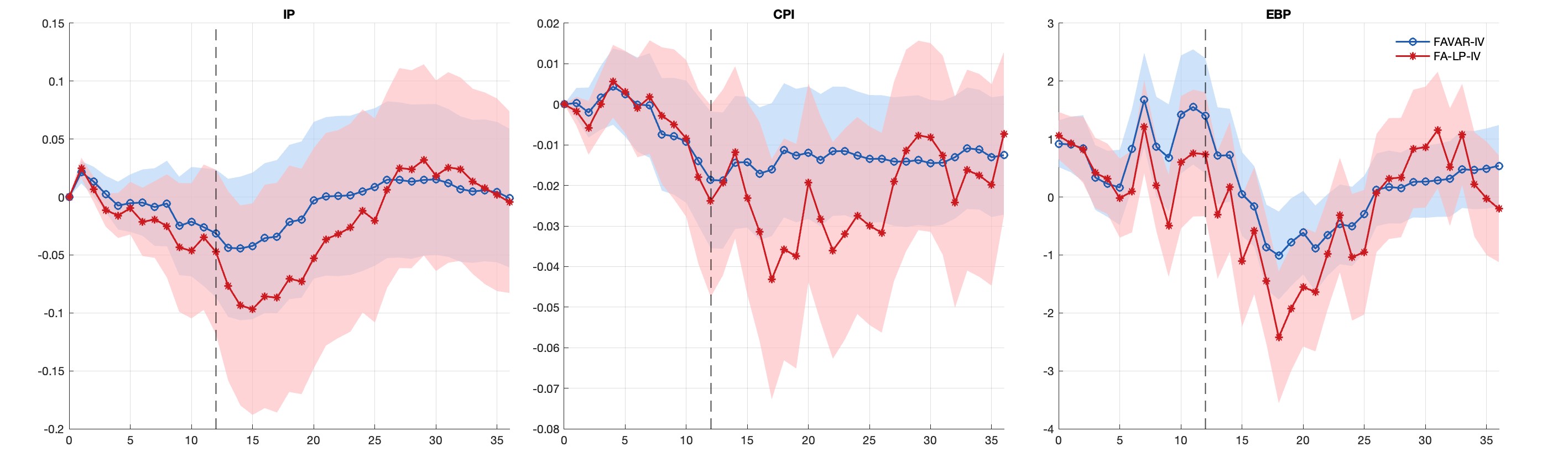}
    \caption{IRFS COMPARISON BETWEEN FA-LP-IV AND FAVAR-IV}
    \label{fig: IRFs_svar_NF8}
\end{figure}

Although a formal comparison of FA-LP-IV and FAVAR-IV is beyond the scope of this paper, Figure~\ref{fig: IRFs_svar_NF8} plots their estimated responses to a monetary policy shock. Both specifications use 12 monthly lags. The estimates are similar over the first year, particularly for log CPI. At longer horizons, the two methods yield different responses for log IP, log CPI, and the EBP. This pattern is consistent with \cite{pw2021}, who show that LPs with $p$ lags and a VAR($p$) yield similar population impulse responses at horizons $h\leq p$.

\begin{figure}[H]
    \centering
    \includegraphics[width=1\linewidth]{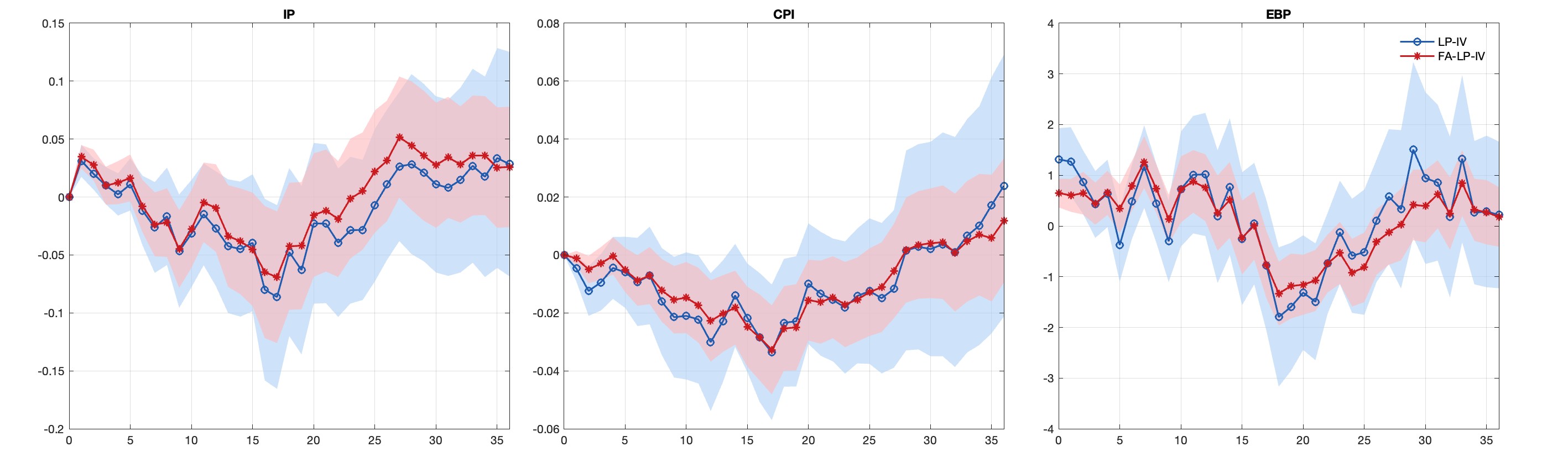}
    \caption{IRFS COMPARISON WITH MORE COVARIATES}
    \label{fig: IRFs_NF8_Nv8}
\end{figure}

\section{Concluding Remarks and Future Research}\label{sec: conclusions}

This paper develops identification, estimation, and inference theory for factor-augmented LP-IV with estimated factors. Factor augmentation delivers more than information: even relative to informationally equivalent controls, it relaxes the exogeneity conditions on the instrument, permits valid heteroskedasticity-robust (EHW) inference, improves efficiency, and strengthens identification. Simulations and an application to U.S.\ monetary policy show that these gains are quantitatively large. Three extensions appear promising.

First, the theory assumes a known number of factors. FA-LP-IV appears reasonably robust to this choice, but underestimation is costly because omitted factors leave variation driven by past shocks in the regression error. The criterion of \cite{BaiNg2002} tends to overestimate the number of factors in the simulations. Nevertheless, selection procedures tailored to FA-LP-IV, or to factor-augmented regressions for causal inference more broadly, would be valuable. Second, the analysis assumes strong factors. Weak factors are hard to detect by principal components \citep{Onatski2014,Freyaldenhoven2022}, so whether the advantages of FA-LP-IV survive weaker loadings remains unclear. The asymptotic framework of \cite{baing2023} and the bias corrections of \cite{juy2026} provide natural tools to address this question. Third, factor augmentation is equally natural in VARs \citep{BBE2005}. Whether the bias--variance trade-off between LPs and VARs \citep{lpw2024,MoPQW2026} carries over to FA-LP-IV and FAVAR-IV remains open. \cite{sw2018} show that, when lagged observables are needed as controls, the condition for these controls to produce valid inference in LP-IV is equivalent to imposing invertibility, in which case SVAR-IV is more efficient. The same argument may apply to FA-LP-IV relative to FAVAR-IV. However, the efficiency advantage of VAR-based methods relies on a correctly specified lag order, whereas LPs are more robust to lag-order misspecification \citep{MoPQW2026}.

\section*{Declaration of AI use}

I used Claude and ChatGPT to assist with language editing, \LaTeX{} formatting, programming, and checking mathematical arguments. I reviewed their suggestions and take full responsibility for the content of this paper.

\newpage
\bibliographystyle{apalike}
\bibliography{bib_falp}

@article{glp2021,
  title   = {Economic Predictions with Big Data: The Illusion of Sparsity},
  author  = {Giannone, Domenico and Lenza, Michele and Primiceri, Giorgio E.},
  journal = {Econometrica},
  volume  = {89},
  number  = {5},
  pages   = {2409--2437},
  year    = {2021}
}

@article{lpw2024,
  title   = {Local Projections vs.\ {VARs}: Lessons from Thousands of {DGPs}},
  author  = {Li, Dake and Plagborg-M{\o}ller, Mikkel and Wolf, Christian K.},
  journal = {Journal of Econometrics},
  pages   = {105722},
  year    = {2024}
}

@misc{lm2026,
  title        = {Weak Instrument Bias in Impulse Response Estimators},
  author       = {Lewis, Daniel J. and Mertens, Karel},
  year         = {2026},
  howpublished = {Working Paper}
}

@article{mr2013,
  title   = {The Dynamic Effects of Personal and Corporate Income Tax Changes in the {United States}},
  author  = {Mertens, Karel and Ravn, Morten O.},
  journal = {American Economic Review},
  volume  = {103},
  number  = {4},
  pages   = {1212--1247},
  year    = {2013},
  month   = jun,
  doi     = {10.1257/aer.103.4.1212},
  url     = {https://www.aeaweb.org/articles?id=10.1257/aer.103.4.1212}
}

@article{jorda2005,
  title   = {Estimation and Inference of Impulse Responses by Local Projections},
  author  = {Jord{\`a}, {\`O}scar},
  journal = {American Economic Review},
  volume  = {95},
  number  = {1},
  pages   = {161--182},
  year    = {2005}
}

@article{BBE2005,
  title   = {Measuring the Effects of Monetary Policy: A Factor-Augmented Vector Autoregressive ({FAVAR}) Approach},
  author  = {Bernanke, Ben S. and Boivin, Jean and Eliasz, Piotr},
  journal = {The Quarterly Journal of Economics},
  volume  = {120},
  number  = {1},
  pages   = {387--422},
  year    = {2005},
  url     = {http://www.jstor.org/stable/25098739}
}

@article{bb2019,
  title   = {Impulse Response Estimation by Smooth Local Projections},
  author  = {Barnichon, R{\'e}gis and Brownlees, Christian},
  journal = {The Review of Economics and Statistics},
  volume  = {101},
  number  = {3},
  pages   = {522--530},
  year    = {2019},
  month   = jul,
  doi     = {10.1162/rest_a_00778},
  url     = {https://doi.org/10.1162/rest_a_00778}
}

@article{mp2021,
  title   = {Local Projection Inference Is Simpler and More Robust Than You Think},
  author  = {Montiel Olea, Jos{\'e} Luis and Plagborg-M{\o}ller, Mikkel},
  journal = {Econometrica},
  volume  = {89},
  number  = {4},
  pages   = {1789--1823},
  year    = {2021},
  doi     = {10.3982/ECTA18756},
  url     = {https://onlinelibrary.wiley.com/doi/abs/10.3982/ECTA18756}
}

@article{lusompa2023,
  title   = {Local Projections, Autocorrelation, and Efficiency},
  author  = {Lusompa, Amaze},
  journal = {Quantitative Economics},
  volume  = {14},
  number  = {4},
  pages   = {1199--1220},
  year    = {2023},
  doi     = {10.3982/QE1988},
  url     = {https://onlinelibrary.wiley.com/doi/abs/10.3982/QE1988}
}

@article{BaiNg2006,
  title   = {Confidence Intervals for Diffusion Index Forecasts and Inference for Factor-Augmented Regressions},
  author  = {Bai, Jushan and Ng, Serena},
  journal = {Econometrica},
  volume  = {74},
  number  = {4},
  pages   = {1133--1150},
  year    = {2006},
  url     = {http://www.jstor.org/stable/3805918}
}

@article{pmds2022,
  title   = {How Is Machine Learning Useful for Macroeconomic Forecasting?},
  author  = {Goulet Coulombe, Philippe and Leroux, Maxime and Stevanovic, Dalibor and Surprenant, St{\'e}phane},
  journal = {Journal of Applied Econometrics},
  volume  = {37},
  number  = {5},
  pages   = {920--964},
  year    = {2022}
}

@misc{lm2024,
  title        = {Dynamic Identification Using System Projections and Instrumental Variables},
  author       = {Lewis, Daniel J. and Mertens, Karel},
  year         = {2024},
  howpublished = {Working Paper}
}

@article{rr2004,
  title   = {A New Measure of Monetary Shocks: Derivation and Implications},
  author  = {Romer, Christina D. and Romer, David H.},
  journal = {American Economic Review},
  volume  = {94},
  number  = {4},
  pages   = {1055--1084},
  year    = {2004},
  month   = sep,
  doi     = {10.1257/0002828042002651},
  url     = {https://www.aeaweb.org/articles?id=10.1257/0002828042002651}
}

@article{gk2015,
  title   = {Monetary Policy Surprises, Credit Costs, and Economic Activity},
  author  = {Gertler, Mark and Karadi, Peter},
  journal = {American Economic Journal: Macroeconomics},
  volume  = {7},
  number  = {1},
  pages   = {44--76},
  year    = {2015},
  url     = {http://www.jstor.org/stable/43189950}
}

@article{ramey2011,
  title   = {Identifying Government Spending Shocks: It's All in the Timing},
  author  = {Ramey, Valerie A.},
  journal = {The Quarterly Journal of Economics},
  volume  = {126},
  number  = {1},
  pages   = {1--50},
  year    = {2011},
  month   = feb,
  doi     = {10.1093/qje/qjq008},
  url     = {https://doi.org/10.1093/qje/qjq008}
}

@article{bs2023,
  title   = {An Alternative Explanation for the {``Fed Information Effect''}},
  author  = {Bauer, Michael D. and Swanson, Eric T.},
  journal = {American Economic Review},
  volume  = {113},
  number  = {3},
  pages   = {664--700},
  year    = {2023},
  month   = mar,
  doi     = {10.1257/aer.20201220},
  url     = {https://www.aeaweb.org/articles?id=10.1257/aer.20201220}
}

@article{bs2023reassessment,
  title   = {A Reassessment of Monetary Policy Surprises and High-Frequency Identification},
  author  = {Bauer, Michael D. and Swanson, Eric T.},
  journal = {NBER Macroeconomics Annual},
  volume  = {37},
  number  = {1},
  pages   = {87--155},
  year    = {2023}
}

@article{sw2018,
  title   = {Identification and Estimation of Dynamic Causal Effects in Macroeconomics Using External Instruments},
  author  = {Stock, James H. and Watson, Mark W.},
  journal = {The Economic Journal},
  volume  = {128},
  number  = {610},
  pages   = {917--948},
  year    = {2018},
  doi     = {10.1111/ecoj.12593},
  url     = {https://onlinelibrary.wiley.com/doi/abs/10.1111/ecoj.12593}
}

@article{ns1990,
  title   = {Some Further Results on the Exact Small Sample Properties of the Instrumental Variable Estimator},
  author  = {Nelson, Charles R. and Startz, Richard},
  journal = {Econometrica},
  volume  = {58},
  number  = {4},
  pages   = {967--976},
  year    = {1990},
  url     = {http://www.jstor.org/stable/2938359}
}

@article{sw2000,
  title   = {{GMM} with Weak Identification},
  author  = {Stock, James H. and Wright, Jonathan H.},
  journal = {Econometrica},
  volume  = {68},
  number  = {5},
  pages   = {1055--1096},
  year    = {2000},
  doi     = {10.1111/1468-0262.00151},
  url     = {https://onlinelibrary.wiley.com/doi/abs/10.1111/1468-0262.00151}
}

@incollection{sy2005,
  author    = {Stock, James H. and Yogo, Motohiro},
  title     = {Testing for Weak Instruments in Linear {IV} Regression},
  booktitle = {Identification and Inference for Econometric Models: Essays in Honor of Thomas Rothenberg},
  editor    = {Andrews, Donald W. K. and Stock, James H.},
  publisher = {Cambridge University Press},
  pages     = {80--108},
  year      = {2005},
  doi       = {10.1017/CBO9780511614491.006}
}

@article{pw2021,
  title   = {Local Projections and {VARs} Estimate the Same Impulse Responses},
  author  = {Plagborg-M{\o}ller, Mikkel and Wolf, Christian K.},
  journal = {Econometrica},
  volume  = {89},
  number  = {2},
  pages   = {955--980},
  year    = {2021},
  doi     = {10.3982/ECTA17813},
  url     = {https://onlinelibrary.wiley.com/doi/abs/10.3982/ECTA17813}
}

@book{johansen1995,
  title     = {Likelihood-Based Inference in Cointegrated Vector Autoregressive Models},
  author    = {Johansen, S{\o}ren},
  year      = {1995},
  publisher = {Oxford University Press}
}

@article{jk2020,
  title   = {Deconstructing Monetary Policy Surprises---The Role of Information Shocks},
  author  = {Jaroci{\'n}ski, Marek and Karadi, Peter},
  journal = {American Economic Journal: Macroeconomics},
  volume  = {12},
  number  = {2},
  pages   = {1--43},
  year    = {2020},
  url     = {https://www.jstor.org/stable/26921895}
}

@article{BaiNg2002,
  title   = {Determining the Number of Factors in Approximate Factor Models},
  author  = {Bai, Jushan and Ng, Serena},
  journal = {Econometrica},
  volume  = {70},
  number  = {1},
  pages   = {191--221},
  year    = {2002},
  doi     = {10.1111/1468-0262.00273},
  url     = {https://onlinelibrary.wiley.com/doi/abs/10.1111/1468-0262.00273}
}

@article{ns2018_info,
  title   = {High-Frequency Identification of Monetary Non-Neutrality: The Information Effect},
  author  = {Nakamura, Emi and Steinsson, J{\'o}n},
  journal = {The Quarterly Journal of Economics},
  volume  = {133},
  number  = {3},
  pages   = {1283--1330},
  year    = {2018},
  doi     = {10.1093/qje/qjy004},
  url     = {https://doi.org/10.1093/qje/qjy004}
}

@incollection{sw2016,
  title     = {Dynamic Factor Models, {FAVARs}, and Structural {VARs} in Macroeconomics},
  author    = {Stock, James H. and Watson, Mark W.},
  booktitle = {Handbook of Macroeconomics},
  editor    = {Taylor, John B. and Uhlig, Harald},
  volume    = {2},
  pages     = {415--525},
  year      = {2016},
  publisher = {Elsevier},
  doi       = {10.1016/bs.hesmac.2016.04.002},
  url       = {https://www.sciencedirect.com/science/article/pii/S1574004816300027}
}

@article{mr2021,
  title   = {The Transmission of Monetary Policy Shocks},
  author  = {Miranda-Agrippino, Silvia and Ricco, Giovanni},
  journal = {American Economic Journal: Macroeconomics},
  volume  = {13},
  number  = {3},
  pages   = {74--107},
  year    = {2021},
  month   = jul,
  doi     = {10.1257/mac.20180124},
  url     = {https://www.aeaweb.org/articles?id=10.1257/mac.20180124}
}

@article{ass2019,
  title   = {Weak Instruments in Instrumental Variables Regression: Theory and Practice},
  author  = {Andrews, Isaiah and Stock, James H. and Sun, Liyang},
  journal = {Annual Review of Economics},
  volume  = {11},
  pages   = {727--753},
  year    = {2019}
}

@incollection{mpew2025,
  title     = {Local Projections or {VARs}? A Primer for Macroeconomists},
  author    = {Montiel Olea, Jos{\'e} Luis and Plagborg-M{\o}ller, Mikkel and Qian, Eric and Wolf, Christian K.},
  booktitle = {NBER Macroeconomics Annual 2025},
  volume    = {40},
  year      = {2025},
  publisher = {University of Chicago Press},
  url       = {http://www.nber.org/chapters/c15140}
}

@article{FRED-MD,
  title   = {{FRED-MD}: A Monthly Database for Macroeconomic Research},
  author  = {McCracken, Michael W. and Ng, Serena},
  journal = {Journal of Business \& Economic Statistics},
  volume  = {34},
  number  = {4},
  pages   = {574--589},
  year    = {2016},
  doi     = {10.1080/07350015.2015.1086655},
  url     = {https://doi.org/10.1080/07350015.2015.1086655}
}

@article{ss1997,
  title   = {Instrumental Variables Regression with Weak Instruments},
  author  = {Staiger, Douglas and Stock, James H.},
  journal = {Econometrica},
  volume  = {65},
  number  = {3},
  pages   = {557--586},
  year    = {1997},
  url     = {http://www.jstor.org/stable/2171753}
}

@article{lp2022,
  title   = {How to Estimate a Vector Autoregression after {March} 2020},
  author  = {Lenza, Michele and Primiceri, Giorgio E.},
  journal = {Journal of Applied Econometrics},
  volume  = {37},
  number  = {4},
  pages   = {688--699},
  year    = {2022},
  doi     = {10.1002/jae.2895},
  url     = {https://onlinelibrary.wiley.com/doi/abs/10.1002/jae.2895}
}

@article{Angrist2018,
  title   = {Semiparametric Estimates of Monetary Policy Effects: String Theory Revisited},
  author  = {Angrist, Joshua D. and Jord{\`a}, {\`O}scar and Kuersteiner, Guido M.},
  journal = {Journal of Business \& Economic Statistics},
  volume  = {36},
  number  = {3},
  pages   = {371--387},
  year    = {2018},
  doi     = {10.1080/07350015.2016.1204919},
  url     = {https://doi.org/10.1080/07350015.2016.1204919}
}

@article{fmr2025,
  title   = {Bayesian Local Projections},
  author  = {Ferreira, Leonardo N. and Miranda-Agrippino, Silvia and Ricco, Giovanni},
  journal = {The Review of Economics and Statistics},
  volume  = {107},
  number  = {5},
  pages   = {1424--1438},
  year    = {2025},
  month   = sep,
  doi     = {10.1162/rest_a_01334},
  url     = {https://doi.org/10.1162/rest_a_01334}
}

@misc{hmp2025,
  title        = {General Seemingly Unrelated Local Projections},
  author       = {Huber, Florian and Matthes, Christian and Pfarrhofer, Michael},
  year         = {2025},
  howpublished = {arXiv preprint},
  eprint       = {2410.17105},
  archivePrefix= {arXiv},
  primaryClass = {econ.EM},
  url          = {https://arxiv.org/abs/2410.17105}
}

@article{ad2024,
  title   = {The Long and Variable Lags of Monetary Policy: Evidence from Disaggregated Price Indices},
  author  = {Aruoba, S. Bora{\u g}an and Drechsel, Thomas},
  journal = {Journal of Monetary Economics},
  volume  = {148},
  pages   = {103635},
  year    = {2024},
  doi     = {10.1016/j.jmoneco.2024.103635},
  url     = {https://www.sciencedirect.com/science/article/pii/S0304393224000886}
}

@article{Onatski2014,
  title   = {Asymptotics of the Principal Components Estimator of Large Factor Models with Weakly Influential Factors},
  author  = {Onatski, Alexei},
  journal = {Journal of Econometrics},
  volume  = {168},
  number  = {2},
  pages   = {244--258},
  year    = {2012},
  doi     = {10.1016/j.jeconom.2012.01.034},
  url     = {https://www.sciencedirect.com/science/article/pii/S0304407612000449}
}

@article{Freyaldenhoven2022,
  title   = {Factor Models with Local Factors---Determining the Number of Relevant Factors},
  author  = {Freyaldenhoven, Simon},
  journal = {Journal of Econometrics},
  volume  = {229},
  number  = {1},
  pages   = {80--102},
  year    = {2022},
  doi     = {10.1016/j.jeconom.2021.04.006},
  url     = {https://www.sciencedirect.com/science/article/pii/S0304407621001275}
}

@misc{MoPQW2026,
  title        = {Double Robustness of Local Projections and Some Unpleasant {VAR}ithmetic},
  author       = {Montiel Olea, Jos{\'e} Luis and Plagborg-M{\o}ller, Mikkel and Qian, Eric and Wolf, Christian K.},
  year         = {2026},
  howpublished = {Working Paper}
}

@article{fg2010,
  title   = {The Dynamic Effects of Monetary Policy: A Structural Factor Model Approach},
  author  = {Forni, Mario and Gambetti, Luca},
  journal = {Journal of Monetary Economics},
  volume  = {57},
  number  = {2},
  pages   = {203--216},
  year    = {2010},
  doi     = {10.1016/j.jmoneco.2009.11.009},
  url     = {https://www.sciencedirect.com/science/article/pii/S0304393209001597}
}

@article{llsw2018,
author = {Eben Lazarus and Daniel J. Lewis and James H. Stock and Mark W. Watson},
title = {{HAR} Inference: Recommendations for Practice},
journal = {Journal of Business \& Economic Statistics},
volume = {36},
number = {4},
pages = {541--559},
year = {2018},
publisher = {Taylor \& Francis},
doi = {10.1080/07350015.2018.1506926},
URL = {https://doi.org/10.1080/07350015.2018.1506926}
}

@article{VDB2026,
    author = {Dinh, Viet Hoang and Nibbering, Didier and Wong, Benjamin},
    title = {Random Subspace Local Projections},
    journal = {The Review of Economics and Statistics},
    pages = {1-13},
    year = {2026},
    month = {10},
    issn = {0034-6535},
    doi = {10.1162/rest_a_01510},
    url = {https://doi.org/10.1162/rest_a_01510}
}

@misc{nb2026,
      title={Targeted Local Projections}, 
      author={Aleksei Nemtyrev and Otilia Boldea},
      year={2026},
      eprint={2603.00248},
      archivePrefix={arXiv},
      primaryClass={econ.EM},
      url={https://arxiv.org/abs/2603.00248}, 
}

@misc{chen2026,
      title={Estimator Averaging of Local Projection and {VAR} Impulse Responses}, 
      author={Chaoyi Chen and Elena Pesavento and Balazs Vonnak},
      year={2026},
      eprint={2605.05456},
      archivePrefix={arXiv},
      primaryClass={econ.EM},
      url={https://arxiv.org/abs/2605.05456}, 
}

@article{op2013,
author = {Montiel Olea, Jos{\'e} Luis and Pflueger, Carolin},
title = {A Robust Test for Weak Instruments},
journal = {Journal of Business \& Economic Statistics},
volume = {31},
number = {3},
pages = {358--369},
year = {2013},
publisher = {Taylor \& Francis},
doi = {10.1080/00401706.2013.806694},
URL = {https://doi.org/10.1080/00401706.2013.806694},
eprint = {https://doi.org/10.1080/00401706.2013.806694}
}

@article{dk2026,
    author = {Lewis, Daniel J and Mertens, Karel},
    title = {A Robust Test for Weak Instruments for {2SLS} with Multiple Endogenous Regressors},
    journal = {The Review of Economic Studies},
    volume = {93},
    number = {5},
    pages = {3303-3336},
    year = {2026},
    month = {10},
    issn = {0034-6527},
    doi = {10.1093/restud/rdaf103},
    url = {https://doi.org/10.1093/restud/rdaf103},
    eprint = {https://academic.oup.com/restud/article-pdf/93/5/3303/66150336/rdaf103.pdf},
}

@article{CKP2018,
author = {Chudik, A. and Kapetanios, G. and Pesaran, M. Hashem},
title = {A One Covariate at a Time, Multiple Testing Approach to Variable Selection in High-Dimensional Linear Regression Models},
journal = {Econometrica},
volume = {86},
number = {4},
pages = {1479-1512},
doi = {https://doi.org/10.3982/ECTA14176},
url = {https://onlinelibrary.wiley.com/doi/abs/10.3982/ECTA14176},
eprint = {https://onlinelibrary.wiley.com/doi/pdf/10.3982/ECTA14176},
year = {2018}
}

@techreport{dm2026,
  title={The macroeconomic effects of bank regulation: New evidence from a high-frequency approach},
  author={Drechsel, Thomas and Miura, Ko},
  year={2026},
  institution={National Bureau of Economic Research}
}

@article{bk2026,
    author = {Bilal, Adrien and Känzig, Diego R},
    title = {The Macroeconomic Impact of Climate Change: Global Versus Local Temperature},
    journal = {The Quarterly Journal of Economics},
    volume = {141},
    number = {2},
    pages = {889-944},
    year = {2026},
    month = {05},
    issn = {0033-5533},
    doi = {10.1093/qje/qjag011},
    url = {https://doi.org/10.1093/qje/qjag011},
    eprint = {https://academic.oup.com/qje/article-pdf/141/2/889/66991159/qjag011.pdf},
}

@article{baing2023,
  title   = {Approximate Factor Models with Weaker Loadings},
  author  = {Bai, Jushan and Ng, Serena},
  journal = {Journal of Econometrics},
  volume  = {235},
  number  = {2},
  pages   = {1893--1916},
  year    = {2023}
}

@article{juy2026,
  title   = {Bias Correction in Factor-Augmented Regression Models with Weak Factors},
  author  = {Jiang, Peiyun and Uematsu, Yoshimasa and Yamagata, Takashi},
  journal = {Journal of Business \& Economic Statistics},
  year    = {2026},
  doi     = {10.1080/07350015.2026.2695989},
  note    = {Forthcoming}
}

@article{acd2020,
  title   = {Business-Cycle Anatomy},
  author  = {Angeletos, George-Marios and Collard, Fabrice and Dellas, Harris},
  journal = {American Economic Review},
  volume  = {110},
  number  = {10},
  pages   = {3030--3070},
  year    = {2020},
  doi     = {10.1257/aer.20181174}
}

@techreport{bg2006,
  title       = {{DSGE} Models in a Data-Rich Environment},
  author      = {Boivin, Jean and Giannoni, Marc},
  institution = {National Bureau of Economic Research},
  type        = {Working Paper},
  number      = {12772},
  year        = {2006}
}

@article{cj2022,
  title   = {Recoverability and Expectations-Driven Fluctuations},
  author  = {Chahrour, Ryan and Jurado, Kyle},
  journal = {The Review of Economic Studies},
  volume  = {89},
  number  = {1},
  pages   = {214--239},
  year    = {2022}
}

@article{FoersterSarteWatson2011,
  author  = {Foerster, Andrew T. and Sarte, Pierre-Daniel G. and Watson, Mark W.},
  title   = {Sectoral versus Aggregate Shocks: A Structural Factor Analysis of Industrial Production},
  journal = {Journal of Political Economy},
  year    = {2011},
  volume  = {119},
  number  = {1},
  pages   = {1--38}
}

@article{Atalay2017,
  author  = {Atalay, Enghin},
  title   = {How Important Are Sectoral Shocks?},
  journal = {American Economic Journal: Macroeconomics},
  year    = {2017},
  volume  = {9},
  number  = {4},
  pages   = {254--280}
}

@article{AHXZ2006,
  author  = {Ang, Andrew and Hodrick, Robert J. and Xing, Yuhang and Zhang, Xiaoyan},
  title   = {The Cross-Section of Volatility and Expected Returns},
  journal = {Journal of Finance},
  year    = {2006},
  volume  = {61},
  number  = {1},
  pages   = {259--299}
}

@article{HKLV2016,
  author  = {Herskovic, Bernard and Kelly, Bryan and Lustig, Hanno and Van Nieuwerburgh, Stijn},
  title   = {The Common Factor in Idiosyncratic Volatility: Quantitative Asset Pricing Implications},
  journal = {Journal of Financial Economics},
  year    = {2016},
  volume  = {119},
  number  = {2},
  pages   = {249--283}
}

@article{Bai2003,
author = {Bai, Jushan},
title = {Inferential Theory for Factor Models of Large Dimensions},
journal = {Econometrica},
volume = {71},
number = {1},
pages = {135-171},
doi = {https://doi.org/10.1111/1468-0262.00392},
url = {https://onlinelibrary.wiley.com/doi/abs/10.1111/1468-0262.00392},
eprint = {https://onlinelibrary.wiley.com/doi/pdf/10.1111/1468-0262.00392},
year = {2003}
}

@article{ak2024,
  title   = {One Instrument to Rule Them All: The Bias and Coverage of Just-{ID} {IV}},
  author  = {Angrist, Joshua and Koles{\'a}r, Michal},
  journal = {Journal of Econometrics},
  volume  = {240},
  number  = {2},
  pages   = {105398},
  year    = {2024},
  doi     = {10.1016/j.jeconom.2022.12.012}
}

@techreport{abt2016,
 title ={Monetary Versus Macroprudential Policies: Causal Impacts of Interest Rates and Credit Controls in the Era of the {UK} {Radcliffe Report}},
 author = {Aikman, David and Bush, Oliver and Taylor, Alan M.},
 institution = {National Bureau of Economic Research},
 type   = {Working Paper},
 series = {Working Paper Series},
 number = {22380},
 year = {2016},
 month = {June},
 doi = {10.3386/w22380},
 URL = {http://www.nber.org/papers/w22380}
}

\newpage
\appendix

\begin{center}
\Large\textbf{Appendix}
\end{center}

\renewcommand{\theequation}{\thesection.\arabic{equation}}
\setcounter{equation}{0}

\renewcommand{\thefigure}{\thesection.\arabic{figure}}
\setcounter{figure}{0}

\renewcommand{\thetable}{\thesection.\arabic{table}}
\setcounter{table}{0}

\section{Additional Assumptions}\label{apx: additional assumptions}

\begin{assumption}
\label{as: IV Regression}\hfill

\begin{enumerate}[
  label=(\arabic*),
  leftmargin=*,
  itemsep=0.8em,
  topsep=0em,
  parsep=0pt
]

\item \textbf{Factors.}\label{as: BaiNg assumptions_factors}
$\mathbb{E}\|f_t\|^4 < C$ and
$\frac{1}{T}\sum_{t=1}^T f_t f_t' \overset{p}{\rightarrow} \Sigma_f$
as $T \rightarrow \infty$ for some $N_f \times N_f$ positive definite matrix $\Sigma_f$.

\item \textbf{Factor Loadings.}\label{as: BaiNg assumptions_loadings}
The factor loadings $\lambda_i$ are deterministic with $\|\lambda_i\|<C$ for all $i$, and $N^{-1}\Lambda'\Lambda\rightarrow\Sigma_{\Lambda}$ as $N\rightarrow\infty$, where $\Sigma_{\Lambda}$ is an $N_f\times N_f$ positive definite matrix. The eigenvalues of $\Sigma_{\Lambda}\Sigma_f$ are distinct.

\item \textbf{Idiosyncratic Errors.}\label{as: BaiNg assumptions_idiosyncratic}
\begin{enumerate}[
  label=(\roman*),
  leftmargin=2em,
  itemsep=0.2em,
  topsep=0em,
  parsep=0pt
]
    \item $\mathbb{E}[v_{it}] = 0$ and $\mathbb{E}|v_{it}|^8 \leq C$ for all $(i,t)$.

    \item Let $\mathbb{E}[v_{it}v_{js}] = \sigma_{ij,ts}$.
          Assume $|\sigma_{ij,ts}| \leq \bar{\sigma}_{ij}$ for all $(t,s)$
          and $|\sigma_{ij,ts}| \leq \bar{\sigma}_{ts}$ for all $(i,j)$, with
          $\frac{1}{N}\sum_{i=1}^{N}\sum_{j=1}^{N}\bar{\sigma}_{ij}\leq C$,
          $\frac{1}{T}\sum_{t=1}^{T}\sum_{s=1}^{T}\bar{\sigma}_{ts}\leq C$, and
          $\frac{1}{NT}\sum_{i=1}^{N}\sum_{j=1}^{N}\sum_{t=1}^{T}\sum_{s=1}^{T} |\sigma_{ij,ts}|\leq C$.
          For $a\in\{x,y\}$, assume additionally
          $ \sum_{i=1}^{N}\bar{\sigma}_{ia} \leq C$
          and\\
          $\frac{1}{NT}
              \sum_{i=1}^{N}\sum_{j=1}^{N}\sum_{t=1}^{T}\sum_{s=1}^{T}
              |\operatorname{Cov}\bigl(v_{it}v_{a,t+l},v_{js}v_{a,s+l}\bigr)| \leq C$
          for $l=0,\dots,h+p$.

    \item $\mathbb{E}\Big|N^{-1/2}\sum_{i=1}^N\big(v_{it}v_{is}
    - \mathbb{E}[v_{it}v_{is}]\big)\Big|^4 \leq C$ for all $(t,s)$.

    \item $\frac{1}{\sqrt{N}}\sum_{i=1}^N \lambda_i v_{it}
    \overset{d}{\rightarrow} \mathcal{N}(0,\Gamma_t)$ for each $t$, where
    $\Gamma_t = \operatorname{lim} \frac{1}{N} \sum_{i=1}^N\sum_{j=1}^N
    \mathbb{E}[\lambda_i \lambda_j' v_{it}v_{jt}] > 0$.
\end{enumerate}

\item \textbf{Group Independence.}\label{as: BaiNg assumptions_indep}
$\{f_t\}$ and $\{v_{it}\}$ are two mutually independent groups. Dependence within each group is allowed.

\item \textbf{IV Regression.}\label{as: BaiNg assumptions_reg}
Let $m_t=(x_t,F_t')'$ and $D_t=(z_t,F_t')'$, where $F_t=(f_{t-1}',\dots,f_{t-p}')'$, $\mathbb{E}\|m_t\|^4<C$, and $\mathbb{E}\|D_t\|^4<C$. Suppose $\{z_t\}$ is independent of $\{v_t\}$ and $\{D_te_{t+h}\}$ is covariance stationary for each fixed horizon $h$. In addition, assume
\begin{enumerate}[
label=(\roman*),
leftmargin=*,
itemsep=0.8em,
topsep=0em,
parsep=0pt
]
\item $\frac{1}{T}\sum_{t=1}^T m_tD_t'\overset{p}{\rightarrow}\Sigma_{mD}$, $\frac{1}{T}\sum_{t=1}^T D_tD_t'\overset{p}{\rightarrow}\Sigma_{DD}$, and $\frac{1}{T}\sum_{t=1}^T x_t^2\overset{p}{\rightarrow}\mathbb{E}[x_t^2]$, where $\Sigma_{mD}=\mathbb{E}[m_tD_t']$ is nonsingular and $\Sigma_{DD}=\mathbb{E}[D_tD_t']$ is positive definite.
\item For each fixed $h$, $\frac{1}{\sqrt{T}}\sum_{t=1}^{T-h}D_te_{t+h}\overset{d}{\rightarrow}\mathcal{N}(0,\Omega_{De,h})$, where $\Omega_{De,h}$ is the positive-definite long-run covariance matrix of $D_te_{t+h}$. In addition, $\frac{1}{T}\sum_{t=1}^{T-h}e_{t+h}^2D_tD_t' \overset{p}{\rightarrow} \mathbb{E}[e_{t+h}^2D_tD_t']$.
\end{enumerate}

\end{enumerate}
\end{assumption}

\newpage
\begin{assumption}
\label{as: LP-IV Regression}
Suppose parts \ref{as: BaiNg assumptions_factors} -- \ref{as: BaiNg assumptions_indep} of Assumption \ref{as: IV Regression} hold. Let $m_{w,t}=(x_t,w_t')'$ and $D_{w,t}=(z_t,w_t')'$, with $\mathbb{E}\|m_{w,t}\|^4<C$ and $\mathbb{E}\|D_{w,t}\|^4<C$. Suppose $\{z_t\}$ is independent of $\{v_t\}$ and $\{D_{w,t}\tilde{e}_{t+h}^{LP}\}$ is covariance stationary for each fixed horizon $h$. In addition, assume
\begin{enumerate}[
label=(\arabic*),
leftmargin=*,
itemsep=0.8em,
topsep=0em,
parsep=0pt
]
    \item $\frac{1}{T}\sum_{t=1}^{T}m_{w,t}D_{w,t}'\overset{p}{\rightarrow}\Sigma_{m_wD_w}$ and $\frac{1}{T}\sum_{t=1}^{T}D_{w,t}D_{w,t}'\overset{p}{\rightarrow}\Sigma_{D_wD_w}$, where $\Sigma_{m_wD_w}=\mathbb{E}[m_{w,t}D_{w,t}']$ is nonsingular and $\Sigma_{D_wD_w}=\mathbb{E}[D_{w,t}D_{w,t}']$ is positive definite.

    \item For each fixed horizon $h$, $\frac{1}{\sqrt{T}}\sum_{t=1}^{T-h}D_{w,t}\tilde{e}_{t+h}^{LP}\overset{d}{\rightarrow}\mathcal{N}(0,\Omega_{D_we,h})$, where $\tilde{e}_{t+h}^{LP}=e_{t+h}^{LP}-\mathcal{P}(e_{t+h}^{LP}|w_t)$ and $\Omega_{D_we,h}$ is the positive-definite long-run covariance matrix of $D_{w,t}\tilde{e}_{t+h}^{LP}$. In addition, $\frac{1}{T}\sum_{t=1}^{T-h}(\tilde{e}_{t+h}^{LP})^2D_{w,t}D_{w,t}'\overset{p}{\rightarrow}\mathbb{E}[(\tilde{e}_{t+h}^{LP})^2D_{w,t}D_{w,t}']$.
\end{enumerate}
\end{assumption}

\begin{assumption}\label{as: AR(p) for v_t}
    For $a\in\{x,y\}$, the measurement error $v_{a,t}$ is covariance stationary and admits a finite-order AR($p$) representation
    \begin{equation}
        v_{a,t}=\sum_{l=1}^{p}\rho_{a,l}v_{a,t-l}+\eta_{a,t},
    \end{equation}
    where $1-\sum_{l=1}^{p}\rho_{a,l}z^l\neq0$ for all $|z|\leq1$, and $\mathbb{E}[\eta_{a,t}v_{i,s}]=0$ for all $i=1,\dots,N$ and all $s<t$. In addition, part~\ref{as: BaiNg assumptions_idiosyncratic} of Assumption~\ref{as: IV Regression} holds with $l=-p,\dots,h+p$.
\end{assumption}

\section{Auxiliary Lemmas and Additional Corollaries}
\label{apx: Auxiliary Lemmas and Additional Corollaries}

\begin{lemma}\label{lemma: analogous Lemma A1 in Bai and Ng (2006) IV}
Let $\hat{V}$ be the $N_f \times N_f$ diagonal matrix containing the $N_f$ largest eigenvalues of $(NT)^{-1}XX'$, and define $H=\hat{V}^{-1}(NT)^{-1}(\hat{f}'f)(\Lambda'\Lambda)$ and $H_F=I_p\otimes H$. Write $m_t=(x_t,F_t')'$, $\hat{m}_t=(x_t,\hat{F}_t')'$, and $\delta_{NT}^2=\min\{N,T\}$. Under Assumptions \ref{as: factor dynamics}, \ref{as: IV in FA-LP-IV} and \ref{as: IV Regression}, the following results hold:
\begin{enumerate}[
  label=(\arabic*),
  leftmargin=*,
  itemsep=0.2em,
  topsep=0em,
  parsep=0pt
]
    \item \label{lemma A1 in Bai and Ng IV: 1} $\frac{1}{T}\sum_{t=1}^{T}\|\hat{F}_t-H_FF_t\|^2=O_p(\delta_{NT}^{-2})$;
    \item \label{lemma A1 in Bai and Ng IV: 2} $\frac{1}{T}\sum_{t=1}^{T}(\hat{F}_t-H_FF_t)m_t'=O_p(\delta_{NT}^{-2})$;
    \item \label{lemma A1 in Bai and Ng IV: 3} $\frac{1}{T}\sum_{t=1}^{T}(\hat{F}_t-H_FF_t)\hat{m}_t'=O_p(\delta_{NT}^{-2})$;
    \item \label{lemma A1 in Bai and Ng IV: 4} $\frac{1}{T}\sum_{t=1}^{T}(\hat{F}_t-H_FF_t)e_{t+h}=O_p(\delta_{NT}^{-2})$;
    \item \label{lemma A1 in Bai and Ng IV: 5} $\frac{1}{T}\sum_{t=1}^{T}(\hat{F}_t-H_FF_t)z_t=O_p(\delta_{NT}^{-2})$.
\end{enumerate}
\end{lemma}

\begin{proof}
    See Online Appendix \ref{online apx: proof of lemma: analogous Lemma A1 in Bai and Ng (2006) IV}.
\end{proof}

\begin{lemma}\label{lemma: IV EHW consistent denominator and numerator}
Under Assumptions \ref{as: factor dynamics}, part (i) of \ref{as: IV restrict} and \ref{as: IV Regression}, as $N,T\rightarrow\infty$ with $\sqrt{T}/N\rightarrow0$, 
\begin{enumerate}[
    label=(\arabic*),
    leftmargin=*,
    itemsep=0.2em,
    topsep=0em,
    parsep=0pt
]
    \item \label{lemma: IV EHW denominator}
    $\frac{1}{T}\sum_{t=1}^{T}
    \hat{\tilde{z}}_{F,t}\hat{\tilde{x}}_{F,t}
    =
    \frac{1}{T}\sum_{t=1}^{T}
    \tilde{z}_{F,t}\tilde{x}_{F,t} +o_p(1)$;
    \item \label{lemma: IV EHW numerator}
    $\frac{1}{T}\sum_{t=1}^{T}
    (\hat{\tilde{z}}_{F,t}\hat{\tilde{e}}_{t+h}^{FA})^2
    =
    \frac{1}{T}\sum_{t=1}^{T}
    (\tilde{z}_{F,t}\tilde{e}_{t+h}^{FA})^2 +o_p(1)$.
\end{enumerate}
\end{lemma}

\begin{proof}
    See Online Appendix \ref{online apx: proof of lemma: IV EHW consistent denominator and numerator}.
\end{proof}

\begin{lemma}\label{lemma: LP-IV EHW consistent denominator and numerator}
Under Assumptions \ref{as: informational equivalence}, \ref{as: IV restrict} and \ref{as: LP-IV Regression}, as $T\rightarrow\infty$,
\begin{enumerate}[
    label=(\arabic*),
    leftmargin=*,
    itemsep=0.2em,
    topsep=0em,
    parsep=0pt
]
    \item \label{lemma: LP-IV EHW denominator}
    $\frac{1}{T}\sum_{t=1}^{T}
    \hat{\tilde{z}}_{w,t}\hat{\tilde{x}}_{w,t}
    =
    \frac{1}{T}\sum_{t=1}^{T}
    \tilde{z}_{w,t}\tilde{x}_{w,t}
    +o_p(1)$;
    \item \label{lemma: LP-IV EHW numerator}
    $\frac{1}{T}\sum_{t=1}^{T}
    (\hat{\tilde{z}}_{w,t}\hat{\tilde{e}}_{t+h}^{LP})^2
    =
    \frac{1}{T}\sum_{t=1}^{T}
    (\tilde{z}_{w,t}\tilde{e}_{t+h}^{LP})^2
    +o_p(1)$.
\end{enumerate}
\end{lemma}

\begin{proof}
    See Online Appendix \ref{online apx: proof of lemma: LP-IV EHW consistent denominator and numerator}.
\end{proof}

\begin{lemma}\label{lemma: aLP-IV EHW consistent denominator and numerator}
Suppose Assumptions \ref{as: informational equivalence} and \ref{as: IV restrict} hold. In addition, Assumption \ref{as: LP-IV Regression} holds for $w_t^a$ and $e_{t+h}^{aLP}$. As $T\rightarrow\infty$,
\begin{enumerate}[
    label=(\arabic*),
    leftmargin=*,
    itemsep=0.2em,
    topsep=0em,
    parsep=0pt
]
    \item \label{lemma: aLP-IV EHW consistent denominator}
    $\frac{1}{T}\sum_{t=1}^{T}
    \hat{\tilde{z}}_{w^a,t}\hat{\tilde{x}}_{w^a,t}
    =
    \frac{1}{T}\sum_{t=1}^{T}
    \tilde{z}_{w^a,t}\tilde{x}_{w^a,t}
    +o_p(1)$;
    
    \item \label{lemma: aLP-IV EHW consistent numerator}
    $\frac{1}{T}\sum_{t=1}^{T}
    (\hat{\tilde{z}}_{w^a,t}\hat{\tilde{e}}_{t+h}^{aLP})^2
    =
    \frac{1}{T}\sum_{t=1}^{T}
    (\tilde{z}_{w^a,t}\tilde{e}_{t+h}^{aLP})^2
    +o_p(1)$.
\end{enumerate}
\end{lemma}

\begin{proof}
    See Online Appendix \ref{online apx: proof of lemma: aLP-IV EHW consistent denominator and numerator}.
\end{proof}

\begin{lemma}\label{lemma: sample projections with estimated factors}
Let $x$, $Z$, $F$, and $\hat{F}$ stack $x_t$, $z_t$, $F_t'$, and $\hat{F}_t'$. Under Assumptions \ref{as: factor dynamics}, \ref{as: IV in FA-LP-IV} and \ref{as: IV Regression}, allowing $\kappa$ to depend on $T$ and $\Sigma_{mD}$ to be singular in the limit, as $N,T\rightarrow\infty$, for $a,b\in\{x,Z\}$, $\frac{1}{T}a'M_{\hat{F}}b=\frac{1}{T}a'M_Fb+O_p(\delta_{NT}^{-2})$.
\end{lemma}

\begin{proof}
    See Online Appendix \ref{online apx: proof of lemma: sample projections with estimated factors}.
\end{proof}

Let $F_t^a = (F_t', x_{t-1}, y_{t-1}, \dots, x_{t-p}, y_{t-p})'$. Let $\hat{\beta}_{h,IV}^{aFA}$ and $e_{t+h}^{aFA}$ denote the estimator and the error term of FA-LP-IV augmented with $p$ lags of $x_t$ and $y_t$ as controls.

\begin{corollary}\label{corollary: efficieny gains of aFA-LP relative to aLP-IV}
    Suppose Assumptions \ref{as: informational equivalence}, \ref{as: IV restrict} and \ref{as: AR(p) for v_t} hold. In addition, suppose part~\ref{as: BaiNg assumptions_reg} of Assumption~\ref{as: IV Regression} holds with $(F_t^a,e_{t+h}^{aFA})$ in place of $(F_t,e_{t+h})$, Assumption~\ref{as: LP-IV Regression} holds with $(w_t^a,e_{t+h}^{aLP})$ in place of $(w_t,e_{t+h}^{LP})$, and $\mathbb{E}[(z_t\epsilon_{1,t}, \, z_t^2)'\mid\{\epsilon_{j,s}\}_{(j,s)\neq(1,t)},\{v_s\}_s,\{z_s\}_{s\neq t}]=(\kappa, \, \mathbb{E}[z_t^2])'$. As $N,T\rightarrow\infty$ with $\sqrt{T}/N\rightarrow0$,
    \begin{equation}
        \operatorname{aVar}(\hat{\beta}_{h,IV}^{aFA})
        \leq
        \operatorname{aVar}(\hat{\beta}_{h,IV}^{aLP}).
    \end{equation}
\end{corollary}

\begin{proof}
    See Online Appendix \ref{online apx: proof of corollary: efficieny gains of aFA-LP relative to aLP-IV}.
\end{proof}

\begin{corollary}\label{corollary: stronger identification of aFA-LP-IV than LP-IV}
    Suppose Assumptions \ref{as: informational equivalence}, \ref{as: IV restrict} and \ref{as: AR(p) for v_t} hold along the local-to-zero sequence $\pi=C_r/\sqrt{T}$, allowing $\kappa$ in Assumption~\ref{as: IV restrict} to depend on $T$. In addition, suppose part~\ref{as: BaiNg assumptions_reg} of Assumption~\ref{as: IV Regression} holds with $(F_t^a,e_{t+h}^{aFA})$ in place of $(F_t,e_{t+h})$, and Assumption~\ref{as: LP-IV Regression} holds, allowing $\Sigma_{mD}$ and $\Sigma_{m_wD_w}$ to be singular in the limit. As $N,T\rightarrow\infty$ with $\sqrt{T}/N\rightarrow0$,
    \begin{equation}\label{eq: larger concentration parameter of aFA-LP-IV than LP_IV}
        \operatorname{plim}\,\mu_{a\hat{F}}^2\geq\operatorname{plim}\,\mu_w^2,
    \end{equation}
    where $\mu_{a\hat{F}}^2=\pi^2Z'M_{\hat{F}^a}Z/\sigma_{\tilde{\xi}_{a\hat{F}}}^2$ is the concentration parameter of FA-LP-IV with augmented control vector $\hat{F}_t^a=(\hat{F}_t', x_{t-1}, y_{t-1}, \dots, x_{t-p}, y_{t-p})'$, and  $\sigma_{\tilde{\xi}_{a\hat{F}}}^2=(x-\pi Z)'M_{\hat{F}^a}(x-\pi Z)/T$.
\end{corollary}

\begin{proof}
    See Online Appendix \ref{online apx: proof of corollary: stronger identification of aFA-LP-IV than LP-IV}.
\end{proof}

\section{Proofs}

\subsection{Proof of Theorem \ref{theorem: Consistency and Asymptotic Normality of FA-LP-IV estimator}}
\label{apx: proof of theorem Consistency and Asymptotic Normality of FA-LP-IV estimator}

\begin{proof}
Throughout, we suppress the distinction between $T$ and $T-h$ for fixed $h$, and all limits are taken as $N,T\rightarrow\infty$ with $\sqrt{T}/N\rightarrow0$. Let $\delta_{NT}^2=\min\{N,T\}$, and note that $\sqrt{T}\delta_{NT}^{-2}=\max\{\sqrt{T}/N,\,T^{-1/2}\}\rightarrow0$. The proof proceeds in five steps.

\runinhead{Step 1: The population moment condition.}
Write the VAR($p$) in Assumption \ref{as: factor dynamics} in companion form, $\mathbf{f}_t=\mathbf{C}\mathbf{f}_{t-1}+J'G\epsilon_t$, where $\mathbf{f}_t=(f_t',\dots,f_{t-p+1}')'$, $\mathbf{C}$ is the companion matrix, and $J=(I_{N_f},0,\dots,0)$. Since $\mathbf{f}_{t-1}=F_t$, iterating forward gives
\begin{equation}
    f_{t+h}
    =
    J\mathbf{C}^{h+1}F_t
    +
    \sum_{j=0}^{h}\Theta_jG\epsilon_{t+h-j},
    \qquad
    \Theta_j=J\mathbf{C}^{j}J'.
\end{equation}
Because $y_t$ and $x_t$ are elements of $X_t$, equation \eqref{eq: DFM measure} gives $y_{t+h}=\lambda_y'f_{t+h}+v_{y,t+h}$ and $x_t=\lambda_x'f_t+v_{x,t}$. Let $\iota_1$ denote the first unit vector. The unit-effect normalization states $\lambda_x'G\iota_1=1$, and the impulse response of interest is $\beta_h=\lambda_y'\Theta_hG\iota_1$. Setting $\alpha_h'=\lambda_y'J\mathbf{C}^{h+1}-\beta_h\lambda_x'J\mathbf{C}$, the error term in equation \eqref{eq: true_FA-LP} is
\begin{equation}\label{eq: FA-LP error decomposition}
    e_{t+h}
    =
    \bigl(\lambda_y'\Theta_hG-\beta_h\lambda_x'G\bigr)\epsilon_t
    +
    \sum_{j=0}^{h-1}\lambda_y'\Theta_jG\epsilon_{t+h-j}
    +
    v_{y,t+h}-\beta_hv_{x,t},
\end{equation}
where the first element of $\lambda_y'\Theta_hG-\beta_h\lambda_x'G$ is zero since $(\lambda_y'\Theta_hG-\beta_h\lambda_x'G)\iota_1=\beta_h-\beta_h\lambda_x'G\iota_1=0$ by the definition of $\beta_h$ and the unit-effect normalization.
Hence $e_{t+h}$ depends only on the non-target contemporaneous shocks $\epsilon_{-1,t}$, the future shocks $\epsilon_{t+1},\dots,\epsilon_{t+h}$, and the measurement errors $v_{y,t+h}$ and $v_{x,t}$.

We now show $\mathbb{E}[D_te_{t+h}]=0$. Since $F_t$ depends only on past structural shocks, Assumption \ref{as: factor dynamics} and equation \eqref{eq: FA-LP error decomposition} give $\mathbb{E}[F_te_{t+h}]=0$. Parts (ii)--(iv) of Assumption \ref{as: IV in FA-LP-IV} give $\mathbb{E}[\tilde{z}_{F,t}e_{t+h}]=0$. Since $\mathcal{P}(z_t|F_t)$ is a linear combination of $F_t$, $\mathbb{E}[z_te_{t+h}]=\mathbb{E}[\tilde{z}_{F,t}e_{t+h}]=0$. Thus $\mathbb{E}[D_te_{t+h}]=0$. Since $\Sigma_{mD}$ is nonsingular, the population IV coefficient vector in the infeasible regression with $F_t$ observed is $(\beta_h,\alpha_h')'$.

\runinhead{Step 2: Decomposition of the estimator.}
Define $\Phi=\operatorname{diag}(1,H_F)$ and $q_t=(0,(\hat{F}_t-H_FF_t)')'$, so that
\begin{equation}
    \hat{m}_t=\Phi m_t+q_t,
    \qquad
    \hat{D}_t=\Phi D_t+q_t.
\end{equation}
Let $\hat{m}$, $\hat{D}$ and $Y$ stack $\hat{m}_t'$, $\hat{D}_t'$ and $y_{t+h}$, respectively. Since $\hat{m}_t'\psi=\beta_hx_t+\alpha_h'H_F^{-1}\hat{F}_t$, equation \eqref{eq: true_FA-LP} can be written as $y_{t+h}=\hat{m}_t'\psi+e_{t+h}+r_t$ with $r_t=\alpha_h'H_F^{-1}(H_FF_t-\hat{F}_t)$. As the model is just identified, the 2SLS estimator can be written as $\hat{\psi}_{IV}=(\hat{D}'\hat{m})^{-1}\hat{D}'Y$. Hence
\begin{equation}\label{eq: decomposition in derivation of asymptotic normality}
    \sqrt{T}(\hat{\psi}_{IV}-\psi)
    =
    \Bigl(\frac{1}{T}\hat{D}'\hat{m}\Bigr)^{-1}
    \Bigl[
    \underbrace{\frac{1}{\sqrt{T}}\sum_{t=1}^{T}\hat{D}_te_{t+h}}_{\textbf{$I$}}
    +
    \underbrace{\frac{1}{\sqrt{T}}\sum_{t=1}^{T}\hat{D}_tr_t}_{\textbf{$II$}}
    \Bigr].
\end{equation}

\runinhead{Step 3: The sample moment matrix.}
With the principal components ordered by decreasing eigenvalue and their signs suitably normalized, \cite{Bai2003} gives $T^{-1}\hat{f}'f\overset{p}{\rightarrow}Q$ for a deterministic nonsingular matrix $Q$. The definition of $H$ then gives $H\overset{p}{\rightarrow}V^{-1}Q\Sigma_{\Lambda}$. Hence $\Phi\overset{p}{\rightarrow}\Phi_0$ with $\Phi_0$ nonsingular, and $\|H_F^{-1}\|=O_p(1)$. Expanding,
\begin{equation}
    \frac{1}{T}\hat{D}'\hat{m}
    =
    \Phi\Bigl(\frac{1}{T}\sum_{t=1}^{T}D_tm_t'\Bigr)\Phi'
    +
    \Phi\,\frac{1}{T}\sum_{t=1}^{T}D_tq_t'
    +
    \frac{1}{T}\sum_{t=1}^{T}q_tm_t'\,\Phi'
    +
    \frac{1}{T}\sum_{t=1}^{T}q_tq_t'.
\end{equation}
The last three terms are $O_p(\delta_{NT}^{-2})$ by parts \ref{lemma A1 in Bai and Ng IV: 1}, \ref{lemma A1 in Bai and Ng IV: 2}, and \ref{lemma A1 in Bai and Ng IV: 5} of Lemma \ref{lemma: analogous Lemma A1 in Bai and Ng (2006) IV}. Assumption \ref{as: IV Regression} and the continuous mapping theorem then give
\begin{equation}\label{eq: plim IV second moment revised}
    \frac{1}{T}\hat{D}'\hat{m}
    \overset{p}{\rightarrow}
    \Phi_0\Sigma_{Dm}\Phi_0',
\end{equation}
which is nonsingular because $\Sigma_{Dm}=\Sigma_{mD}'$ and $\Phi_0$ are nonsingular.

\runinhead{Step 4: Factor estimation error is negligible.}
Since $r_t=-\alpha_h'H_F^{-1}(\hat{F}_t-H_FF_t)$,
\begin{equation}
    \textbf{$II$}
    =
    -\sqrt{T}\,
    \Bigl[\frac{1}{T}\sum_{t=1}^{T}\hat{D}_t(\hat{F}_t-H_FF_t)'\Bigr]
    H_F^{-1\prime}\alpha_h.
\end{equation}
The first row of the bracketed matrix is $T^{-1}\sum_t z_t(\hat{F}_t-H_FF_t)'=O_p(\delta_{NT}^{-2})$ by part \ref{lemma A1 in Bai and Ng IV: 5} of Lemma \ref{lemma: analogous Lemma A1 in Bai and Ng (2006) IV}, and the remaining rows are $T^{-1}\sum_t\hat{F}_t(\hat{F}_t-H_FF_t)'=O_p(\delta_{NT}^{-2})$ by part \ref{lemma A1 in Bai and Ng IV: 3} of Lemma \ref{lemma: analogous Lemma A1 in Bai and Ng (2006) IV}. Because $\|H_F^{-1}\|=O_p(1)$ and $\alpha_h$ is fixed, $\textbf{$II$}=O_p(\sqrt{T}\delta_{NT}^{-2})=o_p(1)$.

\runinhead{Step 5: Central limit theorem.}
Using $\hat{D}_t=\Phi D_t+q_t$,
\begin{equation}
    \textbf{$I$}
    =
    \Phi\frac{1}{\sqrt{T}}\sum_{t=1}^{T}D_te_{t+h}
    +
    \sqrt{T}\,\frac{1}{T}\sum_{t=1}^{T}q_te_{t+h}.
\end{equation}
The second term is $O_p(\sqrt{T}\delta_{NT}^{-2})=o_p(1)$ by part \ref{lemma A1 in Bai and Ng IV: 4} of Lemma \ref{lemma: analogous Lemma A1 in Bai and Ng (2006) IV}. By Step 1, $D_te_{t+h}$ has mean zero, so the central limit theorem in Assumption \ref{as: IV Regression}, $\Phi\overset{p}{\rightarrow}\Phi_0$, and Slutsky's theorem give $\textbf{$I$}\overset{d}{\rightarrow}\Phi_0\,\mathcal{N}(0,\Omega_{De,h})$.\\
Combining Steps 2--5 with Slutsky's theorem,
\begin{equation}
    \sqrt{T}(\hat{\psi}_{IV}-\psi)
    \overset{d}{\rightarrow}
    (\Phi_0\Sigma_{Dm}\Phi_0')^{-1}\Phi_0\,\mathcal{N}(0,\Omega_{De,h})
    =
    \mathcal{N}(0,\Sigma_{\psi}^{IV}),
\end{equation}
where $\Sigma_{\psi}^{IV}={\Phi_0'}^{-1}\Sigma_{Dm}^{-1}\Omega_{De,h}\Sigma_{mD}^{-1}\Phi_0^{-1}$. Because the first diagonal element of $\Phi_0$ is one, the limiting distribution of $\hat{\beta}_{h,IV}^{FA}$ coincides with that of the infeasible IV estimator that uses the true factors $F_t$. This completes the proof.
\end{proof}

\subsection{Proof of Proposition \ref{ps: weaker exogeneity requirement for IV}}
\label{apx: proof of proposition weaker exogeneity requirement for IV}

\begin{proof}
    By equation \eqref{eq: FA-LP error decomposition},
    \begin{equation}\label{eq: residualized errors in FA-LP}
        e_{t+h}=v_{y,t+h}-\beta_hv_{x,t}+\omega_0'\epsilon_{-1,t}+\sum_{l=1}^{h}\omega_l'\epsilon_{t+l},
    \end{equation}
    where $\omega_0$ and $\omega_l$ are the corresponding coefficient vectors. Under Assumptions \ref{as: factor dynamics} and \ref{as: informational equivalence}, both $F_t$ and $w_t$ are orthogonal to $\epsilon_{-1,t}$ and $\epsilon_{t+1},\dots,\epsilon_{t+h}$. Since $\tilde{z}_{w,t}-\tilde{z}_{F,t}=\mathcal{P}(z_t|F_t)-\mathcal{P}(z_t|w_t)$, parts (ii)--(iii) of Assumption \ref{as: IV in FA-LP-IV} imply that $\tilde{z}_{w,t}$ is orthogonal to these shocks.

    Using $\alpha_h'F_t=\gamma'w_t^*$, $w_t=w_t^*+v_{w,t}$, and the population LP-IV moment $\mathbb{E}[w_te_{t+h}^{LP}]=0$, equations \eqref{eq: true_FA-LP} and \eqref{eq: LP} give
    \begin{equation}\label{eq: residualized errors in LP}
        \tilde{e}_{t+h}^{LP}=(\beta_h-\beta_h^{LP})x_t+e_{t+h}+(\gamma-\gamma_w)'w_t^*-\gamma_w'v_{w,t}.
    \end{equation}
    Multiplying by $\tilde{z}_{w,t}$ and using $\mathbb{E}[\tilde{z}_{w,t}\tilde{e}_{t+h}^{LP}]=0$ and $\mathbb{E}[\tilde{z}_{w,t}w_t]=0$ gives
    \begin{equation*}
         (\beta_h^{LP}-\beta_h)\mathbb{E}[\tilde{x}_{w,t}\tilde{z}_{w,t}]
         =\mathbb{E}\Bigl[(v_{y,t+h}-\beta_hv_{x,t}+\gamma'w_t^*)\tilde{z}_{w,t}\Bigr].
    \end{equation*}
    The result follows since $\mathbb{E}[\tilde{x}_{w,t}\tilde{z}_{w,t}]\neq0$.
\end{proof}

\subsection{Proof of Proposition \ref{ps: valid EHW inference IV}}
\label{apx: proof of proposition valid EHW inference IV}

\begin{proof}
Throughout, we suppress the distinction between $T$ and $T-h$ for fixed $h$. For FA-LP-IV, limits are taken as $N,T\rightarrow\infty$ with $\sqrt{T}/N\rightarrow0$; for LP-IV, as $T\rightarrow\infty$. We write $\tilde{e}_{t+h}^{FA}$ for the population residual of FA-LP-IV, so $\tilde{e}_{t+h}^{FA}=e_{t+h}$ because $\mathbb{E}[F_te_{t+h}]=0$. All moments below are finite by the respective regression assumptions and H\"older's inequality.

For FA-LP-IV, we use only part (i) of Assumption~\ref{as: IV restrict}, which implies that $\tilde{z}_{F,t}$ is orthogonal to $w_t^*$, $v_{y,t+h}$ and $v_{x,t}$. For LP-IV, we additionally impose part (ii), so that $\tilde{z}_{w,t}=\tilde{z}_{F,t}=z_t$ by equation \eqref{eq: residualized IV}. Hence the same orthogonality conditions hold for $\tilde{z}_{w,t}$. Since Assumption~\ref{as: IV restrict} and the unit-effect normalization give $\mathbb{E}[\tilde{x}_{w,t}\tilde{z}_{w,t}]=\kappa\neq0$, Proposition~\ref{ps: weaker exogeneity requirement for IV} implies $\beta_h^{LP}=\beta_h$.

\runinhead{Step 1. Long-run variances of the IV scores.}
The IV scores $\tilde{z}_{F,t}\tilde{e}_{t+h}^{FA}$ and $\tilde{z}_{w,t}\tilde{e}_{t+h}^{LP}$ are linear combinations of $D_te_{t+h}$ and $D_{w,t}\tilde{e}_{t+h}^{LP}$, respectively, so they are covariance stationary by Assumptions \ref{as: IV Regression} and \ref{as: LP-IV Regression}. IV validity gives $\mathbb{E}[\tilde{z}_{F,t}\tilde{e}_{t+h}^{FA}]=\mathbb{E}[\tilde{z}_{w,t}\tilde{e}_{t+h}^{LP}]=0$. Their long-run variances are
\begin{align}
    \Omega_{ze,F}
    &=
    \mathbb{V}(\tilde{z}_{F,t}\tilde{e}_{t+h}^{FA})
    +2\sum_{l=1}^{\infty}
    \operatorname{Cov}\bigl(\tilde{z}_{F,t}\tilde{e}_{t+h}^{FA},\,\tilde{z}_{F,t-l}\tilde{e}_{t+h-l}^{FA}\bigr),\\
    \Omega_{ze,w}
    &=
    \mathbb{V}(\tilde{z}_{w,t}\tilde{e}_{t+h}^{LP})
    +2\sum_{l=1}^{\infty}
    \operatorname{Cov}\bigl(\tilde{z}_{w,t}\tilde{e}_{t+h}^{LP},\,\tilde{z}_{w,t-l}\tilde{e}_{t+h-l}^{LP}\bigr),
\end{align}
where $\mathbb{V}(\cdot)$ denotes the population variance.

\textit{Case $l\geq1$ for FA-LP-IV.} By equation \eqref{eq: FA-LP error decomposition}, neither $\tilde{e}_{t+h}^{FA}$ nor $\tilde{e}_{t+h-l}^{FA}$ contains $\epsilon_{1,t-l}$. Specifically, $\tilde{e}_{t+h}^{FA}$ depends only on structural shocks dated $t$ or later and measurement errors, while the coefficient on $\epsilon_{1,t-l}$ in $\tilde{e}_{t+h-l}^{FA}$ is zero by the unit-effect normalization. By part (i) of Assumption~\ref{as: IV restrict}, the law of iterated expectations gives
\begin{align}
    \operatorname{Cov}\bigl(\tilde{z}_{F,t}\tilde{e}_{t+h}^{FA},\,\tilde{z}_{F,t-l}\tilde{e}_{t+h-l}^{FA}\bigr)
    &=
    \mathbb{E}\bigl[\tilde{z}_{F,t}\tilde{e}_{t+h}^{FA}\tilde{z}_{F,t-l}\tilde{e}_{t+h-l}^{FA}\bigr]
    \notag\\
    &=
    \mathbb{E}\bigl[\tilde{z}_{F,t}\tilde{e}_{t+h}^{FA}\mathbb{E}[\tilde{z}_{F,t-l}|\tilde{z}_{F,t},\tilde{e}_{t+h}^{FA},\tilde{e}_{t+h-l}^{FA}]\tilde{e}_{t+h-l}^{FA}\bigr]
    =0.
\end{align}

\textit{Case $l>h$ for LP-IV.} By equation \eqref{eq: residualized errors in LP}, the additional terms $(\gamma-\gamma_w)'w_t^*-\gamma_w'v_{w,t}$ in $\tilde{e}_{t+h}^{LP}$ depend only on structural shocks dated earlier than $t$ and measurement errors. Hence $\tilde{e}_{t+h}^{LP}$ does not contain $\epsilon_{1,t}$. Since $t+h-l<t$, neither does $\tilde{e}_{t+h-l}^{LP}$. By equation \eqref{eq: residualized IV} and part (i) of Assumption~\ref{as: IV restrict}, 
\begin{align}
    \operatorname{Cov}\bigl(\tilde{z}_{w,t}\tilde{e}_{t+h}^{LP},\,\tilde{z}_{w,t-l}\tilde{e}_{t+h-l}^{LP}\bigr)
    &=
    \mathbb{E}\bigl[\tilde{z}_{w,t}\tilde{e}_{t+h}^{LP}\tilde{z}_{w,t-l}\tilde{e}_{t+h-l}^{LP}\bigr]
    \notag\\
    &=
    \mathbb{E}\bigl[\mathbb{E}[\tilde{z}_{w,t}|\tilde{e}_{t+h}^{LP},\tilde{z}_{w,t-l},\tilde{e}_{t+h-l}^{LP}]\tilde{e}_{t+h}^{LP}\tilde{z}_{w,t-l}\tilde{e}_{t+h-l}^{LP}\bigr]
    =0.
\end{align}

\textit{Case $1\leq l\leq h$ for LP-IV.} Since $t-l<t\leq t+h-l$, the shock $\epsilon_{1,t}$ enters $\tilde{e}_{t+h-l}^{LP}$ through $y_{t+h-l}$ with coefficient $\beta_{h-l}$. By equations \eqref{eq: FA-LP error decomposition} and \eqref{eq: residualized errors in LP}, neither $\tilde{e}_{t+h}^{LP}$ nor $\tilde{e}_{t+h-l}^{LP}-\beta_{h-l}\epsilon_{1,t}$ contains $\epsilon_{1,t}$. Hence, by equation \eqref{eq: residualized IV} and part (i) of Assumption~\ref{as: IV restrict}, 
$\mathbb{E}\bigl[\tilde{z}_{w,t}\tilde{e}_{t+h}^{LP}\tilde{z}_{w,t-l}(\tilde{e}_{t+h-l}^{LP}-\beta_{h-l}\epsilon_{1,t})\bigr]=0$.
It follows that
\begin{equation}
    \operatorname{Cov}\bigl(\tilde{z}_{w,t}\tilde{e}_{t+h}^{LP},\,\tilde{z}_{w,t-l}\tilde{e}_{t+h-l}^{LP}\bigr)
    =
    \mathbb{E}\bigl[\tilde{z}_{w,t}\tilde{e}_{t+h}^{LP}\tilde{z}_{w,t-l}\tilde{e}_{t+h-l}^{LP}\bigr]
    =
    \beta_{h-l}\mathbb{E}\bigl[\tilde{z}_{w,t}\epsilon_{1,t}\tilde{z}_{w,t-l}\tilde{e}_{t+h}^{LP}\bigr].
\end{equation}
Unlike FA-LP-IV, this expression can be nonzero  because $\tilde{e}_{t+h}^{LP}$ can contain $\epsilon_{1,t-l}$ through $(\gamma-\gamma_w)'w_t^*$. Without measurement error in the controls, $\tilde{e}_{t+h}^{LP}=\tilde{e}_{t+h}^{FA}$ and the expression is zero.

Combining the three cases, the long-run variances simplify to
\begin{align}
    \Omega_{ze,F}
    &=
    \mathbb{E}\bigl[(\tilde{z}_{F,t}\tilde{e}_{t+h}^{FA})^2\bigr],
    \label{eq: long-run variance of IV scores F}\\
    \Omega_{ze,w}
    &=
    \mathbb{E}\bigl[(\tilde{z}_{w,t}\tilde{e}_{t+h}^{LP})^2\bigr]
    +2\sum_{l=1}^{h}
    \operatorname{Cov}\bigl(\tilde{z}_{w,t}\tilde{e}_{t+h}^{LP},\,\tilde{z}_{w,t-l}\tilde{e}_{t+h-l}^{LP}\bigr).
    \label{eq: long-run variance of IV scores w}
\end{align}

\runinhead{Step 2. Correct coverage for FA-LP-IV.}
Since $\tilde{z}_{F,t}$ is orthogonal to $F_t$, part (i) of Assumption~\ref{as: IV restrict} and the unit-effect normalization give
\begin{equation}
    \mathbb{E}[\tilde{x}_{F,t}\tilde{z}_{F,t}]
    =
    \mathbb{E}[x_t\tilde{z}_{F,t}]
    =
    \mathbb{E}[\epsilon_{1,t}\tilde{z}_{F,t}]
    =
    \kappa \neq0.
\end{equation}
Moreover, $\Omega_{ze,F}>0$ because $\tilde{z}_{F,t}\tilde{e}_{t+h}^{FA}$ is a nonzero linear combination of $D_te_{t+h}$, whose long-run covariance matrix $\Omega_{De,h}$ is positive definite. By the FWL theorem, the first diagonal element of $\Sigma_{\psi}^{IV}$ in Theorem \ref{theorem: Consistency and Asymptotic Normality of FA-LP-IV estimator} equals $\Omega_{ze,F}/\mathbb{E}[\tilde{x}_{F,t}\tilde{z}_{F,t}]^2$, so
\begin{equation}\label{eq: IV EHW coefficient CLT}
    \sqrt{T}(\hat{\beta}_{h,IV}^{FA}-\beta_h)
    \overset{d}{\rightarrow}
    \mathcal{N}\left(0,\frac{\Omega_{ze,F}}{\mathbb{E}[\tilde{x}_{F,t}\tilde{z}_{F,t}]^2}\right).
\end{equation}
By Lemma \ref{lemma: IV EHW consistent denominator and numerator} and the laws of large numbers in Assumption \ref{as: IV Regression},
\begin{equation}
    T\,\widehat{\operatorname{se}}^2_{\operatorname{EHW}}(\hat{\beta}_{h,IV}^{FA})
    =
    \frac{\frac{1}{T}\sum_{t=1}^{T}(\hat{\tilde{z}}_{F,t}\hat{\tilde{e}}_{t+h}^{FA})^2}
         {\bigl(\frac{1}{T}\sum_{t=1}^{T}\hat{\tilde{z}}_{F,t}\hat{\tilde{x}}_{F,t}\bigr)^2}
    \overset{p}{\rightarrow}
    \frac{\mathbb{E}[(\tilde{z}_{F,t}\tilde{e}_{t+h}^{FA})^2]}{\mathbb{E}[\tilde{x}_{F,t}\tilde{z}_{F,t}]^2}
    =
    \frac{\Omega_{ze,F}}{\mathbb{E}[\tilde{x}_{F,t}\tilde{z}_{F,t}]^2},
\end{equation}
where the last equality is by equation \eqref{eq: long-run variance of IV scores F}. Combining this with equation \eqref{eq: IV EHW coefficient CLT}, Slutsky's theorem gives
\begin{equation}
    \frac{\hat{\beta}_{h,IV}^{FA}-\beta_h}{\widehat{\operatorname{se}}_{\operatorname{EHW}}(\hat{\beta}_{h,IV}^{FA})}
    \overset{d}{\rightarrow}\mathcal{N}(0,1),
\end{equation}
and therefore
\begin{equation}
    \mathbb{P}\bigl(\beta_h\in\hat{C}_{IV}^{FA}(h,\tau)\bigr)
    =
    \mathbb{P}\left(\left|\frac{\hat{\beta}_{h,IV}^{FA}-\beta_h}{\widehat{\operatorname{se}}_{\operatorname{EHW}}(\hat{\beta}_{h,IV}^{FA})}\right|\leq c_{1-\tau/2}\right)
    \rightarrow1-\tau.
\end{equation}

\runinhead{Step 3. Incorrect coverage for LP-IV in general.}
By equation \eqref{eq: residualized IV} and the same argument as in Step 2,
\begin{equation}
    \mathbb{E}[\tilde{x}_{w,t}\tilde{z}_{w,t}]
    =
    \mathbb{E}[x_t\tilde{z}_{w,t}]
    =
    \mathbb{E}[\epsilon_{1,t}\tilde{z}_{w,t}]
    =
    \kappa \neq0.
\end{equation}
Let $\hat{\gamma}_{zw}$ denote the sample projection coefficient of $z_t$ on $w_t$, with population counterpart $\gamma_{zw}$. Using the sample orthogonality condition $\sum_{t=1}^{T}w_t\hat{\tilde{z}}_{w,t}=0$, the FWL theorem gives
\begin{equation}
    \sqrt{T}(\hat{\beta}_{h,IV}^{LP}-\beta_h)
    =
    \frac{\frac{1}{\sqrt{T}}\sum_{t=1}^{T}\hat{\tilde{z}}_{w,t}\tilde{e}_{t+h}^{LP}}
         {\frac{1}{T}\sum_{t=1}^{T}\hat{\tilde{z}}_{w,t}\hat{\tilde{x}}_{w,t}}
    =
    \frac{(1,-\hat{\gamma}_{zw}')\frac{1}{\sqrt{T}}\sum_{t=1}^{T}D_{w,t}\tilde{e}_{t+h}^{LP}}
         {\frac{1}{T}\sum_{t=1}^{T}\hat{\tilde{z}}_{w,t}\hat{\tilde{x}}_{w,t}},
\end{equation}
where the last equality is by $\hat{\tilde{z}}_{w,t}=z_t-\hat{\gamma}_{zw}'w_t=(1,-\hat{\gamma}_{zw}')D_{w,t}$. Assumption \ref{as: LP-IV Regression} implies $\hat{\gamma}_{zw}\overset{p}{\rightarrow}\gamma_{zw}$ and, together with part \ref{lemma: LP-IV EHW denominator} of Lemma \ref{lemma: LP-IV EHW consistent denominator and numerator}, convergence of the denominator to $\mathbb{E}[\tilde{x}_{w,t}\tilde{z}_{w,t}]\neq0$. Combining these results with the central limit theorem in Assumption \ref{as: LP-IV Regression}, Slutsky's theorem yields
\begin{equation}\label{eq: LP-IV EHW coefficient CLT}
    \sqrt{T}(\hat{\beta}_{h,IV}^{LP}-\beta_h)
    \overset{d}{\rightarrow}
    \mathcal{N}\left(0,\frac{\Omega_{ze,w}}{\mathbb{E}[\tilde{x}_{w,t}\tilde{z}_{w,t}]^2}\right),
\end{equation}
where $\Omega_{ze,w}$ is given in equation \eqref{eq: long-run variance of IV scores w}. By Lemma \ref{lemma: LP-IV EHW consistent denominator and numerator} and Assumption \ref{as: LP-IV Regression},
\begin{equation}
    T\,\widehat{\operatorname{se}}_{\operatorname{EHW}}^2(\hat{\beta}_{h,IV}^{LP})
    =
    \frac{\frac{1}{T}\sum_{t=1}^{T}(\hat{\tilde{z}}_{w,t}\hat{\tilde{e}}_{t+h}^{LP})^2}
         {\bigl(\frac{1}{T}\sum_{t=1}^{T}\hat{\tilde{z}}_{w,t}\hat{\tilde{x}}_{w,t}\bigr)^2}
    \overset{p}{\rightarrow}
    \frac{\mathbb{E}[(\tilde{z}_{w,t}\tilde{e}_{t+h}^{LP})^2]}{\mathbb{E}[\tilde{x}_{w,t}\tilde{z}_{w,t}]^2}.
\end{equation}
Combining this result with equation \eqref{eq: LP-IV EHW coefficient CLT}, Slutsky's theorem gives
\begin{equation}
    \frac{\hat{\beta}_{h,IV}^{LP}-\beta_h}{\widehat{\operatorname{se}}_{\operatorname{EHW}}(\hat{\beta}_{h,IV}^{LP})}
    \overset{d}{\rightarrow}
    \mathcal{N}\left(0,\frac{\Omega_{ze,w}}{\mathbb{E}[(\tilde{z}_{w,t}\tilde{e}_{t+h}^{LP})^2]}\right).
\end{equation}
By equation \eqref{eq: long-run variance of IV scores w}, the limiting variance differs from one if and only if
\begin{equation}
    \sum_{l=1}^{h}
    \operatorname{Cov}\bigl(\tilde{z}_{w,t}\tilde{e}_{t+h}^{LP},\,\tilde{z}_{w,t-l}\tilde{e}_{t+h-l}^{LP}\bigr)
    \neq0,
\end{equation}
which, by Step 1, can occur for $h\geq1$ when the controls are measured with error. In that case, for $\tau\in(0,1)$,
\begin{equation}
    \mathbb{P}\bigl(\beta_h\in\hat{C}_{IV}^{LP}(h,\tau)\bigr)
    =
    \mathbb{P}\left(\left|\frac{\hat{\beta}_{h,IV}^{LP}-\beta_h}{\widehat{\operatorname{se}}_{\operatorname{EHW}}(\hat{\beta}_{h,IV}^{LP})}\right|\leq c_{1-\tau/2}\right)
    \rightarrow1-\tau_h\neq1-\tau,
\end{equation}
where $1-\tau_h$ is the probability that a mean-zero normal random variable with variance $\Omega_{ze,w}/\mathbb{E}[(\tilde{z}_{w,t}\tilde{e}_{t+h}^{LP})^2]$ lies in $[-c_{1-\tau/2},c_{1-\tau/2}]$. This completes the proof.
\end{proof}

\subsection{Proof of Corollary \ref{corollary: valid EHW inference aLP-IV}}
\label{apx: proof of corollary: valid EHW inference aLP-IV}

\begin{proof}
Throughout, we suppress the distinction between $T$ and $T-h$ for fixed $h$, and all limits are taken as $T\rightarrow\infty$. Let $m_{w^a,t}=(x_t,w_t^{a\prime})'$ and $D_{w^a,t}=(z_t,w_t^{a\prime})'$ denote the regressors and instruments of aLP-IV. All moments below are finite by Assumption \ref{as: LP-IV Regression} for the augmented regression and H\"older's inequality.

By equation \eqref{eq: residualized IV} and part (i) of Assumption~\ref{as: IV restrict}, $z_t$ is orthogonal to $w_t$, $z_{t-1},\dots,z_{t-h}$, $w_t^*$ and $e_{t+h}$. Hence $ \tilde{z}_{w^a,t}=z_t$. Since $y_{t+h}-\beta_hx_t=\gamma'w_t^*+e_{t+h}$ and $\mathbb{E}[z_tx_t]=\kappa\neq0$ by the unit-effect normalization, the aLP-IV estimand equals $\beta_h$, and the population residual is
\begin{equation}\label{eq: residualized errors in aLP}
    \tilde{e}_{t+h}^{aLP}
    =
    e_{t+h}+\gamma'w_t^*-\mathcal{P}\bigl(e_{t+h}+\gamma'w_t^*\big|w_t^a\bigr).
\end{equation}
By equations \eqref{eq: FA-LP error decomposition} and \eqref{eq: residualized errors in aLP}, $\tilde{e}_{t+h}^{aLP}$ is a linear combination of structural shocks other than $\epsilon_{1,t}$, measurement errors, and lagged instruments $z_{t-1},\dots,z_{t-h}$.

\runinhead{Step 1. Long-run variance of the IV scores.}
The IV score $\tilde{z}_{w^a,t}\tilde{e}_{t+h}^{aLP}$ is a linear combination of $D_{w^a,t}\tilde{e}_{t+h}^{aLP}$, so it is covariance stationary by Assumption \ref{as: LP-IV Regression}. IV validity gives $\mathbb{E}[\tilde{z}_{w^a,t}\tilde{e}_{t+h}^{aLP}]=0$. Its long-run variance is
\begin{equation}
    \Omega_{ze,w^a}
    =
    \mathbb{V}(\tilde{z}_{w^a,t}\tilde{e}_{t+h}^{aLP})
    +2\sum_{l=1}^{\infty}
    \operatorname{Cov}\bigl(\tilde{z}_{w^a,t}\tilde{e}_{t+h}^{aLP},\,\tilde{z}_{w^a,t-l}\tilde{e}_{t+h-l}^{aLP}\bigr).
\end{equation}

\textit{Case $l>h$.} Since $t+h-l<t$, neither $\tilde{e}_{t+h}^{aLP}$ nor $\tilde{e}_{t+h-l}^{aLP}$ contains $\epsilon_{1,t}$. Moreover, both residuals involve only instruments dated before $t$. Hence, by part (i) of Assumption~\ref{as: IV restrict},
\begin{align}
    \operatorname{Cov}\bigl(\tilde{z}_{w^a,t}\tilde{e}_{t+h}^{aLP},\,\tilde{z}_{w^a,t-l}\tilde{e}_{t+h-l}^{aLP}\bigr)
    &=
    \mathbb{E}\bigl[\tilde{z}_{w^a,t}\tilde{e}_{t+h}^{aLP}\tilde{z}_{w^a,t-l}\tilde{e}_{t+h-l}^{aLP}\bigr]
    \notag\\
    &=
    \mathbb{E}\bigl[\mathbb{E}[\tilde{z}_{w^a,t}|\tilde{e}_{t+h}^{aLP},\tilde{z}_{w^a,t-l},\tilde{e}_{t+h-l}^{aLP}]\tilde{e}_{t+h}^{aLP}\tilde{z}_{w^a,t-l}\tilde{e}_{t+h-l}^{aLP}\bigr]
    =0.
\end{align}

\textit{Case $1\leq l\leq h$.} Since $t-l<t\leq t+h-l$, the shock $\epsilon_{1,t}$ enters $\tilde{e}_{t+h-l}^{aLP}$ through $y_{t+h-l}$ with coefficient $\beta_{h-l}$. By equations \eqref{eq: FA-LP error decomposition} and \eqref{eq: residualized errors in aLP}, neither $\tilde{e}_{t+h}^{aLP}$ nor $\tilde{e}_{t+h-l}^{aLP}-\beta_{h-l}\epsilon_{1,t}$ contains $\epsilon_{1,t}$. Hence, by part (i) of Assumption~\ref{as: IV restrict}, $\mathbb{E}\bigl[\tilde{z}_{w^a,t}\mid\tilde{e}_{t+h}^{aLP},\tilde{z}_{w^a,t-l},\tilde{e}_{t+h-l}^{aLP}-\beta_{h-l}\epsilon_{1,t}\bigr]=0$. It follows that
\begin{align}\label{eq: autocovariance of aLP-IV scores}
    \operatorname{Cov}\bigl(\tilde{z}_{w^a,t}\tilde{e}_{t+h}^{aLP},\,\tilde{z}_{w^a,t-l}\tilde{e}_{t+h-l}^{aLP}\bigr)
    &=
    \mathbb{E}\bigl[\tilde{z}_{w^a,t}\tilde{e}_{t+h}^{aLP}\tilde{z}_{w^a,t-l}\tilde{e}_{t+h-l}^{aLP}\bigr]
    \notag\\
    &=
    \beta_{h-l}\mathbb{E}\bigl[\tilde{z}_{w^a,t}\epsilon_{1,t}\tilde{z}_{w^a,t-l}\tilde{e}_{t+h}^{aLP}\bigr].
\end{align}
By equations \eqref{eq: FA-LP error decomposition} and \eqref{eq: residualized errors in aLP}, $\tilde{z}_{w^a,t-l}=z_{t-l}$ and $\tilde{e}_{t+h}^{aLP}$ depend only on structural shocks other than $\epsilon_{1,t}$, measurement errors and lagged instruments. Hence, by the additional moment condition $\mathbb{E}[z_t\epsilon_{1,t}\mid\{\epsilon_{j,s}\}_{(j,s)\neq(1,t)},\{v_s\}_s,\{z_s\}_{s\neq t}]=\kappa$, the law of iterated expectations gives
\begin{align}
    \mathbb{E}\bigl[\tilde{z}_{w^a,t}\epsilon_{1,t}\tilde{z}_{w^a,t-l}\tilde{e}_{t+h}^{aLP}\bigr]
    &=
    \mathbb{E}\Bigl[\mathbb{E}\bigl[\tilde{z}_{w^a,t}\epsilon_{1,t}\mid\tilde{z}_{w^a,t-l},\tilde{e}_{t+h}^{aLP}\bigr]\tilde{z}_{w^a,t-l}\tilde{e}_{t+h}^{aLP}\Bigr]
    \notag\\
    &=
    \kappa\,\mathbb{E}\bigl[\tilde{z}_{w^a,t-l}\tilde{e}_{t+h}^{aLP}\bigr]
    =0,
\end{align}
where the last equality holds because $\tilde{z}_{w^a,t-l}=z_{t-l}$ is an element of $w_t^a$ and $\tilde{e}_{t+h}^{aLP}$ is orthogonal to $w_t^a$.

Combining the two cases,
\begin{equation}
    \Omega_{ze,w^a}
    =
    \mathbb{E}\bigl[(\tilde{z}_{w^a,t}\tilde{e}_{t+h}^{aLP})^2\bigr]
    >0,
\end{equation}
where positivity holds because $\tilde{z}_{w^a,t}\tilde{e}_{t+h}^{aLP}$ is a nonzero linear combination of $D_{w^a,t}\tilde{e}_{t+h}^{aLP}$, whose long-run covariance matrix is positive definite by Assumption \ref{as: LP-IV Regression}.

\runinhead{Step 2. Correct coverage for aLP-IV.}
By the same argument as in Step 2 of the proof of Proposition \ref{ps: valid EHW inference IV}, together with $\mathbb{E}[w_t^a\tilde{z}_{w^a,t}]=0$,
\begin{equation}
    \mathbb{E}[\tilde{x}_{w^a,t}\tilde{z}_{w^a,t}]
    =
    \mathbb{E}[x_t\tilde{z}_{w^a,t}]
    =
    \mathbb{E}[\epsilon_{1,t}\tilde{z}_{w^a,t}]
    =
    \kappa \neq0.
\end{equation}
The FWL argument in Step 3 of the proof of Proposition \ref{ps: valid EHW inference IV}, with $w_t^a$ in place of $w_t$, part \ref{lemma: aLP-IV EHW consistent denominator} of Lemma \ref{lemma: aLP-IV EHW consistent denominator and numerator}, and the central limit theorem in Assumption \ref{as: LP-IV Regression} give
\begin{equation}\label{eq: aLP-IV EHW coefficient CLT}
    \sqrt{T}(\hat{\beta}_{h,IV}^{aLP}-\beta_h)
    \overset{d}{\rightarrow}
    \mathcal{N}\left(0,\frac{\Omega_{ze,w^a}}{\mathbb{E}[\tilde{x}_{w^a,t}\tilde{z}_{w^a,t}]^2}\right).
\end{equation}
By Lemma \ref{lemma: aLP-IV EHW consistent denominator and numerator} and Assumption \ref{as: LP-IV Regression},
\begin{equation}
    T\,\widehat{\operatorname{se}}_{\operatorname{EHW}}^2(\hat{\beta}_{h,IV}^{aLP})
    =
    \frac{\frac{1}{T}\sum_{t=1}^{T}(\hat{\tilde{z}}_{w^a,t}\hat{\tilde{e}}_{t+h}^{aLP})^2}
         {\bigl(\frac{1}{T}\sum_{t=1}^{T}\hat{\tilde{z}}_{w^a,t}\hat{\tilde{x}}_{w^a,t}\bigr)^2}
    \overset{p}{\rightarrow}
    \frac{\mathbb{E}[(\tilde{z}_{w^a,t}\tilde{e}_{t+h}^{aLP})^2]}{\mathbb{E}[\tilde{x}_{w^a,t}\tilde{z}_{w^a,t}]^2}
    =
    \frac{\Omega_{ze,w^a}}{\mathbb{E}[\tilde{x}_{w^a,t}\tilde{z}_{w^a,t}]^2},
\end{equation}
where the last equality follows from Step 1. Combining this with equation \eqref{eq: aLP-IV EHW coefficient CLT}, Slutsky's theorem gives
\begin{equation}
    \frac{\hat{\beta}_{h,IV}^{aLP}-\beta_h}{\widehat{\operatorname{se}}_{\operatorname{EHW}}(\hat{\beta}_{h,IV}^{aLP})}
    \overset{d}{\rightarrow}\mathcal{N}(0,1),
\end{equation}
and therefore
\begin{equation}
    \mathbb{P}\bigl(\beta_h\in\hat{C}_{IV}^{aLP}(h,\tau)\bigr)
    =
    \mathbb{P}\left(\left|\frac{\hat{\beta}_{h,IV}^{aLP}-\beta_h}{\widehat{\operatorname{se}}_{\operatorname{EHW}}(\hat{\beta}_{h,IV}^{aLP})}\right|\leq c_{1-\tau/2}\right)
    \rightarrow1-\tau,
\end{equation}
which completes the proof.
\end{proof}

\subsection{Proof of Corollary \ref{corollary: efficieny gains of FA-LP relative to aLP-IV}}
\label{apx: proof of corollary: efficieny gains of FA-LP relative to aLP-IV}

\begin{proof}
Throughout, we suppress the distinction between $T$ and $T-h$ for fixed $h$. For FA-LP-IV, limits are taken as $N,T\rightarrow\infty$ with $\sqrt{T}/N\rightarrow0$; for aLP-IV, as $T\rightarrow\infty$. By Step 1 of the proof of Proposition \ref{ps: valid EHW inference IV} and Step 1 of the proof of Corollary \ref{corollary: valid EHW inference aLP-IV}, the IV scores of both estimators are serially uncorrelated, so
\begin{align}
    \operatorname{aVar}(\hat{\beta}_{h,IV}^{FA})
    &=
    \frac{\Omega_{ze,F}}{\mathbb{E}[\tilde{x}_{F,t}\tilde{z}_{F,t}]^2}
    =
    \frac{\mathbb{E}\bigl[(\tilde{z}_{F,t}\tilde{e}_{t+h}^{FA})^2\bigr]}{\mathbb{E}[\tilde{x}_{F,t}\tilde{z}_{F,t}]^2},
    \label{eq: avar FA-LP-IV}\\
    \operatorname{aVar}(\hat{\beta}_{h,IV}^{aLP})
    &=
    \frac{\Omega_{ze,w^a}}{\mathbb{E}[\tilde{x}_{w^a,t}\tilde{z}_{w^a,t}]^2}
    =
    \frac{\mathbb{E}\bigl[(\tilde{z}_{w^a,t}\tilde{e}_{t+h}^{aLP})^2\bigr]}{\mathbb{E}[\tilde{x}_{w^a,t}\tilde{z}_{w^a,t}]^2}.
    \label{eq: avar aLP-IV}
\end{align}
By Step 2 of the proof of Proposition \ref{ps: valid EHW inference IV} and Step 2 of the proof of Corollary \ref{corollary: valid EHW inference aLP-IV},
\begin{equation}
    \mathbb{E}[\tilde{x}_{F,t}\tilde{z}_{F,t}]
    =
    \mathbb{E}[\tilde{x}_{w^a,t}\tilde{z}_{w^a,t}]
    =
    \kappa \neq0.
\end{equation}
Thus the denominators in equations \eqref{eq: avar FA-LP-IV} and \eqref{eq: avar aLP-IV} are identical, and it suffices to compare the numerators. Moreover, $\tilde{z}_{F,t}=\tilde{z}_{w^a,t}=z_t$.

\runinhead{Step 1. Reduction to the variances of the regression errors.}
Let $u_{t+h}=y_{t+h}-\beta_hx_t$. By Assumption \ref{as: informational equivalence}, $u_{t+h}=\gamma'w_t^*+e_{t+h}$ and $\tilde{e}_{t+h}^{FA}=e_{t+h}$. By equation \eqref{eq: residualized errors in aLP}, $\tilde{e}_{t+h}^{aLP}=u_{t+h}-\mathcal{P}(u_{t+h}|w_t^a)$. By equation \eqref{eq: FA-LP error decomposition}, both residuals depend only on structural shocks other than $\epsilon_{1,t}$, measurement errors and lagged instruments. Hence, by the conditional second-moment restriction in Corollary~\ref{corollary: efficieny gains of FA-LP relative to aLP-IV} and the law of iterated expectations,
\begin{align}\label{eq: IV scores difference aLP-IV}
    \mathbb{E}\bigl[(\tilde{z}_{w^a,t}\tilde{e}_{t+h}^{aLP})^2\bigr]
    -\mathbb{E}\bigl[(\tilde{z}_{F,t}\tilde{e}_{t+h}^{FA})^2\bigr]
    &=
    \mathbb{E}\Bigl[\mathbb{E}\bigl[z_t^2\mid\tilde{e}_{t+h}^{aLP},\tilde{e}_{t+h}^{FA}\bigr]
    \bigl\{(\tilde{e}_{t+h}^{aLP})^2-(\tilde{e}_{t+h}^{FA})^2\bigr\}\Bigr]
    \notag\\
    &=
    \mathbb{E}[z_t^2]\,
    \Bigl\{\mathbb{E}\bigl[(\tilde{e}_{t+h}^{aLP})^2\bigr]-\mathbb{E}\bigl[(\tilde{e}_{t+h}^{FA})^2\bigr]\Bigr\}.
\end{align}

\runinhead{Step 2. Necessary and sufficient condition.}
By Step 1 of the proof of Theorem \ref{theorem: Consistency and Asymptotic Normality of FA-LP-IV estimator}, $\mathbb{E}[F_te_{t+h}]=0$, so $\mathbb{E}[\gamma'w_t^*e_{t+h}]=\mathbb{E}[\alpha_h'F_te_{t+h}]=0$ and $\mathbb{E}[(\tilde{e}_{t+h}^{FA})^2]=\mathbb{E}[u_{t+h}^2]-\mathbb{E}[(\gamma'w_t^*)^2]$. Since $\tilde{e}_{t+h}^{aLP}$ is the projection residual of $u_{t+h}$ on $w_t^a$, $\mathbb{E}[(\tilde{e}_{t+h}^{aLP})^2]=\mathbb{E}[u_{t+h}^2]-\mathbb{E}[\{\mathcal{P}(u_{t+h}|w_t^a)\}^2]$. Hence
\begin{equation}
    \mathbb{E}\bigl[(\tilde{e}_{t+h}^{aLP})^2\bigr]-\mathbb{E}\bigl[(\tilde{e}_{t+h}^{FA})^2\bigr]
    =
    \mathbb{E}[(\gamma'w_t^*)^2]-\mathbb{E}\bigl[\{\mathcal{P}(y_{t+h}-\beta_hx_t|w_t^a)\}^2\bigr].
\end{equation}
Since $\mathbb{E}[z_t^2]>0$ and the denominators in equations \eqref{eq: avar FA-LP-IV} and \eqref{eq: avar aLP-IV} are identical, equation \eqref{eq: IV scores difference aLP-IV} shows that $\operatorname{aVar}(\hat{\beta}_{h,IV}^{FA})\leq\operatorname{aVar}(\hat{\beta}_{h,IV}^{aLP})$ if and only if condition \eqref{eq: iff condition for efficiency gains of FA-LP-IV than aLP_IV} holds.

\runinhead{Step 3. Linearly unpredictable measurement errors.}
Recall from equation \eqref{eq: FA-LP error decomposition} that $e_{t+h}$ contains shocks $\epsilon_{-1,t}$ and $\epsilon_{t+1},\dots,\epsilon_{t+h}$ and measurement errors $v_{y,t+h}$ and $v_{x,t}$. By Assumptions~\ref{as: factor dynamics} and \ref{as: IV restrict}, the shocks $\epsilon_{-1,t}$ and $\epsilon_{t+1},\dots,\epsilon_{t+h}$ are orthogonal to $w_t^a$. If $v_{y,t+h}$ and $v_{x,t}$ are linearly unpredictable from $w_t^a$, $\mathcal{P}(e_{t+h}|w_t^a)=0$ and $\mathcal{P}(u_{t+h}|w_t^a)=\mathcal{P}(\gamma'w_t^*|w_t^a)$. Since $\gamma'w_t^*-\mathcal{P}(\gamma'w_t^*|w_t^a)$ is orthogonal to $w_t^a$,
\begin{equation}
    \mathbb{E}[(\gamma'w_t^*)^2]-\mathbb{E}\bigl[\{\mathcal{P}(\gamma'w_t^*|w_t^a)\}^2\bigr]
    =
    \mathbb{E}\bigl[\{\gamma'w_t^*-\mathcal{P}(\gamma'w_t^*|w_t^a)\}^2\bigr]
    \geq0,
\end{equation}
so condition \eqref{eq: iff condition for efficiency gains of FA-LP-IV than aLP_IV} always holds. The inequality is strict if and only if $\gamma'w_t^*\neq\mathcal{P}(\gamma'w_t^*|w_t^a)$, that is, if and only if $\gamma'w_t^*$ cannot be perfectly linearly predicted by $w_t^a$. In that case, $\operatorname{aVar}(\hat{\beta}_{h,IV}^{FA})<\operatorname{aVar}(\hat{\beta}_{h,IV}^{aLP})$, which completes the proof.
\end{proof}

\subsection{Proof of Proposition \ref{proposition: stronger identification of FA-LP-IV than LP-IV}}
\label{apx: proof of proposition: stronger identification of FA-LP-IV than LP-IV}

\begin{proof}

Throughout, all limits are taken as $N,T\rightarrow\infty$ with $\sqrt{T}/N\rightarrow0$ along the local-to-zero sequence $\pi=C_r/\sqrt{T}$. The moment matrices in Assumptions \ref{as: IV Regression} and \ref{as: LP-IV Regression} denote the limits of the corresponding population moments along this sequence, with $\Sigma_{DD}$ and $\Sigma_{D_wD_w}$ positive definite. Nonsingularity of $\Sigma_{mD}$ and $\Sigma_{m_wD_w}$ is not used below, and Lemma \ref{lemma: sample projections with estimated factors} does not require it. Let $F$ stack $F_t'$.

\runinhead{Step 1. The instrument and the first-stage coefficient.}
By equation \eqref{eq: residualized IV}, $\tilde{z}_{F,t}=\tilde{z}_{w,t}=z_t$, so
\begin{equation}\label{eq: instrument orthogonal to controls}
    \mathbb{E}[z_tF_t']=0,
    \qquad
    \mathbb{E}[z_tw_t']=0.
\end{equation}
By part (i) of Assumption~\ref{as: IV restrict} and the unit-effect normalization,
\begin{equation}
    \kappa
    =
    \mathbb{E}[z_t\epsilon_{1,t}]
    =
    \mathbb{E}[x_tz_t]
    =
    \pi\,\mathbb{E}[z_t^2]
    =
    \frac{C_r}{\sqrt{T}}\,\mathbb{E}[z_t^2].
\end{equation}
Since $\mathbb{E}[z_t^2]\rightarrow[\Sigma_{DD}]_{11}=[\Sigma_{D_wD_w}]_{11}>0$ where $[\Sigma_{DD}]_{11}$ and $[\Sigma_{D_wD_w}]_{11}$ are the first diagonal entries of $\Sigma_{DD}$ and $\Sigma_{D_wD_w}$ respectively, $\kappa$ is nonzero for each $T$ and converges to zero at rate $T^{-1/2}$.

\runinhead{Step 2. Residualized instruments.}
The laws of large numbers in Assumption \ref{as: LP-IV Regression} give $T^{-1}Z'Z-\mathbb{E}[z_t^2]=o_p(1)$, $T^{-1}W'Z\overset{p}{\rightarrow}\mathbb{E}[w_tz_t]=0$ by equation \eqref{eq: instrument orthogonal to controls}, and $T^{-1}W'W\overset{p}{\rightarrow}\mathbb{E}[w_tw_t']$, which is positive definite. Hence, by Step 1,
\begin{equation}
    \frac{1}{T}\tilde{Z}_w'\tilde{Z}_w
    =
    \frac{1}{T}Z'Z
    -\Bigl(\frac{1}{T}Z'W\Bigr)\Bigl(\frac{1}{T}W'W\Bigr)^{-1}\Bigl(\frac{1}{T}W'Z\Bigr)
    \overset{p}{\rightarrow}
    [\Sigma_{DD}]_{11}.
\end{equation}
The same argument with Assumption \ref{as: IV Regression} gives $T^{-1}Z'M_FZ\overset{p}{\rightarrow}[\Sigma_{DD}]_{11}$. Lemma \ref{lemma: sample projections with estimated factors} then gives
\begin{equation}
    \frac{1}{T}\tilde{Z}_{\hat{F}}'\tilde{Z}_{\hat{F}}
    =
    \frac{1}{T}Z'M_{\hat{F}}Z
    =
    \frac{1}{T}Z'M_FZ+O_p(\delta_{NT}^{-2})
    \overset{p}{\rightarrow}
    [\Sigma_{DD}]_{11}.
\end{equation}

\runinhead{Step 3. First-stage error variances.}
Since $\tilde{\xi}_{\hat{F}}=M_{\hat{F}}(x-\pi Z)$ and $M_{\hat{F}}$ is symmetric and idempotent,
\begin{equation}
    \sigma_{\tilde{\xi}_{\hat{F}}}^2
    =
    \frac{1}{T}x'M_{\hat{F}}x
    -2\pi\,\frac{1}{T}x'M_{\hat{F}}Z
    +\pi^2\,\frac{1}{T}Z'M_{\hat{F}}Z.
\end{equation}
By Lemma \ref{lemma: sample projections with estimated factors}, each term equals its counterpart with $M_F$ in place of $M_{\hat{F}}$ up to $O_p(\delta_{NT}^{-2})$. The terms $T^{-1}x'M_FZ$ and $T^{-1}Z'M_FZ$ are $O_p(1)$ by Assumption \ref{as: IV Regression}, and $\pi\rightarrow0$, so the last two terms are $o_p(1)$. The laws of large numbers in part~\ref{as: BaiNg assumptions_reg} of Assumption \ref{as: IV Regression} give
\begin{equation}
    \frac{1}{T}x'M_Fx
    \overset{p}{\rightarrow}
    \mathbb{E}[x_t^2]-\mathbb{E}[x_tF_t']\mathbb{E}[F_tF_t']^{-1}\mathbb{E}[F_tx_t]
    =
    \mathbb{E}[\tilde{x}_{F,t}^{\,2}].
\end{equation}
Hence $\sigma_{\tilde{\xi}_{\hat{F}}}^2\overset{p}{\rightarrow}\mathbb{E}[\tilde{x}_{F,t}^{\,2}]$. The same argument with $M_W$ in place of $M_{\hat{F}}$, without Lemma \ref{lemma: sample projections with estimated factors}, and with the laws of large numbers in Assumption \ref{as: LP-IV Regression} together with that for $x_t^2$ in Assumption \ref{as: IV Regression}, gives
\begin{equation}
    \sigma_{\tilde{\xi}_w}^2
    \overset{p}{\rightarrow}
    \mathbb{E}[x_t^2]-\mathbb{E}[x_tw_t']\mathbb{E}[w_tw_t']^{-1}\mathbb{E}[w_tx_t]
    =
    \mathbb{E}[\tilde{x}_{w,t}^{\,2}].
\end{equation}

\runinhead{Step 4. Comparison of the limiting first-stage error variances.}
By Assumption \ref{as: factor dynamics} and the independence of $\{\epsilon_t\}$ and $\{v_t\}$, $\tilde{x}_{F,t}=\lambda_x'G\epsilon_t+v_{x,t}$. In particular, $\mathbb{E}[\tilde{x}_{F,t}^{\,2}]\geq(\lambda_x'G\iota_1)^2\sigma_1^2=\sigma_1^2>0$ by the unit-effect normalization. The controls $w_t$ depend only on structural shocks dated $t-1$ or earlier and on the measurement errors $v_{w,t}$, so the mean-independence condition and the linear unpredictability of $v_{x,t}$ from $w_t$ give $\mathbb{E}[w_t\tilde{x}_{F,t}]=0$. Hence $\mathcal{P}(x_t|w_t)=\mathcal{P}\bigl(\mathcal{P}(x_t|F_t)\big|w_t\bigr)$, and projection orthogonality gives
\begin{equation}
    \mathbb{E}[\tilde{x}_{w,t}^{\,2}]-\mathbb{E}[\tilde{x}_{F,t}^{\,2}]
    =
    \mathbb{E}\bigl[\{\mathcal{P}(x_t|F_t)\}^2\bigr]-\mathbb{E}\bigl[\{\mathcal{P}(x_t|w_t)\}^2\bigr]
    =
    \mathbb{E}\Bigl[\bigl\{\mathcal{P}(x_t|F_t)-\mathcal{P}\bigl(\mathcal{P}(x_t|F_t)\big|w_t\bigr)\bigr\}^2\Bigr]
    \geq0.
\end{equation}

Rewriting equations \eqref{eq: concentration parameter FA-LP-IV} and \eqref{eq: concentration parameter LP-IV} as
\begin{equation}
    \mu_{\hat{F}}^2=\frac{T\pi^2\,(T^{-1}\tilde{Z}_{\hat{F}}'\tilde{Z}_{\hat{F}})}{\sigma_{\tilde{\xi}_{\hat{F}}}^2},
    \qquad
    \mu_w^2=\frac{T\pi^2\,(T^{-1}\tilde{Z}_w'\tilde{Z}_w)}{\sigma_{\tilde{\xi}_w}^2},
\end{equation}
with $T\pi^2=C_r^2$, Steps 2 and 3, the positivity of the limiting denominators in Step 4, and the continuous mapping theorem give
\begin{equation}
    \operatorname{plim}\,\mu_{\hat{F}}^2=\frac{C_r^2\,[\Sigma_{DD}]_{11}}{\mathbb{E}[\tilde{x}_{F,t}^{\,2}]},
    \qquad
    \operatorname{plim}\,\mu_w^2=\frac{C_r^2\,[\Sigma_{DD}]_{11}}{\mathbb{E}[\tilde{x}_{w,t}^{\,2}]},
\end{equation}
and Step 4 gives $\operatorname{plim}\,\mu_{\hat{F}}^2\geq\operatorname{plim}\,\mu_w^2$, which completes the proof.
\end{proof}

\newpage
\section{Additional Simulation Results}
\label{apx: additional simulation results}

\begin{table}[!htbp]
    \centering
    \small
    \setlength{\tabcolsep}{4pt}
    \renewcommand{\arraystretch}{1.1}
    \begin{threeparttable}
        \caption{NUMBER OF FACTORS: POINT ESTIMATES AND IV STRENGTH}
        \label{tab:factor-count-estimation}
        \begin{tabular}{@{}lr*{7}{>{\centering\arraybackslash}p{1.4cm}}@{}}
            \toprule
            & & \multicolumn{4}{c}{Number of factors} & \multicolumn{3}{c}{Diff Relative to $N_f=6$} \\
            \cmidrule(lr){3-6}\cmidrule(l){7-9}
            Statistic & $h$ & $N_f=6$ & $N_f=5$ & $N_f=7$ & Bai--Ng & $N_f=5$ & $N_f=7$ & Bai--Ng \\
            \midrule
            \multirow{5}{*}{Bias} & $4$ & $-0.073$ & $-0.118$ & $-0.075$ & $-0.078$ & $-61.1\%$ & $-2.7\%$ & $-7.2\%$ \\
             & $8$ & $-0.064$ & $-0.109$ & $-0.064$ & $-0.066$ & $-68.5\%$ & $0.9\%$ & $-2.0\%$ \\
             & $12$ & $-0.014$ & $-0.050$ & $-0.012$ & $-0.011$ & $-258.9\%$ & $11.5\%$ & $19.0\%$ \\
             & $16$ & $0.013$ & $-0.017$ & $0.017$ & $0.018$ & $-35.4\%$ & $-31.3\%$ & $-44.0\%$ \\
             & $20$ & $0.034$ & $0.010$ & $0.040$ & $0.042$ & $70.4\%$ & $-17.4\%$ & $-23.5\%$ \\
            \addlinespace[0.6em]
            \multirow{5}{*}{Std.} & $4$ & $0.145$ & $0.159$ & $0.144$ & $0.143$ & $-9.5\%$ & $0.9\%$ & $1.7\%$ \\
             & $8$ & $0.165$ & $0.179$ & $0.164$ & $0.164$ & $-8.4\%$ & $0.5\%$ & $1.1\%$ \\
             & $12$ & $0.163$ & $0.177$ & $0.163$ & $0.161$ & $-8.7\%$ & $-0.1\%$ & $1.4\%$ \\
             & $16$ & $0.174$ & $0.191$ & $0.170$ & $0.168$ & $-9.9\%$ & $2.3\%$ & $3.2\%$ \\
             & $20$ & $0.182$ & $0.193$ & $0.176$ & $0.175$ & $-5.9\%$ & $3.2\%$ & $3.9\%$ \\
            \addlinespace[0.6em]
            \multirow{5}{*}{RMSE} & $4$ & $0.162$ & $0.198$ & $0.162$ & $0.163$ & $-21.8\%$ & $0.2\%$ & $-0.2\%$ \\
             & $8$ & $0.177$ & $0.210$ & $0.176$ & $0.176$ & $-18.1\%$ & $0.6\%$ & $0.7\%$ \\
             & $12$ & $0.163$ & $0.184$ & $0.163$ & $0.161$ & $-12.6\%$ & $-0.1\%$ & $1.5\%$ \\
             & $16$ & $0.174$ & $0.192$ & $0.171$ & $0.169$ & $-10.1\%$ & $2.1\%$ & $2.9\%$ \\
             & $20$ & $0.185$ & $0.193$ & $0.181$ & $0.180$ & $-4.2\%$ & $2.4\%$ & $2.9\%$ \\
            \addlinespace[0.6em]
            \multirow{5}{*}{$F$-statistic} & $4$ & $24.86$ & $24.97$ & $24.48$ & $24.10$ & $0.4\%$ & $-1.5\%$ & $-3.1\%$ \\
             & $8$ & $24.06$ & $24.19$ & $23.70$ & $23.31$ & $0.5\%$ & $-1.5\%$ & $-3.1\%$ \\
             & $12$ & $23.27$ & $23.39$ & $22.90$ & $22.49$ & $0.5\%$ & $-1.6\%$ & $-3.3\%$ \\
             & $16$ & $22.50$ & $22.61$ & $22.11$ & $21.69$ & $0.5\%$ & $-1.7\%$ & $-3.6\%$ \\
             & $20$ & $21.65$ & $21.75$ & $21.22$ & $20.79$ & $0.5\%$ & $-2.0\%$ & $-4.0\%$ \\
            \bottomrule
        \end{tabular}
        \begin{tablenotes}[flushleft]
            \footnotesize
            \item \textit{Notes:} The four specification columns report bias, standard deviation, root mean squared error, and first-stage $F$-statistics for FA-LP-IV at horizons $h=4,8,12,16,20$. $N_f$ denotes the number of factors used in estimation. Bai--Ng denotes using the Bai--Ng information criterion to determine the number of factors. The last three columns report percentage reductions in absolute bias, standard deviation, and root mean squared error, and percentage increases in the first-stage $F$-statistic, relative to the six-factor specification. Positive values indicate improvement. Results are based on 1000 Monte Carlo replications with a sample size of $T=250$ and $N=207$ series.
        \end{tablenotes}
    \end{threeparttable}
\end{table}

\begin{table}[!htbp]
    \centering
    \small
    \setlength{\tabcolsep}{2pt}
    \renewcommand{\arraystretch}{1.1}
    \begin{threeparttable}
        \caption{NUMBER OF FACTORS: CI COVERAGE AND LENGTH}
        \label{tab:factor-count-inference}
        \begin{tabular}{@{}lr*{7}{>{\centering\arraybackslash}p{1.4cm}}@{}}
            \toprule
            & & \multicolumn{4}{c}{Number of factors} & \multicolumn{3}{c}{Diff Relative to $N_f=6$} \\
            \cmidrule(lr){3-6}\cmidrule(l){7-9}
            Statistic & $h$ & $N_f=6$ & $N_f=5$ & $N_f=7$ & Bai--Ng & $N_f=5$ & $N_f=7$ & Bai--Ng \\
            \midrule
            \multirow{5}{*}{Coverage} & $4$ & $84.90$ & $75.90$ & $85.60$ & $84.70$ & $-9.00$ & $0.70$ & $-0.20$ \\
             & $8$ & $88.70$ & $82.00$ & $88.70$ & $87.30$ & $-6.70$ & $0.00$ & $-1.40$ \\
             & $12$ & $92.20$ & $89.80$ & $91.70$ & $90.90$ & $-2.40$ & $-0.50$ & $-1.30$ \\
             & $16$ & $89.30$ & $88.20$ & $90.30$ & $89.30$ & $-1.10$ & $1.00$ & $0.00$ \\
             & $20$ & $87.70$ & $88.60$ & $87.10$ & $87.00$ & $0.90$ & $-0.60$ & $-0.70$ \\
            \addlinespace[0.6em]
            \multirow{5}{*}{CI length} & $4$ & $0.465$ & $0.481$ & $0.459$ & $0.454$ & $-3.4\%$ & $1.4\%$ & $2.3\%$ \\
             & $8$ & $0.506$ & $0.528$ & $0.496$ & $0.490$ & $-4.4\%$ & $1.9\%$ & $3.2\%$ \\
             & $12$ & $0.522$ & $0.539$ & $0.511$ & $0.503$ & $-3.3\%$ & $2.3\%$ & $3.7\%$ \\
             & $16$ & $0.540$ & $0.556$ & $0.528$ & $0.520$ & $-2.9\%$ & $2.2\%$ & $3.7\%$ \\
             & $20$ & $0.558$ & $0.573$ & $0.544$ & $0.536$ & $-2.6\%$ & $2.5\%$ & $4.0\%$ \\
            \bottomrule
        \end{tabular}
        \begin{tablenotes}[flushleft]
            \footnotesize
            \item \textit{Notes:} The four specification columns report coverage rates and average lengths of nominal $95\%$ confidence intervals for FA-LP-IV at horizons $h=4,8,12,16,20$. $N_f$ denotes the number of factors used in estimation. Bai--Ng denotes using the Bai--Ng information criterion to determine the number of factors. Coverage rate is reported in percent. The last three columns report percentage-point increases in coverage rate and percentage reductions in average length relative to the six-factor specification. Positive values indicate higher coverage or shorter intervals. Results are based on 1000 Monte Carlo replications with a sample size of $T=250$ and $N=207$ series.
        \end{tablenotes}
    \end{threeparttable}
\end{table}

\begin{table}[!htbp]
    \centering
    \small
    \setlength{\tabcolsep}{5pt}
    \renewcommand{\arraystretch}{1.1}
    \begin{threeparttable}
        \caption{HIGH-DIMENSIONAL METHODS: POINT ESTIMATES AND IV STRENGTH}
        \label{tab:hd-methods-estimation}
        \begin{tabular}{@{}lr*{7}{>{\centering\arraybackslash}p{1.6cm}}@{}}
            \toprule
            & & \multicolumn{4}{c}{Method} & \multicolumn{3}{c}{Diff Relative to FA-LP-IV} \\
            \cmidrule(lr){3-6}\cmidrule(l){7-9}
            Statistic & $h$ & FA-LP-IV & RSLP & \shortstack{Post-LASSO} & OCMT & RSLP & \shortstack{Post-LASSO} & OCMT \\
            \midrule
            \multirow{5}{*}{Bias} & $4$ & $-0.073$ & $-0.132$ & $-0.036$ & $-0.139$ & $-80.2\%$ & $51.3\%$ & $-90.6\%$ \\
             & $8$ & $-0.064$ & $-0.054$ & $-0.093$ & $-0.056$ & $16.4\%$ & $-43.7\%$ & $13.8\%$ \\
             & $12$ & $-0.014$ & $0.027$ & $-0.079$ & $0.013$ & $-96.1\%$ & $-465.3\%$ & $6.0\%$ \\
             & $16$ & $0.013$ & $0.044$ & $-0.060$ & $-0.003$ & $-249.8\%$ & $-379.4\%$ & $72.5\%$ \\
             & $20$ & $0.034$ & $0.063$ & $-0.047$ & $0.014$ & $-82.8\%$ & $-35.7\%$ & $60.3\%$ \\
            \addlinespace[0.6em]
            \multirow{5}{*}{Std.} & $4$ & $0.145$ & $0.102$ & $0.167$ & $0.279$ & $29.6\%$ & $-15.4\%$ & $-92.4\%$ \\
             & $8$ & $0.165$ & $0.114$ & $0.210$ & $0.538$ & $31.1\%$ & $-26.9\%$ & $-225.5\%$ \\
             & $12$ & $0.163$ & $0.114$ & $0.226$ & $0.825$ & $30.3\%$ & $-38.7\%$ & $-406.6\%$ \\
             & $16$ & $0.174$ & $0.112$ & $0.245$ & $0.588$ & $35.5\%$ & $-40.9\%$ & $-238.0\%$ \\
             & $20$ & $0.182$ & $0.119$ & $0.253$ & $1.049$ & $34.7\%$ & $-39.1\%$ & $-476.8\%$ \\
            \addlinespace[0.6em]
            \multirow{5}{*}{RMSE} & $4$ & $0.162$ & $0.167$ & $0.171$ & $0.312$ & $-2.6\%$ & $-5.3\%$ & $-92.0\%$ \\
             & $8$ & $0.177$ & $0.126$ & $0.229$ & $0.541$ & $29.0\%$ & $-29.3\%$ & $-204.8\%$ \\
             & $12$ & $0.163$ & $0.117$ & $0.239$ & $0.825$ & $28.5\%$ & $-46.4\%$ & $-404.8\%$ \\
             & $16$ & $0.174$ & $0.120$ & $0.252$ & $0.587$ & $30.9\%$ & $-44.7\%$ & $-237.1\%$ \\
             & $20$ & $0.185$ & $0.134$ & $0.257$ & $1.049$ & $27.4\%$ & $-39.0\%$ & $-466.8\%$ \\
            \addlinespace[0.6em]
            \multirow{5}{*}{$F$-statistic} & $4$ & $24.86$ & $22.70$ & $25.50$ & $17.18$ & $-8.7\%$ & $2.6\%$ & $-30.9\%$ \\
             & $8$ & $24.06$ & $21.80$ & $24.71$ & $16.57$ & $-9.4\%$ & $2.7\%$ & $-31.1\%$ \\
             & $12$ & $23.27$ & $20.89$ & $23.95$ & $15.91$ & $-10.2\%$ & $2.9\%$ & $-31.6\%$ \\
             & $16$ & $22.50$ & $19.99$ & $23.26$ & $15.48$ & $-11.2\%$ & $3.4\%$ & $-31.2\%$ \\
             & $20$ & $21.65$ & $19.08$ & $22.55$ & $14.97$ & $-11.9\%$ & $4.2\%$ & $-30.9\%$ \\
            \bottomrule
        \end{tabular}
        \begin{tablenotes}[flushleft]
            \footnotesize
            \item \textit{Notes:} The four method columns report bias, standard deviation, root mean squared error, and first-stage $F$-statistics for FA-LP-IV, RSLP, Post-LASSO, and OCMT, respectively, at horizons $h=4,8,12,16,20$. The last three columns report percentage reductions in absolute bias, standard deviation, and root mean squared error, and percentage increases in the first-stage $F$-statistic, relative to FA-LP-IV. Positive values indicate improvement. Results are based on 1000 Monte Carlo replications with a sample size of $T=250$, $N=207$ series, and $N_f=6$ factors.
        \end{tablenotes}
    \end{threeparttable}
\end{table}

\begin{table}[!htbp]
    \centering
    \small
    \setlength{\tabcolsep}{4pt}
    \renewcommand{\arraystretch}{1.1}
    \begin{threeparttable}
        \caption{HIGH-DIMENSIONAL METHODS: CI COVERAGE AND LENGTH}
        \label{tab:hd-methods-inference}
        \begin{tabular}{@{}lr*{7}{>{\centering\arraybackslash}p{1.6cm}}@{}}
            \toprule
            & & \multicolumn{4}{c}{Method} & \multicolumn{3}{c}{Diff Relative to FA-LP-IV} \\
            \cmidrule(lr){3-6}\cmidrule(l){7-9}
            Statistic & $h$ & FA-LP-IV & RSLP & \shortstack{Post-LASSO} & OCMT & RSLP & \shortstack{Post-LASSO} & OCMT \\
            \midrule
            \multirow{5}{*}{Coverage} & $4$ & $84.90$ & $48.10$ & $90.80$ & $62.10$ & $-36.80$ & $5.90$ & $-22.80$ \\
             & $8$ & $88.70$ & $78.70$ & $87.60$ & $72.90$ & $-10.00$ & $-1.10$ & $-15.80$ \\
             & $12$ & $92.20$ & $79.90$ & $88.30$ & $73.40$ & $-12.30$ & $-3.90$ & $-18.80$ \\
             & $16$ & $89.30$ & $77.30$ & $89.60$ & $72.00$ & $-12.00$ & $0.30$ & $-17.30$ \\
             & $20$ & $87.70$ & $73.60$ & $88.50$ & $69.10$ & $-14.10$ & $0.80$ & $-18.60$ \\
            \addlinespace[0.6em]
            \multirow{5}{*}{CI length} & $4$ & $0.465$ & $0.302$ & $0.543$ & $0.634$ & $35.1\%$ & $-16.7\%$ & $-36.2\%$ \\
             & $8$ & $0.506$ & $0.296$ & $0.622$ & $0.827$ & $41.4\%$ & $-22.9\%$ & $-63.6\%$ \\
             & $12$ & $0.522$ & $0.417$ & $0.649$ & $4.132$ & $20.1\%$ & $-24.2\%$ & $-691.0\%$ \\
             & $16$ & $0.540$ & $1.495$ & $0.672$ & $1.034$ & $-176.8\%$ & $-24.6\%$ & $-91.6\%$ \\
             & $20$ & $0.558$ & $0.377$ & $0.695$ & $1.208$ & $32.4\%$ & $-24.5\%$ & $-116.5\%$ \\
            \bottomrule
        \end{tabular}
        \begin{tablenotes}[flushleft]
            \footnotesize
            \item \textit{Notes:} The four method columns report coverage rates and average lengths of nominal $95\%$ confidence intervals for FA-LP-IV, RSLP, Post-LASSO, and OCMT, respectively, at horizons $h=4,8,12,16,20$. Coverage rate is reported in percent. The last three columns report percentage-point increases in coverage rate and percentage reductions in average length relative to FA-LP-IV. Positive values indicate higher coverage or shorter intervals. Results are based on 1000 Monte Carlo replications with a sample size of $T=250$, $N=207$ series, and $N_f=6$ factors.
        \end{tablenotes}
    \end{threeparttable}
\end{table}

\clearpage

\section{Additional Application Results}
\label{apx: additional application results}

\begin{table}[!htbp]
    \centering
    \small
    \setlength{\tabcolsep}{2pt}
    \renewcommand{\arraystretch}{1.1}
    \begin{threeparttable}
        \caption{BASELINE IRFS COMPARISON}
        \label{tab: IRFs_NF8_Nv4}
        \begin{tabular}{@{}lr*{8}{>{\centering\arraybackslash}p{1.6cm}}@{}}
            \toprule
            & & \multicolumn{2}{c}{IRF} & \multicolumn{3}{c}{CI length} & \multicolumn{3}{c}{First-stage $F$-statistic} \\
            \cmidrule(lr){3-4}\cmidrule(lr){5-7}\cmidrule(l){8-10}
            Variable & $h$ & LP-IV & FA-LP-IV & LP-IV & FA-LP-IV & Change & LP-IV & FA-LP-IV & Change \\
            \midrule
            \multirow{7}{*}{IP} & $1$ & $0.049$ & $0.038$ & $0.037$ & $0.022$ & $40.49\%$ & $19.90$ & $20.63$ & $3.67\%$ \\
             & $6$ & $0.026$ & $0.006$ & $0.046$ & $0.046$ & $-1.37\%$ & $19.28$ & $19.52$ & $1.26\%$ \\
             & $12$ & $0.022$ & $0.009$ & $0.084$ & $0.076$ & $9.48\%$ & $19.40$ & $19.74$ & $1.79\%$ \\
             & $18$ & $-0.003$ & $-0.021$ & $0.135$ & $0.106$ & $20.99\%$ & $18.07$ & $18.95$ & $4.91\%$ \\
             & $24$ & $0.024$ & $0.020$ & $0.114$ & $0.098$ & $13.75\%$ & $20.04$ & $19.58$ & $-2.25\%$ \\
             & $30$ & $0.058$ & $0.030$ & $0.124$ & $0.105$ & $15.20\%$ & $14.02$ & $15.64$ & $11.54\%$ \\
             & $36$ & $0.058$ & $0.021$ & $0.122$ & $0.104$ & $14.73\%$ & $13.60$ & $15.03$ & $10.47\%$ \\
            \addlinespace[0.6em]
            \multirow{7}{*}{CPI} & $1$ & $-0.003$ & $-0.001$ & $0.007$ & $0.005$ & $30.95\%$ & $19.90$ & $22.11$ & $11.14\%$ \\
             & $6$ & $-0.005$ & $-0.007$ & $0.021$ & $0.017$ & $20.55\%$ & $19.28$ & $20.43$ & $5.98\%$ \\
             & $12$ & $-0.016$ & $-0.018$ & $0.035$ & $0.027$ & $23.88\%$ & $19.40$ & $20.62$ & $6.29\%$ \\
             & $18$ & $-0.014$ & $-0.021$ & $0.040$ & $0.028$ & $30.39\%$ & $18.07$ & $19.20$ & $6.25\%$ \\
             & $24$ & $-0.005$ & $-0.013$ & $0.042$ & $0.027$ & $34.62\%$ & $20.04$ & $19.83$ & $-1.00\%$ \\
             & $30$ & $0.013$ & $0.004$ & $0.059$ & $0.036$ & $38.22\%$ & $14.02$ & $16.97$ & $21.04\%$ \\
             & $36$ & $0.018$ & $0.009$ & $0.068$ & $0.042$ & $38.20\%$ & $13.60$ & $16.61$ & $22.11\%$ \\
            \addlinespace[0.6em]
            \multirow{7}{*}{EBP} & $1$ & $0.543$ & $0.491$ & $0.906$ & $0.629$ & $30.59\%$ & $19.90$ & $28.07$ & $41.10\%$ \\
             & $6$ & $0.356$ & $0.619$ & $1.183$ & $0.931$ & $21.33\%$ & $19.28$ & $26.35$ & $36.70\%$ \\
             & $12$ & $0.590$ & $0.627$ & $1.907$ & $1.232$ & $35.43\%$ & $19.40$ & $27.37$ & $41.13\%$ \\
             & $18$ & $-1.556$ & $-1.147$ & $2.031$ & $1.213$ & $40.27\%$ & $18.07$ & $26.93$ & $49.05\%$ \\
             & $24$ & $-0.728$ & $-0.562$ & $1.516$ & $1.276$ & $15.81\%$ & $20.04$ & $28.42$ & $41.86\%$ \\
             & $30$ & $0.540$ & $0.660$ & $1.967$ & $1.379$ & $29.91\%$ & $14.02$ & $23.81$ & $69.84\%$ \\
             & $36$ & $0.282$ & $0.335$ & $1.814$ & $1.146$ & $36.82\%$ & $13.60$ & $23.01$ & $69.16\%$ \\
            \bottomrule
        \end{tabular}
        \begin{tablenotes}[flushleft]
            \footnotesize
            \item \textit{Notes:} IRF denotes the estimated impulse response, and CI length denotes length of $68\%$ confidence interval. Changes in CI length are percentage reductions relative to LP-IV. Changes in the first-stage $F$-statistic are percentage increases relative to LP-IV. Positive changes indicate shorter confidence intervals or higher $F$-statistics.
        \end{tablenotes}
    \end{threeparttable}
\end{table}

\begin{table}[!htbp]
    \centering
    \small
    \setlength{\tabcolsep}{2pt}
    \renewcommand{\arraystretch}{1.1}
    \begin{threeparttable}
        \caption{IRFS COMPARISON WITH MORE COVARIATES}
        \label{tab: IRFs_NF8_Nv8}
        \begin{tabular}{@{}lr*{8}{>{\centering\arraybackslash}p{1.6cm}}@{}}
            \toprule
            & & \multicolumn{2}{c}{IRF} & \multicolumn{3}{c}{CI length} & \multicolumn{3}{c}{First-stage $F$-statistic} \\
            \cmidrule(lr){3-4}\cmidrule(lr){5-7}\cmidrule(l){8-10}
            Variable & $h$ & LP-IV & FA-LP-IV & LP-IV & FA-LP-IV & Change & LP-IV & FA-LP-IV & Change \\
            \midrule
            \multirow{7}{*}{IP} & $1$ & $0.031$ & $0.035$ & $0.028$ & $0.020$ & $27.82\%$ & $11.10$ & $19.65$ & $77.00\%$ \\
             & $6$ & $-0.012$ & $-0.008$ & $0.060$ & $0.045$ & $24.81\%$ & $10.19$ & $18.32$ & $79.72\%$ \\
             & $12$ & $-0.027$ & $-0.010$ & $0.099$ & $0.076$ & $23.70\%$ & $9.66$ & $18.47$ & $91.23\%$ \\
             & $18$ & $-0.048$ & $-0.043$ & $0.145$ & $0.110$ & $24.38\%$ & $8.95$ & $17.68$ & $97.54\%$ \\
             & $24$ & $-0.028$ & $0.005$ & $0.121$ & $0.101$ & $16.42\%$ & $9.11$ & $18.17$ & $99.54\%$ \\
             & $30$ & $0.011$ & $0.027$ & $0.152$ & $0.108$ & $29.00\%$ & $5.56$ & $15.11$ & $171.78\%$ \\
             & $36$ & $0.028$ & $0.026$ & $0.194$ & $0.104$ & $46.40\%$ & $5.27$ & $14.73$ & $179.35\%$ \\
            \addlinespace[0.6em]
            \multirow{7}{*}{CPI} & $1$ & $-0.005$ & $-0.001$ & $0.009$ & $0.005$ & $43.14\%$ & $11.10$ & $20.88$ & $88.10\%$ \\
             & $6$ & $-0.009$ & $-0.009$ & $0.030$ & $0.017$ & $42.60\%$ & $10.19$ & $18.99$ & $86.34\%$ \\
             & $12$ & $-0.030$ & $-0.023$ & $0.048$ & $0.028$ & $40.92\%$ & $9.66$ & $19.10$ & $97.78\%$ \\
             & $18$ & $-0.023$ & $-0.025$ & $0.044$ & $0.029$ & $33.83\%$ & $8.95$ & $17.94$ & $100.47\%$ \\
             & $24$ & $-0.014$ & $-0.015$ & $0.047$ & $0.029$ & $37.67\%$ & $9.11$ & $18.59$ & $104.16\%$ \\
             & $30$ & $0.002$ & $0.004$ & $0.074$ & $0.038$ & $48.81\%$ & $5.56$ & $16.20$ & $191.52\%$ \\
             & $36$ & $0.024$ & $0.012$ & $0.090$ & $0.043$ & $52.62\%$ & $5.27$ & $16.02$ & $203.73\%$ \\
            \addlinespace[0.6em]
            \multirow{7}{*}{EBP} & $1$ & $1.271$ & $0.603$ & $1.355$ & $0.647$ & $52.27\%$ & $11.10$ & $26.03$ & $134.48\%$ \\
             & $6$ & $0.480$ & $0.793$ & $1.461$ & $0.989$ & $32.27\%$ & $10.19$ & $24.02$ & $135.68\%$ \\
             & $12$ & $1.016$ & $0.754$ & $2.428$ & $1.321$ & $45.62\%$ & $9.66$ & $24.88$ & $157.58\%$ \\
             & $18$ & $-1.795$ & $-1.333$ & $2.746$ & $1.261$ & $54.07\%$ & $8.95$ & $24.47$ & $173.38\%$ \\
             & $24$ & $-0.588$ & $-0.919$ & $2.253$ & $1.337$ & $40.63\%$ & $9.11$ & $25.99$ & $185.33\%$ \\
             & $30$ & $0.944$ & $0.393$ & $3.387$ & $1.430$ & $57.77\%$ & $5.56$ & $22.32$ & $301.58\%$ \\
             & $36$ & $0.219$ & $0.179$ & $2.894$ & $1.175$ & $59.39\%$ & $5.27$ & $21.81$ & $313.63\%$ \\
            \bottomrule
        \end{tabular}
        \begin{tablenotes}[flushleft]
            \footnotesize
            \item \textit{Notes:} IRF denotes the estimated impulse response, and CI length denotes length of $68\%$ confidence interval. Changes in CI length are percentage reductions relative to LP-IV. Changes in the first-stage $F$-statistic are percentage increases relative to LP-IV. Positive changes indicate shorter confidence intervals or higher $F$-statistics.
        \end{tablenotes}
    \end{threeparttable}
\end{table}

\begin{table}[!htbp]
    \centering
    \small
    \setlength{\tabcolsep}{2pt}
    \renewcommand{\arraystretch}{1.1}
    \begin{threeparttable}
        \caption{IRFS COMPARISON WITH FAVAR-IV}
        \label{tab: IRFs_NF8_Nv4_FAVAR}
        \begin{tabular}{@{}lr*{5}{>{\centering\arraybackslash}p{1.8cm}}@{}}
            \toprule
            & & \multicolumn{2}{c}{IRF} & \multicolumn{3}{c}{CI length} \\
            \cmidrule(lr){3-4}\cmidrule(l){5-7}
            Variable & $h$ & FAVAR-IV & FA-LP-IV & FAVAR-IV & FA-LP-IV & Change \\
            \midrule
            \multirow{7}{*}{IP} & $1$ & $0.021$ & $0.025$ & $0.019$ & $0.018$ & $7.66\%$ \\
             & $6$ & $-0.005$ & $-0.021$ & $0.057$ & $0.059$ & $-3.11\%$ \\
             & $12$ & $-0.031$ & $-0.047$ & $0.110$ & $0.142$ & $-28.66\%$ \\
             & $18$ & $-0.022$ & $-0.070$ & $0.133$ & $0.195$ & $-46.79\%$ \\
             & $24$ & $0.005$ & $-0.012$ & $0.137$ & $0.175$ & $-27.48\%$ \\
             & $30$ & $0.015$ & $0.018$ & $0.130$ & $0.164$ & $-26.30\%$ \\
             & $36$ & $-0.001$ & $-0.004$ & $0.120$ & $0.157$ & $-30.85\%$ \\
            \addlinespace[0.6em]
            \multirow{7}{*}{CPI} & $1$ & $0.000$ & $-0.002$ & $0.007$ & $0.007$ & $4.50\%$ \\
             & $6$ & $0.000$ & $-0.001$ & $0.023$ & $0.024$ & $-4.62\%$ \\
             & $12$ & $-0.019$ & $-0.024$ & $0.034$ & $0.047$ & $-40.16\%$ \\
             & $18$ & $-0.011$ & $-0.036$ & $0.033$ & $0.055$ & $-65.26\%$ \\
             & $24$ & $-0.013$ & $-0.027$ & $0.032$ & $0.049$ & $-53.49\%$ \\
             & $30$ & $-0.015$ & $-0.008$ & $0.031$ & $0.047$ & $-49.30\%$ \\
             & $36$ & $-0.013$ & $-0.007$ & $0.029$ & $0.040$ & $-37.80\%$ \\
            \addlinespace[0.6em]
            \multirow{7}{*}{EBP} & $1$ & $0.906$ & $0.928$ & $0.959$ & $0.924$ & $3.71\%$ \\
             & $6$ & $0.833$ & $0.097$ & $1.373$ & $1.415$ & $-3.06\%$ \\
             & $12$ & $1.403$ & $0.738$ & $1.991$ & $2.137$ & $-7.33\%$ \\
             & $18$ & $-1.010$ & $-2.421$ & $1.521$ & $2.276$ & $-49.68\%$ \\
             & $24$ & $-0.506$ & $-1.039$ & $1.369$ & $2.184$ & $-59.51\%$ \\
             & $30$ & $0.265$ & $0.861$ & $1.248$ & $2.087$ & $-67.29\%$ \\
             & $36$ & $0.539$ & $-0.203$ & $1.406$ & $1.839$ & $-30.80\%$ \\
            \bottomrule
        \end{tabular}
        \begin{tablenotes}[flushleft]
            \footnotesize
            \item \textit{Notes:} IRF denotes the estimated impulse response, and CI length denotes length of $68\%$ confidence interval. Changes in CI length are percentage reductions relative to FAVAR-IV. Positive changes indicate shorter confidence intervals.
        \end{tablenotes}
    \end{threeparttable}
\end{table}

\clearpage

\newpage

\begin{center}
\Large\textbf{Online Appendix}
\end{center}

\section{Proofs of Auxiliary Lemmas}

\subsection{Proof of Lemma \ref{lemma: analogous Lemma A1 in Bai and Ng (2006) IV}}
\label{online apx: proof of lemma: analogous Lemma A1 in Bai and Ng (2006) IV}

\begin{proof}
Throughout, $C$ denotes a generic finite constant and $\delta_{NT}^2=\min\{N,T\}$. We use three facts. First, under Assumption \ref{as: factor dynamics} the factors are a stable VAR driven by serially uncorrelated shocks, so their autocovariances decay geometrically and
\begin{equation}\label{eq: summable factor autocovariances}
    \frac{1}{T}\sum_{s=1}^{T}\sum_{r=1}^{T}\bigl|\mathbb{E}[f_s'f_r]\bigr|\leq C.
\end{equation}
Second, $T^{-1}\sum_{t=1}^{T}\|\hat{f}_t\|^2=N_f$ by the PCA normalization, and $\|H\|=O_p(1)$ and $\|\hat{V}^{-1}\|=O_p(1)$ \citep{BaiNg2006}. Third, by Theorem 1 of \cite{BaiNg2002},
\begin{equation}\label{eq: BaiNg mean square}
    \frac{1}{T}\sum_{t=1}^{T}\|\hat{f}_t-Hf_t\|^2=O_p(\delta_{NT}^{-2}).
\end{equation}

\runinhead{Step 1: Reduction to a single bound.}
Since $\hat{F}_t-H_FF_t$ stacks $\hat{f}_{t-l}-Hf_{t-l}$ for $l=1,\dots,p$ and $p$ is fixed, every part of the lemma follows from bounds on $T^{-1}\sum_{t}(\hat{f}_{t-l}-Hf_{t-l})q_t$ for scalar processes $q_t$. In parts \ref{lemma A1 in Bai and Ng IV: 2}--\ref{lemma A1 in Bai and Ng IV: 5}, $q_t$ is an element of $f_t$ or $F_t$, an element of the structural shocks $\epsilon_t,\dots,\epsilon_{t+h}$, the instrument $z_t$, or one of the measurement errors $v_{x,t}$ and $v_{y,t+h}$. Re-indexing $u=t-l$, this equals $T^{-1}\sum_{u}(\hat{f}_u-Hf_u)q_{u+l}$ up to at most $l$ boundary terms, each of which is bounded by $T^{-1/2}\bigl(T^{-1}\sum_u\|\hat{f}_u-Hf_u\|^2\bigr)^{1/2}|q_{u+l}|=O_p(T^{-1/2}\delta_{NT}^{-1})$ by \eqref{eq: BaiNg mean square}. It therefore suffices to show that
\begin{equation}\label{eq: key bound lemma A1}
    \frac{1}{T}\sum_{t=1}^{T}(\hat{f}_t-Hf_t)q_t=O_p(\delta_{NT}^{-2})
\end{equation}
for the following two classes of scalar processes:
\begin{enumerate}[label=(\alph*), leftmargin=*, itemsep=0.2em, topsep=0.2em]
    \item $\{q_t\}$ is independent of $\{v_t\}$ and $\sup_t\mathbb{E}[q_t^2]\leq C$;
    \item $q_t=v_{a,t+k}$ for $a\in\{x,y\}$ and $0\leq k\leq h+p$.
\end{enumerate}
Class (a) is the case covered by \cite{BaiNg2006}, whose regressors and regression errors are independent of the idiosyncratic components. Class (b) is new: because $x_t$ and $y_t$ belong to the panel, their measurement errors are correlated with the idiosyncratic components used to estimate the factors.

\runinhead{Step 2: Decomposition.}
Following \cite{BaiNg2006}, the PCA estimator satisfies
\begin{equation}\label{eq: Bai Ng decomposition factor estimation error}
    \hat{f}_t-Hf_t
    =
    \hat{V}^{-1}\frac{1}{T}\sum_{s=1}^{T}\hat{f}_s\bigl(\gamma_{st}+\zeta_{st}+\eta_{st}+\xi_{st}\bigr),
\end{equation}
where $\gamma_{st}=N^{-1}\sum_{i=1}^{N}\mathbb{E}[v_{is}v_{it}]$, $\zeta_{st}=N^{-1}\sum_{i=1}^{N}(v_{is}v_{it}-\mathbb{E}[v_{is}v_{it}])$, $\eta_{st}=f_s'\Lambda'v_t/N$, and $\xi_{st}=f_t'\Lambda'v_s/N$. Multiplying by $q_t$ and averaging over $t$,
\begin{equation}
    \frac{1}{T}\sum_{t=1}^{T}(\hat{f}_t-Hf_t)q_t=\hat{V}^{-1}\bigl(I_1+I_2+I_3+I_4\bigr),
\end{equation}
where $I_1=T^{-2}\sum_{s,t}\hat{f}_s\gamma_{st}q_t$ and $I_2$, $I_3$, $I_4$ are defined analogously with $\zeta_{st}$, $\eta_{st}$, and $\xi_{st}$. Since $\|\hat{V}^{-1}\|=O_p(1)$, it suffices to show that each $I_j$ is $O_p(\delta_{NT}^{-2})$.

\runinhead{Step 3: Terms $I_1$ and $I_2$ (both classes).}
We follow the argument of \cite{BaiNg2006}, writing $\hat{f}_s=Hf_s+(\hat{f}_s-Hf_s)$ and applying the Cauchy--Schwarz inequality. Using $|\gamma_{st}|\leq\bar{\sigma}_{ts}$ and Assumption \ref{as: IV Regression}(3), we obtain $I_1=O_p(T^{-1}+\delta_{NT}^{-1}T^{-1/2})$. For $I_2$, Assumption \ref{as: IV Regression}(3)(iii) gives $\mathbb{E}[\zeta_{st}^2]\leq C/N$, and together with group independence and \eqref{eq: summable factor autocovariances} this yields $\mathbb{E}\|T^{-1}\sum_sf_s\zeta_{st}\|^2\leq C/(NT)$. Hence $I_2=O_p((NT)^{-1/2}+\delta_{NT}^{-1}N^{-1/2})$. These arguments use only $\sup_t\mathbb{E}[q_t^2]\leq C$ and not independence between $q_t$ and $v_t$, so the bounds hold for both classes.

\runinhead{Step 4: Terms $I_3$ and $I_4$ for class (a).}
By definition,
\begin{equation}
    I_3=\Bigl(\frac{1}{T}\sum_{s=1}^{T}\hat{f}_sf_s'\Bigr)\Bigl(\frac{1}{NT}\sum_{t=1}^{T}\sum_{i=1}^{N}\lambda_iv_{it}q_t\Bigr),
    \qquad
    I_4=\Bigl(\frac{1}{T}\sum_{s=1}^{T}\hat{f}_s\frac{v_s'\Lambda}{N}\Bigr)\Bigl(\frac{1}{T}\sum_{t=1}^{T}f_tq_t\Bigr).
\end{equation}
The first factor of $I_3$ is $O_p(1)$ by the PCA normalization. Since $\{q_t\}$ is independent of $\{v_t\}$, the second factor has second moment at most $C(NT)^{-2}\sum_{i,j,t,s}|\sigma_{ij,ts}|\leq C/(NT)$, so $I_3=O_p((NT)^{-1/2})$. For $I_4$, the second factor is $O_p(1)$. Splitting $\hat{f}_s=Hf_s+(\hat{f}_s-Hf_s)$ in the first factor gives
\begin{equation}\label{eq: first factor xi term}
    \frac{1}{T}\sum_{s=1}^{T}\hat{f}_s\frac{v_s'\Lambda}{N}=O_p\bigl((NT)^{-1/2}+\delta_{NT}^{-1}N^{-1/2}\bigr),
\end{equation}
because $\mathbb{E}\|T^{-1}\sum_sf_sv_s'\Lambda/N\|^2\leq C/(NT)$ and $T^{-1}\sum_s\|\Lambda'v_s/N\|^2=O_p(N^{-1})$. Hence $I_4=O_p((NT)^{-1/2}+\delta_{NT}^{-1}N^{-1/2})$.

\runinhead{Step 5: Terms $I_3$ and $I_4$ for class (b).}
Let $q_t=v_{a,t+k}$. Write the second factor of $I_3$ as a mean term plus a centered term:
\begin{equation}
    \frac{1}{NT}\sum_{t=1}^{T}\sum_{i=1}^{N}\lambda_iv_{it}v_{a,t+k}
    =
    \frac{1}{NT}\sum_{t=1}^{T}\sum_{i=1}^{N}\lambda_i\sigma_{ia,t(t+k)}
    +
    \frac{1}{NT}\sum_{t=1}^{T}\sum_{i=1}^{N}\lambda_i\bigl(v_{it}v_{a,t+k}-\sigma_{ia,t(t+k)}\bigr).
\end{equation}
Since the loadings are deterministic and bounded, the norm of the mean term is at most $CN^{-1}\sum_{i}\bar{\sigma}_{ia}\leq C/N$. The centered term has second moment at most $C(NT)^{-2}\sum_{i,j,t,s}|\operatorname{Cov}(v_{it}v_{a,t+k},v_{js}v_{a,s+k})|\leq C/(NT)$ by Assumption \ref{as: IV Regression}(3)(ii). Hence $I_3=O_p(N^{-1}+(NT)^{-1/2})$. For $I_4$, the first factor satisfies \eqref{eq: first factor xi term}, which does not depend on $q_t$, while group independence gives $\mathbb{E}\|T^{-1}\sum_tf_tv_{a,t+k}\|^2\leq CT^{-2}\sum_{t,s}\bar{\sigma}_{ts}\leq C/T$. Hence $I_4=O_p(\delta_{NT}^{-1}(NT)^{-1/2})$.

Since $T^{-1}$, $\delta_{NT}^{-1}T^{-1/2}$, $(NT)^{-1/2}$, $\delta_{NT}^{-1}N^{-1/2}$, and $N^{-1}$ are all $O(\delta_{NT}^{-2})$, Steps 3--5 establish \eqref{eq: key bound lemma A1} for both classes.

\runinhead{Step 6: The five parts of the lemma.}
\begin{enumerate}[label=(\arabic*), leftmargin=*, itemsep=0.3em, topsep=0.2em]
    \item Part \ref{lemma A1 in Bai and Ng IV: 1} follows from \eqref{eq: BaiNg mean square}, since $T^{-1}\sum_t\|\hat{F}_t-H_FF_t\|^2=\sum_{l=1}^{p}T^{-1}\sum_t\|\hat{f}_{t-l}-Hf_{t-l}\|^2\leq p\,T^{-1}\sum_t\|\hat{f}_t-Hf_t\|^2$.

    \item For part \ref{lemma A1 in Bai and Ng IV: 2}, write $m_t'=(x_t,F_t')$ with $x_t=\lambda_x'f_t+v_{x,t}$. The elements of $f_t$ and $F_t$ belong to class (a), and $v_{x,t}$ multiplied by $\hat{f}_{t-l}-Hf_{t-l}$ belongs to class (b) with $k=l\leq p$.

    \item For part \ref{lemma A1 in Bai and Ng IV: 3}, $\hat{m}_t'=m_t'\,\operatorname{diag}(1,H_F')+(0,(\hat{F}_t-H_FF_t)')$, so the result follows from parts \ref{lemma A1 in Bai and Ng IV: 1} and \ref{lemma A1 in Bai and Ng IV: 2} and $\|H_F\|=O_p(1)$.

    \item For part \ref{lemma A1 in Bai and Ng IV: 4}, equation \eqref{eq: FA-LP error decomposition} expresses $e_{t+h}$ as a linear combination of the structural shocks $\epsilon_t,\dots,\epsilon_{t+h}$, which belong to class (a) because $\{\epsilon_t\}$ is independent of $\{v_t\}$, plus $v_{y,t+h}-\beta_hv_{x,t}$. Multiplied by $\hat{f}_{t-l}-Hf_{t-l}$, the terms $v_{y,t+h}$ and $v_{x,t}$ belong to class (b) with $k=h+l\leq h+p$ and $k=l\leq p$, respectively.

    \item For part \ref{lemma A1 in Bai and Ng IV: 5}, part~\ref{as: BaiNg assumptions_reg} of Assumption \ref{as: IV Regression} gives independence of $\{z_t\}$ and $\{v_t\}$ and $\sup_t\mathbb{E}[z_t^2]\leq C$, so $z_t$ belongs to class (a).
\end{enumerate}
This completes the proof.
\end{proof}

\subsection{Proof of Lemma \ref{lemma: IV EHW consistent denominator and numerator}}
\label{online apx: proof of lemma: IV EHW consistent denominator and numerator}

\begin{proof}
Throughout, we suppress the distinction between $T$ and $T-h$ for fixed $h$, $C$ denotes a generic finite constant, and all limits are taken as $N,T\rightarrow\infty$ with $\sqrt{T}/N\rightarrow0$, so that $\sqrt{T}\delta_{NT}^{-2}=\max\{\sqrt{T}/N,\,T^{-1/2}\}\rightarrow0$.

\runinhead{Preliminaries.}
Part (i) of Assumption~\ref{as: IV restrict} implies Assumption~\ref{as: IV in FA-LP-IV}. By Step 1 of the proof of Theorem \ref{theorem: Consistency and Asymptotic Normality of FA-LP-IV estimator}, $\mathbb{E}[F_te_{t+h}]=0$, so the population residual in FA-LP-IV is $\tilde{e}_{t+h}^{FA}=e_{t+h}=y_{t+h}-\beta_hx_t-\alpha_h'F_t$. The population residuals of $z_t$ and $x_t$ are
\begin{align}
    \tilde{z}_{F,t}
    &=
    z_t-\mathbb{E}[z_tF_t']\mathbb{E}[F_tF_t']^{-1}F_t,
    \label{eq: residualized IV in population}\\
    \tilde{x}_{F,t}
    &=
    x_t-\mathbb{E}[x_tF_t']\mathbb{E}[F_tF_t']^{-1}F_t,
    \label{eq: residualized x in population}
\end{align}
and their sample counterparts are
\begin{align}
    \hat{\tilde{z}}_{F,t}
    &=
    z_t
    -
    \Bigl(\frac{1}{T}\sum_{s=1}^{T}z_s\hat{F}_s'\Bigr)
    \Bigl(\frac{1}{T}\sum_{s=1}^{T}\hat{F}_s\hat{F}_s'\Bigr)^{-1}
    \hat{F}_t,
    \label{eq: residualized IV in sample}\\
    \hat{\tilde{x}}_{F,t}
    &=
    x_t
    -
    \Bigl(\frac{1}{T}\sum_{s=1}^{T}x_s\hat{F}_s'\Bigr)
    \Bigl(\frac{1}{T}\sum_{s=1}^{T}\hat{F}_s\hat{F}_s'\Bigr)^{-1}
    \hat{F}_t.
    \label{eq: residualized x in sample}
\end{align}
Write $\hat{F}_t=H_FF_t+(\hat{F}_t-H_FF_t)$. Parts \ref{lemma A1 in Bai and Ng IV: 1}, \ref{lemma A1 in Bai and Ng IV: 2}, and \ref{lemma A1 in Bai and Ng IV: 5} of Lemma \ref{lemma: analogous Lemma A1 in Bai and Ng (2006) IV} bound the terms involving $\hat{F}_t-H_FF_t$ and give
\begin{equation}\label{eq: sample moments of estimated factors lemma IV EHW}
\begin{aligned}
    \frac{1}{T}\sum_{t=1}^{T}\hat{F}_t\hat{F}_t'
    &=
    H_F\Bigl(\frac{1}{T}\sum_{t=1}^{T}F_tF_t'\Bigr)H_F'+O_p(\delta_{NT}^{-2}),\\
    \frac{1}{T}\sum_{t=1}^{T}z_t\hat{F}_t'
    &=
    \Bigl(\frac{1}{T}\sum_{t=1}^{T}z_tF_t'\Bigr)H_F'+O_p(\delta_{NT}^{-2}),\\
    \frac{1}{T}\sum_{t=1}^{T}\hat{F}_tx_t
    &=
    H_F\Bigl(\frac{1}{T}\sum_{t=1}^{T}F_tx_t\Bigr)+O_p(\delta_{NT}^{-2}).
\end{aligned}
\end{equation}
Since $T^{-1}\sum_tF_tF_t'\overset{p}{\rightarrow}\mathbb{E}[F_tF_t']>0$ by Assumption \ref{as: IV Regression} and $\|H_F\|+\|H_F^{-1}\|=O_p(1)$, the identity $A^{-1}-B^{-1}=A^{-1}(B-A)B^{-1}$ gives
\begin{equation}\label{eq: inverse sample moment of estimated factors lemma IV EHW}
    \Bigl(\frac{1}{T}\sum_{t=1}^{T}\hat{F}_t\hat{F}_t'\Bigr)^{-1}
    =
    (H_F')^{-1}\Bigl(\frac{1}{T}\sum_{t=1}^{T}F_tF_t'\Bigr)^{-1}H_F^{-1}+O_p(\delta_{NT}^{-2}).
\end{equation}

\runinhead{Proof of part \ref{lemma: IV EHW denominator}.}
We show that both sides of part \ref{lemma: IV EHW denominator} converge in probability to $\mathbb{E}[\tilde{z}_{F,t}\tilde{x}_{F,t}]$. For the right-hand side, substituting equations \eqref{eq: residualized IV in population} and \eqref{eq: residualized x in population} expresses $T^{-1}\sum_t\tilde{z}_{F,t}\tilde{x}_{F,t}$ as a continuous function of $T^{-1}\sum_tz_tx_t$, $T^{-1}\sum_tz_tF_t'$, $T^{-1}\sum_tF_tx_t$, and $T^{-1}\sum_tF_tF_t'$, which are blocks of $T^{-1}\sum_tm_tD_t'$ and $T^{-1}\sum_tD_tD_t'$. The laws of large numbers in Assumption \ref{as: IV Regression} and the continuous mapping theorem therefore give
\begin{equation}\label{eq: consistency of IV scores in FA-LP}
    \frac{1}{T}\sum_{t=1}^{T}\tilde{z}_{F,t}\tilde{x}_{F,t}
    \overset{p}{\rightarrow}
    \mathbb{E}[z_tx_t]-\mathbb{E}[z_tF_t']\mathbb{E}[F_tF_t']^{-1}\mathbb{E}[F_tx_t]
    =
    \mathbb{E}[\tilde{z}_{F,t}\tilde{x}_{F,t}],
\end{equation}
where the equality follows from the orthogonality of population projection residuals.

For the left-hand side, equations \eqref{eq: sample moments of estimated factors lemma IV EHW} and \eqref{eq: inverse sample moment of estimated factors lemma IV EHW} imply that the rotation $H_F$ cancels in the sample projection coefficient:
\begin{equation}\label{eq: sample IV coefficient lemma IV EHW}
    \Bigl(\frac{1}{T}\sum_{s=1}^{T}z_s\hat{F}_s'\Bigr)
    \Bigl(\frac{1}{T}\sum_{s=1}^{T}\hat{F}_s\hat{F}_s'\Bigr)^{-1}H_F
    =
    \Bigl(\frac{1}{T}\sum_{s=1}^{T}z_sF_s'\Bigr)\Bigl(\frac{1}{T}\sum_{s=1}^{T}F_sF_s'\Bigr)^{-1}+O_p(\delta_{NT}^{-2})
    \overset{p}{\rightarrow}
    \mathbb{E}[z_tF_t']\mathbb{E}[F_tF_t']^{-1}.
\end{equation}
Since $x_t-\hat{\tilde{x}}_{F,t}$ is a linear combination of $\hat{F}_t$ and $\sum_t\hat{F}_t\hat{\tilde{z}}_{F,t}=0$, equations \eqref{eq: residualized IV in sample}, \eqref{eq: sample moments of estimated factors lemma IV EHW}, and \eqref{eq: sample IV coefficient lemma IV EHW} give
\begin{align}
    \frac{1}{T}\sum_{t=1}^{T}\hat{\tilde{z}}_{F,t}\hat{\tilde{x}}_{F,t}
    &=
    \frac{1}{T}\sum_{t=1}^{T}\hat{\tilde{z}}_{F,t}x_t
    =
    \frac{1}{T}\sum_{t=1}^{T}z_tx_t
    -
    \Bigl(\frac{1}{T}\sum_{s=1}^{T}z_s\hat{F}_s'\Bigr)
    \Bigl(\frac{1}{T}\sum_{s=1}^{T}\hat{F}_s\hat{F}_s'\Bigr)^{-1}
    \Bigl(\frac{1}{T}\sum_{t=1}^{T}\hat{F}_tx_t\Bigr)
    \notag\\
    &=
    \frac{1}{T}\sum_{t=1}^{T}z_tx_t
    -
    \Bigl(\frac{1}{T}\sum_{s=1}^{T}z_sF_s'\Bigr)
    \Bigl(\frac{1}{T}\sum_{s=1}^{T}F_sF_s'\Bigr)^{-1}
    \Bigl(\frac{1}{T}\sum_{t=1}^{T}F_tx_t\Bigr)
    +O_p(\delta_{NT}^{-2}).
\end{align}
By the laws of large numbers in Assumption \ref{as: IV Regression} and the continuous mapping theorem, the left-hand side has the same probability limit as in equation \eqref{eq: consistency of IV scores in FA-LP}, which proves part \ref{lemma: IV EHW denominator}.

\runinhead{Proof of part \ref{lemma: IV EHW numerator}, Step 1: Decomposition.}
Since $a^2-b^2=(a-b)^2+2b(a-b)$,
\begin{equation}
    \frac{1}{T}\sum_{t=1}^{T}(\hat{\tilde{z}}_{F,t}\hat{\tilde{e}}_{t+h}^{FA})^2
    -
    \frac{1}{T}\sum_{t=1}^{T}(\tilde{z}_{F,t}\tilde{e}_{t+h}^{FA})^2
    =
    \textbf{$I$}+\textbf{$II$},
\end{equation}
where
\begin{equation}
    \textbf{$I$}
    =
    \frac{1}{T}\sum_{t=1}^{T}
    \bigl(\hat{\tilde{z}}_{F,t}\hat{\tilde{e}}_{t+h}^{FA}-\tilde{z}_{F,t}\tilde{e}_{t+h}^{FA}\bigr)^2,
    \qquad
    \textbf{$II$}
    =
    \frac{2}{T}\sum_{t=1}^{T}
    \tilde{z}_{F,t}\tilde{e}_{t+h}^{FA}
    \bigl(\hat{\tilde{z}}_{F,t}\hat{\tilde{e}}_{t+h}^{FA}-\tilde{z}_{F,t}\tilde{e}_{t+h}^{FA}\bigr).
\end{equation}
Writing $\hat{\tilde{z}}_{F,t}\hat{\tilde{e}}_{t+h}^{FA}-\tilde{z}_{F,t}\tilde{e}_{t+h}^{FA}=(\hat{\tilde{z}}_{F,t}-\tilde{z}_{F,t})\hat{\tilde{e}}_{t+h}^{FA}+\tilde{z}_{F,t}(\hat{\tilde{e}}_{t+h}^{FA}-\tilde{e}_{t+h}^{FA})$ and applying $(a+b)^2\leq2a^2+2b^2$ and the Cauchy--Schwarz inequality,
\begin{equation}\label{eq: decomposition for term I in lemma: IV EHW numerator 2}
    \textbf{$I$}
    \leq
    2\Bigl[\frac{1}{T}\sum_{t=1}^{T}(\hat{\tilde{z}}_{F,t}-\tilde{z}_{F,t})^4\Bigr]^{1/2}
    \Bigl[\frac{1}{T}\sum_{t=1}^{T}(\hat{\tilde{e}}_{t+h}^{FA})^4\Bigr]^{1/2}
    +
    2\Bigl[\frac{1}{T}\sum_{t=1}^{T}\tilde{z}_{F,t}^{\,4}\Bigr]^{1/2}
    \Bigl[\frac{1}{T}\sum_{t=1}^{T}(\hat{\tilde{e}}_{t+h}^{FA}-\tilde{e}_{t+h}^{FA})^4\Bigr]^{1/2}.
\end{equation}
Steps 2--4 show that the differences on the right-hand side are $o_p(1)$ in fourth-moment average and the remaining factors are $O_p(1)$.

\runinhead{Step 2: Fourth moment of the factor estimation error.}
We show that
\begin{equation}\label{eq: fourth moment factor estimation error lemma IV EHW}
    \frac{1}{T}\sum_{t=1}^{T}\|\hat{F}_t-H_FF_t\|^4=o_p(1).
\end{equation}
By the Cauchy--Schwarz inequality and $|a+b|^4\leq8(|a|^4+|b|^4)$, Assumption \ref{as: IV Regression} gives
\begin{equation}
    \mathbb{E}\Bigl[\Bigl(\frac{\|X_t\|^2}{N}\Bigr)^2\Bigr]
    \leq
    \frac{1}{N}\sum_{i=1}^{N}\mathbb{E}\bigl[(\lambda_i'f_t+v_{it})^4\bigr]
    \leq C.
\end{equation}
The union bound and Markov's inequality therefore give $\max_{t\leq T}\|X_t\|^2/N=O_p(\sqrt{T})$, and Markov's inequality gives $\|X\|^2=\sum_t\|X_t\|^2=O_p(NT)$. By the definition of $\hat{f}$, $\hat{f}_t=\hat{V}^{-1}\hat{f}'XX_t/(NT)$. Since $\|\hat{f}\|^2=N_fT$ and $\|\hat{V}^{-1}\|=O_p(1)$,
\begin{equation}
    \max_{t\leq T}\|\hat{f}_t\|^2
    \leq
    \frac{\|\hat{V}^{-1}\|^2\|\hat{f}\|^2\|X\|^2}{NT}
    \max_{t\leq T}\frac{\|X_t\|^2}{NT}
    =
    O_p(\sqrt{T}),
\end{equation}
and the same order holds for $\max_t\|\hat{F}_t\|^2$ because $p$ is fixed. Similarly, $\mathbb{E}\|F_t\|^4<C$ gives $\max_t\|F_t\|^2=O_p(\sqrt{T})$. Since $\|H_F\|=O_p(1)$, $\max_t\|\hat{F}_t-H_FF_t\|^2=O_p(\sqrt{T})$. Combining this bound with part \ref{lemma A1 in Bai and Ng IV: 1} of Lemma \ref{lemma: analogous Lemma A1 in Bai and Ng (2006) IV},
\begin{equation}
    \frac{1}{T}\sum_{t=1}^{T}\|\hat{F}_t-H_FF_t\|^4
    \leq
    \max_{t\leq T}\|\hat{F}_t-H_FF_t\|^2\,
    \frac{1}{T}\sum_{t=1}^{T}\|\hat{F}_t-H_FF_t\|^2
    =
    O_p(\sqrt{T}\delta_{NT}^{-2})
    =
    o_p(1).
\end{equation}

\runinhead{Step 3: Differences in the residuals.}
Subtracting equation \eqref{eq: residualized IV in population} from equation \eqref{eq: residualized IV in sample},
\begin{align}
    \hat{\tilde{z}}_{F,t}-\tilde{z}_{F,t}
    &=
    -\Bigl(\frac{1}{T}\sum_{s=1}^{T}z_s\hat{F}_s'\Bigr)
    \Bigl(\frac{1}{T}\sum_{s=1}^{T}\hat{F}_s\hat{F}_s'\Bigr)^{-1}
    (\hat{F}_t-H_FF_t)
    \notag\\
    &\quad-
    \Biggl[
    \Bigl(\frac{1}{T}\sum_{s=1}^{T}z_s\hat{F}_s'\Bigr)
    \Bigl(\frac{1}{T}\sum_{s=1}^{T}\hat{F}_s\hat{F}_s'\Bigr)^{-1}H_F
    -
    \mathbb{E}[z_tF_t']\mathbb{E}[F_tF_t']^{-1}
    \Biggr]F_t.
\end{align}
By equation \eqref{eq: sample IV coefficient lemma IV EHW}, the bracketed term is $o_p(1)$, and the sample projection coefficient in the first term is $O_p(1)$ because $\|H_F^{-1}\|=O_p(1)$. Since $T^{-1}\sum_t\|F_t\|^4=O_p(1)$ by Markov's inequality, equation \eqref{eq: fourth moment factor estimation error lemma IV EHW} and $|a+b|^4\leq8(|a|^4+|b|^4)$ give
\begin{equation}
    \frac{1}{T}\sum_{t=1}^{T}(\hat{\tilde{z}}_{F,t}-\tilde{z}_{F,t})^4=o_p(1).
\end{equation}
For the regression errors, $\hat{\tilde{e}}_{t+h}^{FA}=y_{t+h}-\hat{\beta}_{h,IV}^{FA}x_t-\hat{\alpha}_{F,h}'\hat{F}_t$ and $\tilde{e}_{t+h}^{FA}=y_{t+h}-\beta_hx_t-\alpha_h'F_t$, so
\begin{equation}
    \hat{\tilde{e}}_{t+h}^{FA}-\tilde{e}_{t+h}^{FA}
    =
    -(\hat{\beta}_{h,IV}^{FA}-\beta_h)x_t
    -(H_F'\hat{\alpha}_{F,h}-\alpha_h)'F_t
    -\hat{\alpha}_{F,h}'(\hat{F}_t-H_FF_t).
\end{equation}
Theorem \ref{theorem: Consistency and Asymptotic Normality of FA-LP-IV estimator} and $\|H_F\|+\|H_F^{-1}\|=O_p(1)$ give $\hat{\beta}_{h,IV}^{FA}-\beta_h=o_p(1)$, $H_F'\hat{\alpha}_{F,h}-\alpha_h=o_p(1)$, and $\|\hat{\alpha}_{F,h}\|=O_p(1)$. Since $T^{-1}\sum_tx_t^4=O_p(1)$ and $T^{-1}\sum_t\|F_t\|^4=O_p(1)$ by Markov's inequality, equation \eqref{eq: fourth moment factor estimation error lemma IV EHW} and $|a+b+c|^4\leq27(|a|^4+|b|^4+|c|^4)$ give
\begin{equation}
    \frac{1}{T}\sum_{t=1}^{T}(\hat{\tilde{e}}_{t+h}^{FA}-\tilde{e}_{t+h}^{FA})^4=o_p(1).
\end{equation}

\runinhead{Step 4: Fourth moments of the residuals.}
By equation \eqref{eq: residualized IV in population} and $\mathbb{E}\|D_t\|^4<C$, $\sup_t\mathbb{E}[\tilde{z}_{F,t}^{\,4}]\leq C$. Since $y_{t+h}=\lambda_y'f_{t+h}+v_{y,t+h}$, the moment conditions in Assumption \ref{as: IV Regression} give $\sup_t\mathbb{E}[(\tilde{e}_{t+h}^{FA})^4]\leq C$. By Markov's inequality,
\begin{equation}
    \frac{1}{T}\sum_{t=1}^{T}\tilde{z}_{F,t}^{\,4}=O_p(1),
    \qquad
    \frac{1}{T}\sum_{t=1}^{T}(\tilde{e}_{t+h}^{FA})^4=O_p(1),
\end{equation}
and, by Step 3, $T^{-1}\sum_t(\hat{\tilde{e}}_{t+h}^{FA})^4\leq8T^{-1}\sum_t(\tilde{e}_{t+h}^{FA})^4+8T^{-1}\sum_t(\hat{\tilde{e}}_{t+h}^{FA}-\tilde{e}_{t+h}^{FA})^4=O_p(1)$.

Substituting the bounds in Steps 3 and 4 into equation \eqref{eq: decomposition for term I in lemma: IV EHW numerator 2} gives $\textbf{$I$}=o_p(1)$. For term \textbf{$II$}, the Cauchy--Schwarz inequality gives
\begin{equation}
    |\textbf{$II$}|
    \leq
    2\Bigl[\frac{1}{T}\sum_{t=1}^{T}(\tilde{z}_{F,t}\tilde{e}_{t+h}^{FA})^2\Bigr]^{1/2}
    \textbf{$I$}^{1/2}
    =
    O_p(1)\,o_p(1)
    =
    o_p(1),
\end{equation}
where the first factor is $O_p(1)$ by Markov's inequality, because Step 4 and the Cauchy--Schwarz inequality give $\sup_t\mathbb{E}[(\tilde{z}_{F,t}\tilde{e}_{t+h}^{FA})^2]\leq C$. Hence $\textbf{$I$}+\textbf{$II$}=o_p(1)$, which proves part \ref{lemma: IV EHW numerator} and completes the proof.
\end{proof}

\subsection{Proof of Lemma \ref{lemma: LP-IV EHW consistent denominator and numerator}}
\label{online apx: proof of lemma: LP-IV EHW consistent denominator and numerator}

\begin{proof}
Throughout, we suppress the distinction between $T$ and $T-h$ for fixed $h$, $C$ denotes a generic finite constant, and all limits are taken as $T\rightarrow\infty$.

\runinhead{Preliminaries.}
Define the population projection coefficients
\begin{equation}
    \gamma_{zw}
    =
    \mathbb{E}[w_tw_t']^{-1}\mathbb{E}[w_tz_t],
    \qquad
    \gamma_{xw}
    =
    \mathbb{E}[w_tw_t']^{-1}\mathbb{E}[w_tx_t],
\end{equation}
where $\mathbb{E}[w_tw_t']$ is positive definite because it is a diagonal block of $\Sigma_{D_wD_w}$. Let $\hat{\gamma}_{zw}$ and $\hat{\gamma}_{xw}$ denote their sample counterparts, obtained by replacing population moments with sample averages. Then $\tilde{z}_{w,t}=z_t-\gamma_{zw}'w_t$, $\tilde{x}_{w,t}=x_t-\gamma_{xw}'w_t$, $\hat{\tilde{z}}_{w,t}=z_t-\hat{\gamma}_{zw}'w_t$, and $\hat{\tilde{x}}_{w,t}=x_t-\hat{\gamma}_{xw}'w_t$, so that
\begin{equation}\label{eq: residual differences lemma LP-IV EHW}
    \hat{\tilde{z}}_{w,t}-\tilde{z}_{w,t}
    =
    -(\hat{\gamma}_{zw}-\gamma_{zw})'w_t,
    \qquad
    \hat{\tilde{x}}_{w,t}-\tilde{x}_{w,t}
    =
    -(\hat{\gamma}_{xw}-\gamma_{xw})'w_t.
\end{equation}
The sample averages of $z_tx_t$, $w_tz_t$, $w_tx_t$, and $w_tw_t'$ are blocks of $T^{-1}\sum_tm_{w,t}D_{w,t}'$ and $T^{-1}\sum_tD_{w,t}D_{w,t}'$. The laws of large numbers in Assumption \ref{as: LP-IV Regression} and the continuous mapping theorem therefore give
\begin{equation}\label{eq: consistency of projection coefficients lemma LP-IV EHW}
    \hat{\gamma}_{zw}-\gamma_{zw}=o_p(1),
    \qquad
    \hat{\gamma}_{xw}-\gamma_{xw}=o_p(1),
    \qquad
    \frac{1}{T}\sum_{t=1}^{T}w_tw_t'=O_p(1).
\end{equation}

\runinhead{Proof of part \ref{lemma: LP-IV EHW denominator}.}
By the definitions of the sample coefficients,
\begin{equation}
    \frac{1}{T}\sum_{t=1}^{T}w_t\tilde{z}_{w,t}
    =
    \Bigl(\frac{1}{T}\sum_{t=1}^{T}w_tw_t'\Bigr)(\hat{\gamma}_{zw}-\gamma_{zw}),
    \qquad
    \frac{1}{T}\sum_{t=1}^{T}w_t\tilde{x}_{w,t}
    =
    \Bigl(\frac{1}{T}\sum_{t=1}^{T}w_tw_t'\Bigr)(\hat{\gamma}_{xw}-\gamma_{xw}).
\end{equation}
Substituting equation \eqref{eq: residual differences lemma LP-IV EHW} and collecting terms,
\begin{equation}
    \frac{1}{T}\sum_{t=1}^{T}
    \hat{\tilde{z}}_{w,t}\hat{\tilde{x}}_{w,t}
    -
    \frac{1}{T}\sum_{t=1}^{T}
    \tilde{z}_{w,t}\tilde{x}_{w,t}
    =
    -(\hat{\gamma}_{zw}-\gamma_{zw})'
    \Bigl(\frac{1}{T}\sum_{t=1}^{T}w_tw_t'\Bigr)
    (\hat{\gamma}_{xw}-\gamma_{xw})
    =
    o_p(1)
\end{equation}
by equation \eqref{eq: consistency of projection coefficients lemma LP-IV EHW}, which proves part \ref{lemma: LP-IV EHW denominator}. Moreover, the same laws of large numbers give
\begin{equation}
    \frac{1}{T}\sum_{t=1}^{T}\tilde{z}_{w,t}\tilde{x}_{w,t}
    \overset{p}{\rightarrow}
    \mathbb{E}[z_tx_t]-\mathbb{E}[z_tw_t']\mathbb{E}[w_tw_t']^{-1}\mathbb{E}[w_tx_t]
    =
    \mathbb{E}[\tilde{z}_{w,t}\tilde{x}_{w,t}],
\end{equation}
so both sides of part \ref{lemma: LP-IV EHW denominator} converge in probability to $\mathbb{E}[\tilde{z}_{w,t}\tilde{x}_{w,t}]$.

\runinhead{Proof of part \ref{lemma: LP-IV EHW numerator}, Step 1: Decomposition.}
Since $a^2-b^2=(a-b)^2+2b(a-b)$,
\begin{equation}
    \frac{1}{T}\sum_{t=1}^{T}(\hat{\tilde{z}}_{w,t}\hat{\tilde{e}}_{t+h}^{LP})^2
    -
    \frac{1}{T}\sum_{t=1}^{T}(\tilde{z}_{w,t}\tilde{e}_{t+h}^{LP})^2
    =
    \textbf{$I$}+\textbf{$II$},
\end{equation}
where
\begin{equation}
    \textbf{$I$}
    =
    \frac{1}{T}\sum_{t=1}^{T}
    \bigl(\hat{\tilde{z}}_{w,t}\hat{\tilde{e}}_{t+h}^{LP}-\tilde{z}_{w,t}\tilde{e}_{t+h}^{LP}\bigr)^2,
    \qquad
    \textbf{$II$}
    =
    \frac{2}{T}\sum_{t=1}^{T}
    \tilde{z}_{w,t}\tilde{e}_{t+h}^{LP}
    \bigl(\hat{\tilde{z}}_{w,t}\hat{\tilde{e}}_{t+h}^{LP}-\tilde{z}_{w,t}\tilde{e}_{t+h}^{LP}\bigr).
\end{equation}
Writing $\hat{\tilde{z}}_{w,t}\hat{\tilde{e}}_{t+h}^{LP}-\tilde{z}_{w,t}\tilde{e}_{t+h}^{LP}=(\hat{\tilde{z}}_{w,t}-\tilde{z}_{w,t})\hat{\tilde{e}}_{t+h}^{LP}+\tilde{z}_{w,t}(\hat{\tilde{e}}_{t+h}^{LP}-\tilde{e}_{t+h}^{LP})$ and applying $(a+b)^2\leq2a^2+2b^2$ and the Cauchy--Schwarz inequality,
\begin{equation}\label{eq: decomposition for term I in lemma: LP-IV EHW numerator 2}
    \textbf{$I$}
    \leq
    2\Bigl[\frac{1}{T}\sum_{t=1}^{T}(\hat{\tilde{z}}_{w,t}-\tilde{z}_{w,t})^4\Bigr]^{1/2}
    \Bigl[\frac{1}{T}\sum_{t=1}^{T}(\hat{\tilde{e}}_{t+h}^{LP})^4\Bigr]^{1/2}
    +
    2\Bigl[\frac{1}{T}\sum_{t=1}^{T}\tilde{z}_{w,t}^{\,4}\Bigr]^{1/2}
    \Bigl[\frac{1}{T}\sum_{t=1}^{T}(\hat{\tilde{e}}_{t+h}^{LP}-\tilde{e}_{t+h}^{LP})^4\Bigr]^{1/2}.
\end{equation}
Steps 2--4 show that the differences on the right-hand side are $o_p(1)$ in fourth-moment average and the remaining factors are $O_p(1)$.

\runinhead{Step 2: Consistency of the LP-IV coefficients.}
Under Assumptions~\ref{as: informational equivalence} and~\ref{as: IV restrict}, equation \eqref{eq: residualized IV} and Proposition~\ref{ps: weaker exogeneity requirement for IV} imply $\beta_h^{LP}=\beta_h$. Since $\tilde{e}_{t+h}^{LP}=y_{t+h}-\beta_hx_t-\gamma_w'w_t$ and the IV regression is identified, the sample moment equations give
\begin{equation}
    \sqrt{T}
    \begin{pmatrix}
        \hat{\beta}_{h,IV}^{LP}-\beta_h\\
        \hat{\gamma}_w-\gamma_w
    \end{pmatrix}
    =
    \Bigl(\frac{1}{T}\sum_{t=1}^{T}D_{w,t}m_{w,t}'\Bigr)^{-1}
    \frac{1}{\sqrt{T}}\sum_{t=1}^{T}D_{w,t}\tilde{e}_{t+h}^{LP}.
\end{equation}
By Assumption \ref{as: LP-IV Regression}, $T^{-1}\sum_tD_{w,t}m_{w,t}'\overset{p}{\rightarrow}\Sigma_{m_wD_w}'$, which is nonsingular, and $T^{-1/2}\sum_tD_{w,t}\tilde{e}_{t+h}^{LP}=O_p(1)$. Hence
\begin{equation}
    \hat{\beta}_{h,IV}^{LP}-\beta_h=O_p(T^{-1/2}),
    \qquad
    \hat{\gamma}_w-\gamma_w=O_p(T^{-1/2}).
\end{equation}

\runinhead{Step 3: Differences in the residuals.}
Since $T^{-1}\sum_t\|w_t\|^4=O_p(1)$ and $T^{-1}\sum_tx_t^4=O_p(1)$ by Markov's inequality, equations \eqref{eq: residual differences lemma LP-IV EHW} and \eqref{eq: consistency of projection coefficients lemma LP-IV EHW} give
\begin{equation}
    \frac{1}{T}\sum_{t=1}^{T}(\hat{\tilde{z}}_{w,t}-\tilde{z}_{w,t})^4
    \leq
    \|\hat{\gamma}_{zw}-\gamma_{zw}\|^4\,
    \frac{1}{T}\sum_{t=1}^{T}\|w_t\|^4
    =
    o_p(1).
\end{equation}
For the regression errors, $\hat{\tilde{e}}_{t+h}^{LP}=y_{t+h}-\hat{\beta}_{h,IV}^{LP}x_t-\hat{\gamma}_w'w_t$, so
\begin{equation}
    \hat{\tilde{e}}_{t+h}^{LP}-\tilde{e}_{t+h}^{LP}
    =
    -(\hat{\beta}_{h,IV}^{LP}-\beta_h)x_t
    -(\hat{\gamma}_w-\gamma_w)'w_t.
\end{equation}
Step 2 and $|a+b|^4\leq8(|a|^4+|b|^4)$ give
\begin{equation}
    \frac{1}{T}\sum_{t=1}^{T}(\hat{\tilde{e}}_{t+h}^{LP}-\tilde{e}_{t+h}^{LP})^4
    \leq
    8|\hat{\beta}_{h,IV}^{LP}-\beta_h|^4\,\frac{1}{T}\sum_{t=1}^{T}x_t^4
    +
    8\|\hat{\gamma}_w-\gamma_w\|^4\,\frac{1}{T}\sum_{t=1}^{T}\|w_t\|^4
    =
    o_p(1).
\end{equation}

\runinhead{Step 4: Fourth moments of the residuals.}
Since $\tilde{z}_{w,t}=z_t-\gamma_{zw}'w_t$ and $\mathbb{E}\|D_{w,t}\|^4<C$, $\sup_t\mathbb{E}[\tilde{z}_{w,t}^{\,4}]\leq C$. Since $y_{t+h}=\lambda_y'f_{t+h}+v_{y,t+h}$ and $\tilde{e}_{t+h}^{LP}=y_{t+h}-\beta_hx_t-\gamma_w'w_t$, the moment conditions in Assumption \ref{as: LP-IV Regression} give $\sup_t\mathbb{E}[(\tilde{e}_{t+h}^{LP})^4]\leq C$. By Markov's inequality,
\begin{equation}
    \frac{1}{T}\sum_{t=1}^{T}\tilde{z}_{w,t}^{\,4}=O_p(1),
    \qquad
    \frac{1}{T}\sum_{t=1}^{T}(\tilde{e}_{t+h}^{LP})^4=O_p(1),
\end{equation}
and, by Step 3, $T^{-1}\sum_t(\hat{\tilde{e}}_{t+h}^{LP})^4\leq8T^{-1}\sum_t(\tilde{e}_{t+h}^{LP})^4+8T^{-1}\sum_t(\hat{\tilde{e}}_{t+h}^{LP}-\tilde{e}_{t+h}^{LP})^4=O_p(1)$.

Substituting the bounds in Steps 3 and 4 into equation \eqref{eq: decomposition for term I in lemma: LP-IV EHW numerator 2} gives $\textbf{$I$}=o_p(1)$. For term \textbf{$II$}, the Cauchy--Schwarz inequality gives
\begin{equation}
    |\textbf{$II$}|
    \leq
    2\Bigl[\frac{1}{T}\sum_{t=1}^{T}(\tilde{z}_{w,t}\tilde{e}_{t+h}^{LP})^2\Bigr]^{1/2}
    \textbf{$I$}^{1/2}
    =
    O_p(1)\,o_p(1)
    =
    o_p(1),
\end{equation}
where the first factor is $O_p(1)$ by Markov's inequality, because Step 4 and the Cauchy--Schwarz inequality give $\sup_t\mathbb{E}[(\tilde{z}_{w,t}\tilde{e}_{t+h}^{LP})^2]\leq C$. Hence $\textbf{$I$}+\textbf{$II$}=o_p(1)$, which proves part \ref{lemma: LP-IV EHW numerator} and completes the proof.
\end{proof}

\subsection{Proof of Lemma \ref{lemma: aLP-IV EHW consistent denominator and numerator}}
\label{online apx: proof of lemma: aLP-IV EHW consistent denominator and numerator}

\begin{proof}
Since $h$ is fixed, $w_t^a=(w_t',z_{t-1},\dots,z_{t-h})'$ has fixed dimension. Under Assumptions~\ref{as: informational equivalence} and~\ref{as: IV restrict}, $\tilde{z}_{w^a,t}=z_t$ and the aLP-IV estimand equals $\beta_h$, as shown before Step 1 of the proof of Corollary~\ref{corollary: valid EHW inference aLP-IV}. The proof of Lemma~\ref{lemma: LP-IV EHW consistent denominator and numerator} therefore applies with $w_t^a$, $m_{w^a,t}=(x_t,w_t^{a\prime})'$, $D_{w^a,t}=(z_t,w_t^{a\prime})'$, and $\tilde{e}_{t+h}^{aLP}$ in place of $w_t$, $m_{w,t}$, $D_{w,t}$, and $\tilde{e}_{t+h}^{LP}$. Specifically, the laws of large numbers in Assumption \ref{as: LP-IV Regression} for the augmented regression give consistency of the sample projection coefficients of $z_t$ and $x_t$ on $w_t^a$, and the same exact identity for the difference in the denominators proves part \ref{lemma: aLP-IV EHW consistent denominator}. For part \ref{lemma: aLP-IV EHW consistent numerator}, the central limit theorem and the laws of large numbers give $\sqrt{T}$-consistency of the aLP-IV coefficients, and the moment conditions give the sample fourth-moment bounds. The decomposition into terms \textbf{$I$} and \textbf{$II$} and the Cauchy--Schwarz arguments in Steps 1--4 of that proof then establish part \ref{lemma: aLP-IV EHW consistent numerator}.
\end{proof}

\subsection{Proof of Lemma \ref{lemma: sample projections with estimated factors}}
\label{online apx: proof of lemma: sample projections with estimated factors}

\begin{proof}
Throughout, all limits are taken as $N,T\rightarrow\infty$, $P_B=I_T-M_B=B(B'B)^{-1}B'$, and $\mathcal{E}=\hat{F}-FH_F'$ is the $T\times N_F$ matrix with rows $(\hat{F}_t-H_FF_t)'$. Let $f$ and $\hat{f}$ stack $f_t'$ and $\hat{f}_t'$.

\runinhead{Step 1: Bounded rotation.}
We show $\|H_F\|+\|H_F^{-1}\|=O_p(1)$ for either choice of sign of each estimated principal component. By \cite{BaiNg2006}, $\|H\|=O_p(1)$ and $T^{-1}\sum_{t=1}^{T}\|\hat{f}_t-Hf_t\|^2=O_p(\delta_{NT}^{-2})$. Writing $\hat{f}=fH'+(\hat{f}-fH')$ and using $T^{-1}\hat{f}'\hat{f}=I_{N_f}$, $T^{-1}\sum_t\|f_t\|^2=O_p(1)$, and the Cauchy--Schwarz inequality,
\begin{equation}
    T^{-1}\hat{f}'\hat{f}=H\Bigl(\frac{1}{T}\sum_{t=1}^{T}f_tf_t'\Bigr)H'+O_p(\delta_{NT}^{-1}).
\end{equation}
Since $T^{-1}\sum_tf_tf_t'\overset{p}{\rightarrow}\Sigma_f$, which is positive definite by Assumption \ref{as: IV Regression}, $H\Sigma_fH'\overset{p}{\rightarrow}T^{-1}\hat{f}'\hat{f}=I_{N_f}$. Hence, with probability approaching one, $H$ is nonsingular, $H^{-1}=\Sigma_fH'(H\Sigma_fH')^{-1}$, and
\begin{equation}
    \|H^{-1}\|\leq\|\Sigma_f\|\,\|H\|\,\|(H\Sigma_fH')^{-1}\|=O_p(1).
\end{equation}
Since $H_F=I_p\otimes H$ and $p$ is fixed, $\|H_F\|+\|H_F^{-1}\|=O_p(1)$.

\runinhead{Step 2: Cross-products with the estimation error.}
Part \ref{lemma A1 in Bai and Ng IV: 1} of Lemma \ref{lemma: analogous Lemma A1 in Bai and Ng (2006) IV} gives $T^{-1}\mathcal{E}'\mathcal{E}=O_p(\delta_{NT}^{-2})$, part \ref{lemma A1 in Bai and Ng IV: 2} gives $T^{-1}\mathcal{E}'x=O_p(\delta_{NT}^{-2})$ and $T^{-1}\mathcal{E}'F=O_p(\delta_{NT}^{-2})$ because $m_t=(x_t,F_t')'$, and part \ref{lemma A1 in Bai and Ng IV: 5} gives $T^{-1}\mathcal{E}'Z=O_p(\delta_{NT}^{-2})$. Substituting $\hat{F}=FH_F'+\mathcal{E}$ and using $\|H_F\|=O_p(1)$, for $a\in\{x,Z\}$,
\begin{equation}\label{eq: sample moments lemma sample projections}
    \frac{1}{T}\hat{F}'\hat{F}=A_T+O_p(\delta_{NT}^{-2}),
    \qquad
    \frac{1}{T}\hat{F}'a=H_F\Bigl(\frac{1}{T}F'a\Bigr)+O_p(\delta_{NT}^{-2}),
    \qquad
    A_T=H_F\Bigl(\frac{1}{T}F'F\Bigr)H_F'.
\end{equation}

\runinhead{Step 3: The rotation cancels.}
By part~\ref{as: BaiNg assumptions_reg} of Assumption \ref{as: IV Regression}, $T^{-1}F'F\overset{p}{\rightarrow}\mathbb{E}[F_tF_t']$, a positive definite principal submatrix of $\Sigma_{DD}$, and $T^{-1}F'x$ and $T^{-1}F'Z$ are $O_p(1)$ as blocks of $T^{-1}\sum_tm_tD_t'$ and $T^{-1}\sum_tD_tD_t'$. By Step 1, $\|A_T^{-1}\|\leq\|H_F^{-1}\|^2\|(T^{-1}F'F)^{-1}\|=O_p(1)$, so equation \eqref{eq: sample moments lemma sample projections} and the identity $A^{-1}-B^{-1}=A^{-1}(B-A)B^{-1}$ give $(T^{-1}\hat{F}'\hat{F})^{-1}=A_T^{-1}+O_p(\delta_{NT}^{-2})$. Therefore, for $a,b\in\{x,Z\}$,
\begin{align}
    \frac{1}{T}a'P_{\hat{F}}b
    &=\Bigl(\frac{1}{T}a'\hat{F}\Bigr)\Bigl(\frac{1}{T}\hat{F}'\hat{F}\Bigr)^{-1}\Bigl(\frac{1}{T}\hat{F}'b\Bigr)
    =\Bigl(\frac{1}{T}a'F\Bigr)H_F'A_T^{-1}H_F\Bigl(\frac{1}{T}F'b\Bigr)+O_p(\delta_{NT}^{-2})
    \notag\\
    &=\Bigl(\frac{1}{T}a'F\Bigr)\Bigl(\frac{1}{T}F'F\Bigr)^{-1}\Bigl(\frac{1}{T}F'b\Bigr)+O_p(\delta_{NT}^{-2})
    =\frac{1}{T}a'P_Fb+O_p(\delta_{NT}^{-2}),
\end{align}
where the third equality uses $H_F'A_T^{-1}H_F=(T^{-1}F'F)^{-1}$. Since $a'M_Bb=a'b-a'P_Bb$, the lemma follows.

The bounds from Lemma~\ref{lemma: analogous Lemma A1 in Bai and Ng (2006) IV} used in Step 2 require neither nonsingularity of $\Sigma_{mD}$ nor a positive lower bound on $|\kappa|$. In particular, the proof of part~\ref{lemma A1 in Bai and Ng IV: 5} requires only independence of $\{z_t\}$ and $\{v_t\}$ and a uniformly bounded second moment of $z_t$ as restrictions on the instrument. No probability limit for $H$ is required, which completes the proof.
\end{proof}

\subsection{Proof of Corollary \ref{corollary: efficieny gains of aFA-LP relative to aLP-IV}}
\label{online apx: proof of corollary: efficieny gains of aFA-LP relative to aLP-IV}

\begin{proof}
The argument follows the proof of Corollary \ref{corollary: efficieny gains of FA-LP relative to aLP-IV}, with $F_t^a$ in place of $F_t$, so we describe only the differences. Throughout, we suppress the distinction between $T$ and $T-h$ for fixed $h$. For aFA-LP-IV, limits are taken as $N,T\rightarrow\infty$ with $\sqrt{T}/N\rightarrow0$; for aLP-IV, as $T\rightarrow\infty$.

\runinhead{Step 1. Decomposition of the regression errors.}
Let $u_{t+h}=y_{t+h}-\beta_hx_t$, so that $u_{t+h}=\alpha_h'F_t+e_{t+h}$ by equation \eqref{eq: true_FA-LP}. Write $u_{t+h}=\textbf{$I$}+\textbf{$II$}$, where
\begin{align}
    \textbf{$I$}
    &=
    \alpha_h'F_t
    +\mathcal{P}\bigl(v_{y,t+h}-\beta_hv_{x,t}\,\big|\,v_{y,t-1},\dots,v_{y,t-p},v_{x,t-1},\dots,v_{x,t-p}\bigr),\\
    \textbf{$II$}
    &=
    e_{t+h}
    -\mathcal{P}\bigl(v_{y,t+h}-\beta_hv_{x,t}\,\big|\,v_{y,t-1},\dots,v_{y,t-p},v_{x,t-1},\dots,v_{x,t-p}\bigr).
\end{align}
The two components have the following properties.
\begin{itemize}[leftmargin=*, itemsep=0.2em, topsep=0.2em]
    \item \textbf{$I$} is a linear combination of $F_t^a$. For $l=1,\dots,p$, $f_{t-l}$ is an element of $F_t$, so $v_{x,t-l}=x_{t-l}-\lambda_x'f_{t-l}$ and $v_{y,t-l}=y_{t-l}-\lambda_y'f_{t-l}$ are linear combinations of the elements of $F_t^a$.
    \item \textbf{$II$} is orthogonal to $F_t^a$ and $w_t^a$. By Assumption~\ref{as: AR(p) for v_t}, iterating the AR($p$) representations gives the projection residual of $v_{y,t+h}-\beta_hv_{x,t}$ in \textbf{$II$} as a linear combination of $\eta_{x,t}$ and $\eta_{y,t},\dots,\eta_{y,t+h}$. By equation \eqref{eq: FA-LP error decomposition}, the remaining terms involve only $\epsilon_{-1,t}$ and $\epsilon_{t+1},\dots,\epsilon_{t+h}$. Hence \textbf{$II$} is orthogonal to $\epsilon_s$ and $v_s$ for $s<t$ by Assumptions~\ref{as: factor dynamics} and~\ref{as: AR(p) for v_t}, and to $z_{t-1},\dots,z_{t-h}$ by equation \eqref{eq: residualized IV} and part (i) of Assumption~\ref{as: IV restrict}.
\end{itemize}
These properties give
\begin{equation}
    e_{t+h}^{aFA}
    =u_{t+h}-\mathcal{P}(u_{t+h}|F_t^a)
    =\textbf{$II$},
    \qquad
    \tilde{e}_{t+h}^{aLP}
    =u_{t+h}-\mathcal{P}(u_{t+h}|w_t^a)
    =\textbf{$I$}-\mathcal{P}(\textbf{$I$}|w_t^a)+\textbf{$II$},
\end{equation}
so that
\begin{equation}\label{eq: difference of residuals aFA-LP-IV}
    \tilde{e}_{t+h}^{aLP}-e_{t+h}^{aFA}
    =
    \textbf{$I$}-\mathcal{P}(\textbf{$I$}|w_t^a).
\end{equation}

\runinhead{Step 2. Asymptotic variances.}
Since $F_t^a$ depends only on past structural shocks and measurement errors, equation \eqref{eq: residualized IV} and part (i) of Assumption~\ref{as: IV restrict} give $\mathcal{P}(z_t|F_t^a)=0$. By the same assumption, Step 1 and the unit-effect normalization, $\mathbb{E}[z_te_{t+h}^{aFA}]=0$ and $\mathbb{E}[x_tz_t]=\kappa\neq0$, so the aFA-LP-IV estimand equals $\beta_h$. For $l\geq1$, neither $e_{t+h}^{aFA}$ nor $e_{t+h-l}^{aFA}$ contains $\epsilon_{1,t-l}$. Hence the IV scores $z_te_{t+h}^{aFA}$ are serially uncorrelated by the same argument as in Step 1 of the proof of Proposition~\ref{ps: valid EHW inference IV}.

With estimated factors, the proof of Theorem \ref{theorem: Consistency and Asymptotic Normality of FA-LP-IV estimator} applies with $\hat{F}_t^a$ in place of $\hat{F}_t$, because only the factor block of $\hat{F}_t^a$ is estimated. For $a\in\{x,y\}$ and $1\leq k,l\leq p$, the additional cross-products $T^{-1}\sum_t(\hat{f}_{t-l}-Hf_{t-l})v_{a,t-k}$ are $O_p(\delta_{NT}^{-2})$ by Step 5 of the proof of Lemma~\ref{lemma: analogous Lemma A1 in Bai and Ng (2006) IV}, since Assumption~\ref{as: AR(p) for v_t} covers the shift $l-k$. Hence the limiting distribution of $\hat{\beta}_{h,IV}^{aFA}$ is the same as with the true factors, and
\begin{equation}
    \operatorname{aVar}(\hat{\beta}_{h,IV}^{aFA})
    =
    \frac{\mathbb{E}\bigl[(z_te_{t+h}^{aFA})^2\bigr]}{\kappa^2},
    \qquad
    \operatorname{aVar}(\hat{\beta}_{h,IV}^{aLP})
    =
    \frac{\mathbb{E}\bigl[(z_t\tilde{e}_{t+h}^{aLP})^2\bigr]}{\kappa^2},
\end{equation}
where the second expression follows from equation \eqref{eq: avar aLP-IV} and Step 2 of the proof of Corollary~\ref{corollary: valid EHW inference aLP-IV}.

\runinhead{Step 3. Comparison of the numerators.}
By Step 1 and equation \eqref{eq: residualized errors in aLP}, both residuals depend only on structural shocks other than $\epsilon_{1,t}$, measurement errors and lagged instruments. Hence, by the conditional second-moment restriction in Corollary~\ref{corollary: efficieny gains of FA-LP relative to aLP-IV} and the law of iterated expectations,
\begin{equation}
    \mathbb{E}\bigl[(z_t\tilde{e}_{t+h}^{aLP})^2\bigr]-\mathbb{E}\bigl[(z_te_{t+h}^{aFA})^2\bigr]
    =
    \mathbb{E}[z_t^2]\,
    \Bigl\{\mathbb{E}\bigl[(\tilde{e}_{t+h}^{aLP})^2\bigr]-\mathbb{E}\bigl[(e_{t+h}^{aFA})^2\bigr]\Bigr\}.
\end{equation}
Since \textbf{$II$} is uncorrelated with $\textbf{$I$}-\mathcal{P}(\textbf{$I$}|w_t^a)$, equation \eqref{eq: difference of residuals aFA-LP-IV} gives
\begin{equation}
    \mathbb{E}\bigl[(\tilde{e}_{t+h}^{aLP})^2\bigr]-\mathbb{E}\bigl[(e_{t+h}^{aFA})^2\bigr]
    =
    \mathbb{E}\bigl[\{\textbf{$I$}-\mathcal{P}(\textbf{$I$}|w_t^a)\}^2\bigr]
    \geq0.
\end{equation}
Because $\mathbb{E}[z_t^2]>0$ and the two asymptotic variances share the same denominator, $\operatorname{aVar}(\hat{\beta}_{h,IV}^{aFA})\leq\operatorname{aVar}(\hat{\beta}_{h,IV}^{aLP})$, which completes the proof.
\end{proof}

\subsection{Proof of Corollary \ref{corollary: stronger identification of aFA-LP-IV than LP-IV}}
\label{online apx: proof of corollary: stronger identification of aFA-LP-IV than LP-IV}

\begin{proof}
The argument follows the proof of Proposition \ref{proposition: stronger identification of FA-LP-IV than LP-IV}, with $\hat{F}_t^a$ and $F_t^a$ in place of $\hat{F}_t$ and $F_t$ for FA-LP-IV, so we describe only the differences. Throughout, all limits are taken as $N,T\rightarrow\infty$ with $\sqrt{T}/N\rightarrow0$ along the local-to-zero sequence $\pi=C_r/\sqrt{T}$ with $0<C_r<\infty$, and Assumptions \ref{as: IV Regression} and \ref{as: LP-IV Regression} are interpreted along this sequence as in that proof. Let $F^a$ and $\hat{F}^a$ stack $F_t^{a\prime}$ and $\hat{F}_t^{a\prime}$. Since $F_t^a$ and $w_t$ depend only on $\{\epsilon_s\}_{s<t}$ and $\{v_s\}_{s<t}$, Assumption~\ref{as: IV restrict} gives $z_t-\mathcal{P}(z_t|F_t^a)=\tilde{z}_{w,t}=z_t$. As in Step 1 of the proof of Proposition~\ref{proposition: stronger identification of FA-LP-IV than LP-IV}, $\mathbb{E}[x_tz_t]=\kappa$ and $\mathbb{E}[z_t^2]\rightarrow[\Sigma_{DD}]_{11}=[\Sigma_{D_wD_w}]_{11}>0$.

\runinhead{Step 1. Decomposition of the policy variable.}
By Assumptions \ref{as: factor dynamics} and \ref{as: AR(p) for v_t}, $x_t=\lambda_x'f_t+v_{x,t}$ with $f_t=\sum_{l=1}^{p}C_lf_{t-l}+G\epsilon_t$ and $v_{x,t}=\sum_{l=1}^{p}\rho_{x,l}v_{x,t-l}+\eta_{x,t}$. Write $x_t=\textbf{$I$}+\textbf{$II$}$, where
\begin{equation}
    \textbf{$I$}
    =
    \lambda_x'\sum_{l=1}^{p}C_lf_{t-l}+\sum_{l=1}^{p}\rho_{x,l}v_{x,t-l},
    \qquad
    \textbf{$II$}
    =
    \lambda_x'G\epsilon_t+\eta_{x,t}.
\end{equation}
The two components have the following properties.
\begin{itemize}[leftmargin=*, itemsep=0.2em, topsep=0.2em]
    \item \textbf{$I$} is a linear combination of $F_t^a$. For $l=1,\dots,p$, $f_{t-l}$ is an element of $F_t$, so $v_{x,t-l}=x_{t-l}-\lambda_x'f_{t-l}$ is a linear combination of the elements of $F_t^a$.
    \item \textbf{$II$} is orthogonal to $F_t^a$ and $w_t$ since, by Assumptions~\ref{as: factor dynamics} and~\ref{as: AR(p) for v_t}, both $\epsilon_t$ and $\eta_{x,t}$ are orthogonal to $\epsilon_s$ and $v_s$ for $s<t$.
\end{itemize}
These properties give
\begin{equation}
    x_t-\mathcal{P}(x_t|F_t^a)
    =\textbf{$II$},
    \qquad
    \tilde{x}_{w,t}
    =x_t-\mathcal{P}(x_t|w_t)
    =\textbf{$I$}-\mathcal{P}(\textbf{$I$}|w_t)+\textbf{$II$},
\end{equation}
so that
\begin{equation}\label{eq: difference of residualized x_t aFA-LP-IV}
    \tilde{x}_{w,t}-[x_t-\mathcal{P}(x_t|F_t^a)]
    =
    \textbf{$I$}-\mathcal{P}(\textbf{$I$}|w_t).
\end{equation}

\runinhead{Step 2. Limiting concentration parameters.}
We first show that Lemma \ref{lemma: sample projections with estimated factors} holds with $\hat{F}^a$ and $F^a$ in place of $\hat{F}$ and $F$. Only the factor block of $\hat{F}^a$ is estimated, so
\begin{equation}
    \hat{F}^a=F^aH_a'+(\mathcal{E},0),
    \qquad
    H_a=\operatorname{diag}(H_F,I_{2p}),
\end{equation}
where $\mathcal{E}=\hat{F}-FH_F'$ is the estimation error in the proof of Lemma \ref{lemma: sample projections with estimated factors}, and $\|H_a\|+\|H_a^{-1}\|=O_p(1)$ by Step 1 of that proof. The cross-products $T^{-1}\mathcal{E}'\mathcal{E}$, $T^{-1}\mathcal{E}'F$, $T^{-1}\mathcal{E}'x$, and $T^{-1}\mathcal{E}'Z$ are $O_p(\delta_{NT}^{-2})$ as in that proof. The additional cross-products of $\mathcal{E}$ with the lagged observables in $F^a$ consist of terms involving $\lambda_a'f_{t-k}$, which are covered by part \ref{lemma A1 in Bai and Ng IV: 2} of Lemma \ref{lemma: analogous Lemma A1 in Bai and Ng (2006) IV}, and terms $T^{-1}\sum_t(\hat{f}_{t-l}-Hf_{t-l})v_{a,t-k}$ for $a\in\{x,y\}$ and $1\leq k,l\leq p$. The latter involve the time shift $l-k\in\{-(p-1),\dots,p-1\}$ and are $O_p(\delta_{NT}^{-2})$ by the argument for class (b) in Step 5 of the proof of Lemma \ref{lemma: analogous Lemma A1 in Bai and Ng (2006) IV}, applied with the lag range $l=-p,\dots,h+p$ in Assumption \ref{as: AR(p) for v_t}. Finally, $\mathbb{E}[F_t^aF_t^{a\prime}]$ is positive definite as a principal submatrix of $\Sigma_{DD}$ under part~\ref{as: BaiNg assumptions_reg} of Assumption \ref{as: IV Regression} with $F_t^a$ in place of $F_t$, and the same part gives $T^{-1}F^{a\prime}x=O_p(1)$ and $T^{-1}F^{a\prime}Z=O_p(1)$. Steps 2 and 3 of the proof of Lemma \ref{lemma: sample projections with estimated factors}, in which the rotation $H_a$ cancels, therefore give
\begin{equation}
    \frac{1}{T}a'M_{\hat{F}^a}b=\frac{1}{T}a'M_{F^a}b+O_p(\delta_{NT}^{-2}),
    \qquad a,b\in\{x,Z\}.
\end{equation}

Steps 2 and 3 of the proof of Proposition \ref{proposition: stronger identification of FA-LP-IV than LP-IV} then apply to aFA-LP-IV, with $M_{\hat{F}^a}$, $M_{F^a}$, and $x_t-\mathcal{P}(x_t|F_t^a)$ in place of $M_{\hat{F}}$, $M_F$, and $\tilde{x}_{F,t}$. Since $z_t$ is uncorrelated with $F_t^a$, $T^{-1}Z'M_{\hat{F}^a}Z\overset{p}{\rightarrow}[\Sigma_{DD}]_{11}$, and the laws of large numbers in part~\ref{as: BaiNg assumptions_reg} of Assumption \ref{as: IV Regression} with $F_t^a$ in place of $F_t$, including that for $x_t^2$, give
\begin{equation}
    \sigma_{\tilde{\xi}_{a\hat{F}}}^2
    \overset{p}{\rightarrow}
    \mathbb{E}\bigl[\{x_t-\mathcal{P}(x_t|F_t^a)\}^2\bigr]
    =
    \mathbb{E}[(\textbf{$II$})^2]
\end{equation}
by Step 1. Steps 2 and 3 of the proof of Proposition \ref{proposition: stronger identification of FA-LP-IV than LP-IV} do not use the linear unpredictability of $v_{x,t}$ from $w_t$, so they also apply to LP-IV unchanged. Hence
\begin{equation}
    \operatorname{plim}\,\mu_{a\hat{F}}^2=\frac{C_r^2\,[\Sigma_{DD}]_{11}}{\mathbb{E}[(\textbf{$II$})^2]},
    \qquad
    \operatorname{plim}\,\mu_w^2=\frac{C_r^2\,[\Sigma_{DD}]_{11}}{\mathbb{E}[\tilde{x}_{w,t}^{\,2}]},
\end{equation}
where both denominators are positive by Step 3.

\runinhead{Step 3. Comparison of the limiting first-stage error variances.}
Since $\eta_{x,t}$ is independent of $\epsilon_t$, the unit-effect normalization gives $\mathbb{E}[(\textbf{$II$})^2]\geq(\lambda_x'G\iota_1)^2\sigma_1^2=\sigma_1^2>0$. Since \textbf{$II$} is uncorrelated with $\textbf{$I$}-\mathcal{P}(\textbf{$I$}|w_t)$, equation \eqref{eq: difference of residualized x_t aFA-LP-IV} gives
\begin{equation}
    \mathbb{E}[\tilde{x}_{w,t}^{\,2}]-\mathbb{E}[(\textbf{$II$})^2]
    =
    \mathbb{E}\bigl[\{\textbf{$I$}-\mathcal{P}(\textbf{$I$}|w_t)\}^2\bigr]
    \geq0.
\end{equation}
Since $C_r^2\,[\Sigma_{DD}]_{11}>0$, $\operatorname{plim}\,\mu_{a\hat{F}}^2\geq\operatorname{plim}\,\mu_w^2$, which completes the proof.
\end{proof}

\newpage
\section{Additional Simulation Results}
\label{online apx: additional simulation results}

\begin{table}[!htbp]
    \centering
    \small
    \setlength{\tabcolsep}{7pt}
    \renewcommand{\arraystretch}{1.1}
    \begin{threeparttable}
        \caption{NUMBER OF SERIES ($T=250$): POINT ESTIMATES AND IV STRENGTH}
        \label{tab:panel-size-t250-estimation}
        \begin{tabular}{@{}lr*{5}{>{\centering\arraybackslash}p{1.8cm}}@{}}
            \toprule
            & & \multicolumn{3}{c}{Number of series} & \multicolumn{2}{c}{Diff Relative to $N=207$} \\
            \cmidrule(lr){3-5}\cmidrule(l){6-7}
            Statistic & $h$ & $N=50$ & $N=100$ & $N=207$ & $N=50$ & $N=100$ \\
            \midrule
            \multirow{5}{*}{Bias} & $4$ & $-0.065$ & $-0.073$ & $-0.073$ & $11.2\%$ & $-0.4\%$ \\
             & $8$ & $-0.071$ & $-0.072$ & $-0.064$ & $-10.1\%$ & $-11.6\%$ \\
             & $12$ & $-0.027$ & $-0.024$ & $-0.014$ & $-92.0\%$ & $-73.3\%$ \\
             & $16$ & $-0.003$ & $0.004$ & $0.013$ & $76.1\%$ & $68.5\%$ \\
             & $20$ & $0.018$ & $0.024$ & $0.034$ & $47.4\%$ & $31.3\%$ \\
            \addlinespace[0.6em]
            \multirow{5}{*}{Std.} & $4$ & $0.149$ & $0.153$ & $0.145$ & $-2.9\%$ & $-5.6\%$ \\
             & $8$ & $0.162$ & $0.174$ & $0.165$ & $1.8\%$ & $-5.1\%$ \\
             & $12$ & $0.163$ & $0.171$ & $0.163$ & $0.1\%$ & $-4.7\%$ \\
             & $16$ & $0.181$ & $0.177$ & $0.174$ & $-4.2\%$ & $-1.8\%$ \\
             & $20$ & $0.188$ & $0.191$ & $0.182$ & $-3.6\%$ & $-4.9\%$ \\
            \addlinespace[0.6em]
            \multirow{5}{*}{RMSE} & $4$ & $0.163$ & $0.170$ & $0.162$ & $-0.2\%$ & $-4.6\%$ \\
             & $8$ & $0.177$ & $0.188$ & $0.177$ & $0.1\%$ & $-6.0\%$ \\
             & $12$ & $0.165$ & $0.172$ & $0.163$ & $-0.9\%$ & $-5.4\%$ \\
             & $16$ & $0.181$ & $0.177$ & $0.174$ & $-3.9\%$ & $-1.6\%$ \\
             & $20$ & $0.189$ & $0.192$ & $0.185$ & $-2.3\%$ & $-3.8\%$ \\
            \addlinespace[0.6em]
            \multirow{5}{*}{$F$-statistic} & $4$ & $25.09$ & $23.58$ & $24.86$ & $0.9\%$ & $-5.1\%$ \\
             & $8$ & $24.31$ & $22.84$ & $24.06$ & $1.0\%$ & $-5.1\%$ \\
             & $12$ & $23.52$ & $22.10$ & $23.27$ & $1.1\%$ & $-5.0\%$ \\
             & $16$ & $22.64$ & $21.40$ & $22.50$ & $0.6\%$ & $-4.9\%$ \\
             & $20$ & $21.82$ & $20.55$ & $21.65$ & $0.8\%$ & $-5.1\%$ \\
            \bottomrule
        \end{tabular}
        \begin{tablenotes}[flushleft]
            \footnotesize
            \item \textit{Notes:} The three series-number columns report bias, standard deviation, root mean squared error, and first-stage $F$-statistics for FA-LP-IV with $N=50,100,207$ series, respectively, at horizons $h=4,8,12,16,20$. The last two columns report percentage reductions in absolute bias, standard deviation, and root mean squared error, and percentage increases in the first-stage $F$-statistic, relative to the $N=207$ specification. Positive values indicate improvement. Results are based on 1000 Monte Carlo replications with a sample size of $T=250$ and $N_f=6$ factors.
        \end{tablenotes}
    \end{threeparttable}
\end{table}

\begin{table}[!htbp]
    \centering
    \small
    \setlength{\tabcolsep}{7pt}
    \renewcommand{\arraystretch}{1.1}
    \begin{threeparttable}
        \caption{NUMBER OF SERIES ($T=250$): CI COVERAGE AND LENGTH}
        \label{tab:panel-size-t250-inference}
        \begin{tabular}{@{}lr*{5}{>{\centering\arraybackslash}p{1.8cm}}@{}}
            \toprule
            & & \multicolumn{3}{c}{Number of series} & \multicolumn{2}{c}{Diff Relative to $N=207$} \\
            \cmidrule(lr){3-5}\cmidrule(l){6-7}
            Statistic & $h$ & $N=50$ & $N=100$ & $N=207$ & $N=50$ & $N=100$ \\
            \midrule
            \multirow{5}{*}{Coverage} & $4$ & $86.50$ & $85.50$ & $84.90$ & $1.60$ & $0.60$ \\
             & $8$ & $87.90$ & $87.00$ & $88.70$ & $-0.80$ & $-1.70$ \\
             & $12$ & $90.60$ & $91.50$ & $92.20$ & $-1.60$ & $-0.70$ \\
             & $16$ & $89.10$ & $91.10$ & $89.30$ & $-0.20$ & $1.80$ \\
             & $20$ & $87.90$ & $89.30$ & $87.70$ & $0.20$ & $1.60$ \\
            \addlinespace[0.6em]
            \multirow{5}{*}{CI length} & $4$ & $0.465$ & $0.479$ & $0.465$ & $0.1\%$ & $-2.9\%$ \\
             & $8$ & $0.504$ & $0.521$ & $0.506$ & $0.3\%$ & $-3.0\%$ \\
             & $12$ & $0.521$ & $0.537$ & $0.522$ & $0.3\%$ & $-2.7\%$ \\
             & $16$ & $0.538$ & $0.552$ & $0.540$ & $0.3\%$ & $-2.3\%$ \\
             & $20$ & $0.554$ & $0.575$ & $0.558$ & $0.8\%$ & $-3.1\%$ \\
            \bottomrule
        \end{tabular}
        \begin{tablenotes}[flushleft]
            \footnotesize
            \item \textit{Notes:} The three series-number columns report coverage rates and average lengths of nominal $95\%$ confidence intervals for FA-LP-IV with $N=50,100,207$ series, respectively, at horizons $h=4,8,12,16,20$. Coverage rate is reported in percent. The last two columns report percentage-point increases in coverage rate and percentage reductions in average length relative to the $N=207$ specification. Positive values indicate higher coverage or shorter intervals. Results are based on 1000 Monte Carlo replications with a sample size of $T=250$ and $N_f=6$ factors.
        \end{tablenotes}
    \end{threeparttable}
\end{table}

\begin{table}[!htbp]
    \centering
    \small
    \setlength{\tabcolsep}{7pt}
    \renewcommand{\arraystretch}{1.1}
    \begin{threeparttable}
        \caption{NUMBER OF SERIES ($T=1000$): POINT ESTIMATES AND IV STRENGTH}
        \label{tab:panel-size-t1000-estimation}
        \begin{tabular}{@{}lr*{5}{>{\centering\arraybackslash}p{1.8cm}}@{}}
            \toprule
            & & \multicolumn{3}{c}{Number of series} & \multicolumn{2}{c}{Diff Relative to $N=207$} \\
            \cmidrule(lr){3-5}\cmidrule(l){6-7}
            Statistic & $h$ & $N=50$ & $N=100$ & $N=207$ & $N=50$ & $N=100$ \\
            \midrule
            \multirow{5}{*}{Bias} & $4$ & $-0.036$ & $-0.043$ & $-0.026$ & $-37.8\%$ & $-63.9\%$ \\
             & $8$ & $-0.068$ & $-0.068$ & $-0.044$ & $-54.9\%$ & $-56.1\%$ \\
             & $12$ & $-0.062$ & $-0.061$ & $-0.036$ & $-74.5\%$ & $-70.2\%$ \\
             & $16$ & $-0.049$ & $-0.047$ & $-0.023$ & $-116.9\%$ & $-107.5\%$ \\
             & $20$ & $-0.042$ & $-0.042$ & $-0.017$ & $-147.3\%$ & $-144.7\%$ \\
            \addlinespace[0.6em]
            \multirow{5}{*}{Std.} & $4$ & $0.074$ & $0.076$ & $0.069$ & $-7.6\%$ & $-9.3\%$ \\
             & $8$ & $0.086$ & $0.087$ & $0.079$ & $-7.9\%$ & $-9.6\%$ \\
             & $12$ & $0.090$ & $0.090$ & $0.083$ & $-8.4\%$ & $-9.1\%$ \\
             & $16$ & $0.101$ & $0.099$ & $0.089$ & $-13.5\%$ & $-12.2\%$ \\
             & $20$ & $0.102$ & $0.102$ & $0.094$ & $-9.0\%$ & $-8.8\%$ \\
            \addlinespace[0.6em]
            \multirow{5}{*}{RMSE} & $4$ & $0.083$ & $0.087$ & $0.074$ & $-11.9\%$ & $-17.7\%$ \\
             & $8$ & $0.109$ & $0.110$ & $0.091$ & $-20.5\%$ & $-22.0\%$ \\
             & $12$ & $0.109$ & $0.109$ & $0.090$ & $-21.1\%$ & $-20.7\%$ \\
             & $16$ & $0.112$ & $0.110$ & $0.092$ & $-22.4\%$ & $-20.3\%$ \\
             & $20$ & $0.111$ & $0.110$ & $0.095$ & $-16.0\%$ & $-15.7\%$ \\
            \addlinespace[0.6em]
            \multirow{5}{*}{$F$-statistic} & $4$ & $114.12$ & $106.18$ & $112.04$ & $1.9\%$ & $-5.2\%$ \\
             & $8$ & $113.20$ & $105.28$ & $111.14$ & $1.9\%$ & $-5.3\%$ \\
             & $12$ & $112.37$ & $104.53$ & $110.30$ & $1.9\%$ & $-5.2\%$ \\
             & $16$ & $111.40$ & $103.66$ & $109.35$ & $1.9\%$ & $-5.2\%$ \\
             & $20$ & $110.58$ & $102.86$ & $108.51$ & $1.9\%$ & $-5.2\%$ \\
            \bottomrule
        \end{tabular}
        \begin{tablenotes}[flushleft]
            \footnotesize
            \item \textit{Notes:} The three series-number columns report bias, standard deviation, root mean squared error, and first-stage $F$-statistics for FA-LP-IV with $N=50,100,207$ series, respectively, at horizons $h=4,8,12,16,20$. The last two columns report percentage reductions in absolute bias, standard deviation, and root mean squared error, and percentage increases in the first-stage $F$-statistic, relative to the $N=207$ specification. Positive values indicate improvement. Results are based on 1000 Monte Carlo replications with a sample size of $T=1000$ and $N_f=6$ factors.
        \end{tablenotes}
    \end{threeparttable}
\end{table}

\begin{table}[!htbp]
    \centering
    \small
    \setlength{\tabcolsep}{7pt}
    \renewcommand{\arraystretch}{1.1}
    \begin{threeparttable}
        \caption{NUMBER OF SERIES ($T=1000$): CI COVERAGE AND LENGTH}
        \label{tab:panel-size-t1000-inference}
        \begin{tabular}{@{}lr*{5}{>{\centering\arraybackslash}p{1.8cm}}@{}}
            \toprule
            & & \multicolumn{3}{c}{Number of series} & \multicolumn{2}{c}{Diff Relative to $N=207$} \\
            \cmidrule(lr){3-5}\cmidrule(l){6-7}
            Statistic & $h$ & $N=50$ & $N=100$ & $N=207$ & $N=50$ & $N=100$ \\
            \midrule
            \multirow{5}{*}{Coverage} & $4$ & $83.50$ & $81.60$ & $88.60$ & $-5.10$ & $-7.00$ \\
             & $8$ & $76.60$ & $76.30$ & $84.60$ & $-8.00$ & $-8.30$ \\
             & $12$ & $79.20$ & $81.40$ & $87.10$ & $-7.90$ & $-5.70$ \\
             & $16$ & $79.10$ & $80.90$ & $87.70$ & $-8.60$ & $-6.80$ \\
             & $20$ & $83.00$ & $84.20$ & $86.80$ & $-3.80$ & $-2.60$ \\
            \addlinespace[0.6em]
            \multirow{5}{*}{CI length} & $4$ & $0.226$ & $0.234$ & $0.227$ & $0.3\%$ & $-3.1\%$ \\
             & $8$ & $0.253$ & $0.261$ & $0.251$ & $-0.9\%$ & $-4.1\%$ \\
             & $12$ & $0.265$ & $0.274$ & $0.264$ & $-0.7\%$ & $-3.9\%$ \\
             & $16$ & $0.276$ & $0.284$ & $0.274$ & $-1.0\%$ & $-3.8\%$ \\
             & $20$ & $0.287$ & $0.296$ & $0.285$ & $-0.7\%$ & $-3.7\%$ \\
            \bottomrule
        \end{tabular}
        \begin{tablenotes}[flushleft]
            \footnotesize
            \item \textit{Notes:} The three series-number columns report coverage rates and average lengths of nominal $95\%$ confidence intervals for FA-LP-IV with $N=50,100,207$ series, respectively, at horizons $h=4,8,12,16,20$. Coverage rate is reported in percent. The last two columns report percentage-point increases in coverage rate and percentage reductions in average length relative to the $N=207$ specification. Positive values indicate higher coverage or shorter intervals. Results are based on 1000 Monte Carlo replications with a sample size of $T=1000$ and $N_f=6$ factors.
        \end{tablenotes}
    \end{threeparttable}
\end{table}

\begin{table}[!htbp]
    \centering
    \small
    \setlength{\tabcolsep}{2pt}
    \renewcommand{\arraystretch}{1.1}
    \begin{threeparttable}
        \caption{STATIONARY DGP: POINT ESTIMATES AND IV STRENGTH}
        \label{tab:stationary-baseline-estimation}
        \begin{tabular}{@{}lr*{7}{>{\centering\arraybackslash}p{1.6cm}}@{}}
            \toprule
            & & \multicolumn{4}{c}{Method} & \multicolumn{3}{c}{Diff Relative to LP-IV} \\
            \cmidrule(lr){3-6}\cmidrule(l){7-9}
            Statistic & $h$ & LP-IV & aLP-IV & FA-LP-IV & Oracle & aLP-IV & FA-LP-IV & Oracle \\
            \midrule
            \multirow{5}{*}{Bias} & $4$ & $-0.09$ & $-0.08$ & $-0.01$ & $-0.01$ & $11.7\%$ & $83.5\%$ & $93.4\%$ \\
             & $8$  & $-0.02$ & $-0.03$ & $-0.01$ & $0.00$ & $-29.7\%$ & $67.1\%$ & $89.1\%$ \\
             & $12$ & $0.01$ & $0.01$ & $0.01$ & $0.01$ & $-15.4\%$ & $40.4\%$ & $18.5\%$ \\
             & $16$ & $0.01$ & $0.01$ & $0.01$ & $0.01$ & $-54.5\%$ & $-22.9\%$ & $17.9\%$ \\
             & $20$ & $0.00$ & $-0.02$ & $0.00$ & $0.00$ & $-398.8\%$ & $57.2\%$ & $59.2\%$ \\
            \addlinespace[0.6em]
            \multirow{5}{*}{Std.} & $4$ & $0.21$ & $0.27$ & $0.16$ & $0.15$ & $-29.3\%$ & $20.3\%$ & $28.3\%$ \\
             & $8$  & $0.21$ & $0.26$ & $0.16$ & $0.15$ & $-26.9\%$ & $24.2\%$ & $28.1\%$ \\
             & $12$ & $0.25$ & $0.32$ & $0.17$ & $0.15$ & $-31.9\%$ & $31.6\%$ & $37.3\%$ \\
             & $16$ & $0.24$ & $0.33$ & $0.17$ & $0.16$ & $-40.1\%$ & $27.3\%$ & $32.4\%$ \\
             & $20$ & $0.22$ & $0.77$ & $0.18$ & $0.16$ & $-254.2\%$ & $16.9\%$ & $27.1\%$ \\
            \addlinespace[0.6em]
            \multirow{5}{*}{RMSE} & $4$ & $0.23$ & $0.28$ & $0.17$ & $0.15$ & $-23.7\%$ & $26.7\%$ & $34.3\%$ \\
             & $8$  & $0.21$ & $0.26$ & $0.16$ & $0.15$ & $-26.9\%$ & $24.5\%$ & $28.5\%$ \\
             & $12$ & $0.25$ & $0.32$ & $0.17$ & $0.15$ & $-31.9\%$ & $31.6\%$ & $37.3\%$ \\
             & $16$ & $0.24$ & $0.33$ & $0.17$ & $0.16$ & $-40.1\%$ & $27.2\%$ & $32.4\%$ \\
             & $20$ & $0.22$ & $0.77$ & $0.18$ & $0.16$ & $-254.3\%$ & $16.9\%$ & $27.1\%$ \\
            \addlinespace[0.6em]
            \multirow{5}{*}{$F$-statistic} & $4$ & $15.20$ & $13.96$ & $24.26$ & $28.90$ & $-8.2\%$ & $59.6\%$ & $90.1\%$ \\
             & $8$  & $14.69$ & $13.26$ & $23.45$ & $27.86$ & $-9.7\%$ & $59.6\%$ & $89.7\%$ \\
             & $12$ & $14.17$ & $12.55$ & $22.60$ & $26.84$ & $-11.4\%$ & $59.5\%$ & $89.4\%$ \\
             & $16$ & $13.74$ & $11.90$ & $21.81$ & $25.83$ & $-13.4\%$ & $58.7\%$ & $88.0\%$ \\
             & $20$ & $13.16$ & $11.09$ & $20.92$ & $24.78$ & $-15.7\%$ & $59.0\%$ & $88.3\%$ \\
            \bottomrule
        \end{tabular}
        \begin{tablenotes}[flushleft]
            \footnotesize
            \item \textit{Notes:} The four method columns report bias, standard deviation, root mean squared error, and first-stage $F$-statistics for LP-IV, aLP-IV, FA-LP-IV, and oracle FA-LP-IV, respectively, at horizons $h=4,8,12,16,20$. Oracle FA-LP-IV uses the true factors. The last three columns report percentage reductions in absolute bias, standard deviation, and root mean squared error, and percentage increases in the first-stage $F$-statistic, relative to LP-IV. Positive values indicate improvement. Data are generated from a stationary dynamic factor model. All other simulation settings follow the baseline specification. Results are based on 1000 Monte Carlo replications with a sample size of $T=250$, $N=207$ series, and $N_f=6$ factors.
        \end{tablenotes}
    \end{threeparttable}
\end{table}

\begin{table}[!htbp]
    \centering
    \small
    \setlength{\tabcolsep}{2pt}
    \renewcommand{\arraystretch}{1.1}
    \begin{threeparttable}
        \caption{STATIONARY DGP: CI COVERAGE AND LENGTH}
        \label{tab:stationary-baseline-inference}
        \begin{tabular}{@{}lr*{8}{>{\centering\arraybackslash}p{1.6cm}}@{}}
            \toprule
            & & \multicolumn{4}{c}{EHW} & \multicolumn{4}{c}{HAR} \\
            \cmidrule(lr){3-6}\cmidrule(l){7-10}
            Statistic & $h$ & LP-IV & aLP-IV & FA-LP-IV & Oracle & LP-IV & aLP-IV & FA-LP-IV & Oracle \\
            \midrule
            \multirow{5}{*}{Coverage} & $4$ & $95.1$ & $95.3$ & $94.8$ & $94.4$ & $93.6$ & $95.0$ & $94.7$ & $94.3$ \\
             & $8$  & $96.8$ & $96.1$ & $96.0$ & $96.0$ & $96.4$ & $96.0$ & $96.8$ & $95.9$ \\
             & $12$ & $96.7$ & $96.0$ & $94.5$ & $95.2$ & $96.2$ & $96.7$ & $94.0$ & $94.9$ \\
             & $16$ & $96.1$ & $94.5$ & $94.9$ & $93.3$ & $95.6$ & $95.5$ & $94.9$ & $93.8$ \\
             & $20$ & $98.0$ & $95.7$ & $95.4$ & $94.7$ & $96.6$ & $95.3$ & $95.7$ & $95.8$ \\
            \addlinespace[0.6em]
            \multirow{5}{*}{CI length} & $4$ & $0.77$ & $1.42$ & $0.58$ & $0.53$ & $0.80$ & $1.49$ & $0.62$ & $0.57$ \\
             & $8$  & $0.79$ & $0.97$ & $0.60$ & $0.55$ & $0.82$ & $1.07$ & $0.63$ & $0.58$ \\
             & $12$ & $0.83$ & $1.09$ & $0.61$ & $0.56$ & $0.88$ & $1.18$ & $0.65$ & $0.60$ \\
             & $16$ & $0.84$ & $1.05$ & $0.62$ & $0.57$ & $0.88$ & $1.14$ & $0.67$ & $0.61$ \\
             & $20$ & $0.85$ & $7.35$ & $0.64$ & $0.58$ & $0.89$ & $9.56$ & $0.69$ & $0.62$ \\
            \bottomrule
        \end{tabular}
        \begin{tablenotes}[flushleft]
            \footnotesize
            \item \textit{Notes:} The table reports coverage rates and average lengths of nominal $95\%$ confidence intervals for LP-IV, aLP-IV, FA-LP-IV, and oracle FA-LP-IV at horizons $h=4,8,12,16,20$. Oracle FA-LP-IV uses the true factors. The first four method columns use Eicker--Huber--White (EHW) standard errors, and the last four use heteroskedasticity- and autocorrelation-robust (HAR) standard errors. Coverage is reported in percent. Data are generated from a stationary dynamic factor model. All other simulation settings follow the baseline specification. Results are based on 1000 Monte Carlo replications with a sample size of $T=250$, $N=207$ series, and $N_f=6$ factors.
        \end{tablenotes}
    \end{threeparttable}
\end{table}

\begin{table}[!htbp]
    \centering
    \small
    \setlength{\tabcolsep}{6pt}
    \renewcommand{\arraystretch}{1.1}
    \begin{threeparttable}
        \caption{IV WITHOUT LAGGED SHOCKS ($T=250$): POINT ESTIMATES AND IV STRENGTH}
        \label{tab:iv-no-lagged-shocks-t250-estimation}
        \begin{tabular}{@{}lr*{7}{>{\centering\arraybackslash}p{1.6cm}}@{}}
            \toprule
            & & \multicolumn{4}{c}{Method} & \multicolumn{3}{c}{Diff Relative to LP-IV} \\
            \cmidrule(lr){3-6}\cmidrule(l){7-9}
            Statistic & $h$ & LP-IV & aLP-IV & FA-LP-IV & Oracle & aLP-IV & FA-LP-IV & Oracle \\
            \midrule
            \multirow{5}{*}{Bias} & $4$ & $-0.03$ & $-0.04$ & $-0.05$ & $-0.06$ & $-37.7\%$ & $-69.8\%$ & $-117.4\%$ \\
             & $8$  & $-0.02$ & $-0.04$ & $-0.04$ & $-0.06$ & $-46.4\%$ & $-79.4\%$ & $-123.1\%$ \\
             & $12$ & $0.00$ & $-0.01$ & $-0.01$ & $-0.02$ & $-1839.9\%$ & $-2841.9\%$ & $-4176.1\%$ \\
             & $16$ & $0.01$ & $0.00$ & $0.01$ & $0.00$ & $73.0\%$ & $51.1\%$ & $89.3\%$ \\
             & $20$ & $0.02$ & $0.01$ & $0.02$ & $0.02$ & $48.4\%$ & $-5.7\%$ & $4.6\%$ \\
            \addlinespace[0.6em]
            \multirow{5}{*}{Std.} & $4$ & $0.12$ & $0.13$ & $0.11$ & $0.11$ & $-5.5\%$ & $7.7\%$ & $7.2\%$ \\
             & $8$  & $0.13$ & $0.15$ & $0.13$ & $0.12$ & $-10.1\%$ & $6.3\%$ & $8.1\%$ \\
             & $12$ & $0.14$ & $0.15$ & $0.13$ & $0.13$ & $-9.0\%$ & $8.2\%$ & $8.3\%$ \\
             & $16$ & $0.14$ & $0.16$ & $0.13$ & $0.13$ & $-12.1\%$ & $6.5\%$ & $7.1\%$ \\
             & $20$ & $0.15$ & $0.18$ & $0.14$ & $0.13$ & $-15.7\%$ & $11.0\%$ & $13.4\%$ \\
            \addlinespace[0.6em]
            \multirow{5}{*}{RMSE} & $4$ & $0.13$ & $0.14$ & $0.12$ & $0.13$ & $-7.5\%$ & $1.9\%$ & $-3.5\%$ \\
             & $8$  & $0.14$ & $0.15$ & $0.13$ & $0.14$ & $-11.5\%$ & $2.2\%$ & $0.9\%$ \\
             & $12$ & $0.14$ & $0.15$ & $0.13$ & $0.13$ & $-9.1\%$ & $7.8\%$ & $7.4\%$ \\
             & $16$ & $0.14$ & $0.16$ & $0.13$ & $0.13$ & $-11.5\%$ & $6.9\%$ & $7.6\%$ \\
             & $20$ & $0.16$ & $0.18$ & $0.14$ & $0.13$ & $-14.9\%$ & $10.7\%$ & $13.2\%$ \\
            \addlinespace[0.6em]
            \multirow{5}{*}{$F$-statistic} & $4$ & $29.54$ & $29.26$ & $31.95$ & $34.37$ & $-0.9\%$ & $8.2\%$ & $16.3\%$ \\
             & $8$  & $28.50$ & $27.72$ & $30.87$ & $33.21$ & $-2.7\%$ & $8.3\%$ & $16.5\%$ \\
             & $12$ & $27.44$ & $26.22$ & $29.73$ & $31.97$ & $-4.5\%$ & $8.3\%$ & $16.5\%$ \\
             & $16$ & $26.43$ & $24.84$ & $28.59$ & $30.78$ & $-6.0\%$ & $8.2\%$ & $16.5\%$ \\
             & $20$ & $25.35$ & $23.34$ & $27.48$ & $29.56$ & $-7.9\%$ & $8.4\%$ & $16.6\%$ \\
            \bottomrule
        \end{tabular}
        \begin{tablenotes}[flushleft]
            \footnotesize
            \item \textit{Notes:} The four method columns report bias, standard deviation, root mean squared error, and first-stage $F$-statistics for LP-IV, aLP-IV, FA-LP-IV, and oracle FA-LP-IV, respectively, at horizons $h=4,8,12,16,20$. Oracle FA-LP-IV uses the true factors. The last three columns report percentage reductions in absolute bias, standard deviation, and root mean squared error, and percentage increases in the first-stage $F$-statistic, relative to LP-IV. Positive values indicate improvement. Results are based on 1000 Monte Carlo replications with a sample size of $T=250$, $N=207$ series, and $N_f=6$ factors.
        \end{tablenotes}
    \end{threeparttable}
\end{table}

\begin{table}[!htbp]
    \centering
    \small
    \setlength{\tabcolsep}{2pt}
    \renewcommand{\arraystretch}{1.1}
    \begin{threeparttable}
        \caption{IV WITHOUT LAGGED SHOCKS ($T=250$): CI COVERAGE AND LENGTH}
        \label{tab:iv-no-lagged-shocks-t250-inference}
        \begin{tabular}{@{}lr*{8}{>{\centering\arraybackslash}p{1.6cm}}@{}}
            \toprule
            & & \multicolumn{4}{c}{EHW} & \multicolumn{4}{c}{HAR} \\
            \cmidrule(lr){3-6}\cmidrule(l){7-10}
            Statistic & $h$ & LP-IV & aLP-IV & FA-LP-IV & Oracle & LP-IV & aLP-IV & FA-LP-IV & Oracle \\
            \midrule
            \multirow{5}{*}{Coverage} & $4$ & $92.4$ & $89.4$ & $89.4$ & $85.4$ & $91.3$ & $89.9$ & $88.8$ & $86.4$ \\
             & $8$  & $95.2$ & $90.9$ & $92.2$ & $90.2$ & $93.5$ & $92.4$ & $92.6$ & $91.2$ \\
             & $12$ & $94.1$ & $91.9$ & $93.5$ & $93.1$ & $93.9$ & $92.7$ & $93.1$ & $93.8$ \\
             & $16$ & $93.2$ & $89.1$ & $92.2$ & $92.2$ & $92.5$ & $91.4$ & $93.0$ & $92.4$ \\
             & $20$ & $92.7$ & $88.1$ & $92.4$ & $91.2$ & $91.5$ & $88.5$ & $91.4$ & $91.1$ \\
            \addlinespace[0.6em]
            \multirow{5}{*}{CI length} & $4$ & $0.44$ & $0.44$ & $0.40$ & $0.39$ & $0.45$ & $0.47$ & $0.42$ & $0.41$ \\
             & $8$  & $0.47$ & $0.47$ & $0.43$ & $0.42$ & $0.49$ & $0.51$ & $0.45$ & $0.44$ \\
             & $12$ & $0.49$ & $0.49$ & $0.45$ & $0.44$ & $0.50$ & $0.53$ & $0.47$ & $0.46$ \\
             & $16$ & $0.50$ & $0.50$ & $0.47$ & $0.46$ & $0.52$ & $0.54$ & $0.49$ & $0.48$ \\
             & $20$ & $0.52$ & $0.52$ & $0.48$ & $0.47$ & $0.53$ & $0.55$ & $0.49$ & $0.49$ \\
            \bottomrule
        \end{tabular}
        \begin{tablenotes}[flushleft]
            \footnotesize
            \item \textit{Notes:} The table reports coverage rates and average lengths of nominal $95\%$ confidence intervals for LP-IV, aLP-IV, FA-LP-IV, and oracle FA-LP-IV at horizons $h=4,8,12,16,20$. Oracle FA-LP-IV uses the true factors. The first four method columns use Eicker--Huber--White (EHW) standard errors, and the last four use heteroskedasticity- and autocorrelation-robust (HAR) standard errors. Coverage is reported in percent. Results are based on 1000 Monte Carlo replications with a sample size of $T=250$, $N=207$ series, and $N_f=6$ factors.
        \end{tablenotes}
    \end{threeparttable}
\end{table}

\begin{table}[!htbp]
    \centering
    \small
    \setlength{\tabcolsep}{6pt}
    \renewcommand{\arraystretch}{1.1}
    \begin{threeparttable}
        \caption{IV WITHOUT LAGGED SHOCKS ($T=1000$): POINT ESTIMATES AND IV STRENGTH}
        \label{tab:iv-no-lagged-shocks-t1000-estimation}
        \begin{tabular}{@{}lr*{7}{>{\centering\arraybackslash}p{1.6cm}}@{}}
            \toprule
            & & \multicolumn{4}{c}{Method} & \multicolumn{3}{c}{Diff Relative to LP-IV} \\
            \cmidrule(lr){3-6}\cmidrule(l){7-9}
            Statistic & $h$ & LP-IV & aLP-IV & FA-LP-IV & Oracle & aLP-IV & FA-LP-IV & Oracle \\
            \midrule
            \multirow{5}{*}{Bias} & $4$ & $0.00$ & $-0.01$ & $-0.01$ & $-0.01$ & $-70.3\%$ & $-123.0\%$ & $-201.7\%$ \\
             & $8$  & $-0.01$ & $-0.01$ & $-0.01$ & $-0.02$ & $-84.9\%$ & $-110.2\%$ & $-164.0\%$ \\
             & $12$ & $0.00$ & $-0.01$ & $-0.01$ & $-0.01$ & $-168.4\%$ & $-180.4\%$ & $-269.3\%$ \\
             & $16$ & $0.00$ & $0.00$ & $0.00$ & $-0.01$ & $-242.4\%$ & $-236.1\%$ & $-421.4\%$ \\
             & $20$ & $0.01$ & $0.00$ & $0.00$ & $0.00$ & $99.6\%$ & $92.2\%$ & $77.7\%$ \\
            \addlinespace[0.6em]
            \multirow{5}{*}{Std.} & $4$ & $0.05$ & $0.06$ & $0.05$ & $0.05$ & $-3.0\%$ & $5.2\%$ & $6.4\%$ \\
             & $8$  & $0.06$ & $0.06$ & $0.06$ & $0.06$ & $-3.5\%$ & $5.8\%$ & $7.6\%$ \\
             & $12$ & $0.07$ & $0.07$ & $0.06$ & $0.06$ & $-2.9\%$ & $8.2\%$ & $12.1\%$ \\
             & $16$ & $0.07$ & $0.07$ & $0.06$ & $0.06$ & $-0.8\%$ & $6.1\%$ & $10.5\%$ \\
             & $20$ & $0.07$ & $0.07$ & $0.07$ & $0.06$ & $-2.3\%$ & $7.2\%$ & $12.0\%$ \\
            \addlinespace[0.6em]
            \multirow{5}{*}{RMSE} & $4$ & $0.06$ & $0.06$ & $0.05$ & $0.05$ & $-3.6\%$ & $3.8\%$ & $3.7\%$ \\
             & $8$  & $0.06$ & $0.07$ & $0.06$ & $0.06$ & $-4.6\%$ & $4.0\%$ & $4.3\%$ \\
             & $12$ & $0.07$ & $0.07$ & $0.06$ & $0.06$ & $-3.6\%$ & $7.3\%$ & $10.3\%$ \\
             & $16$ & $0.07$ & $0.07$ & $0.06$ & $0.06$ & $-1.0\%$ & $5.9\%$ & $10.0\%$ \\
             & $20$ & $0.07$ & $0.07$ & $0.07$ & $0.06$ & $-1.9\%$ & $7.5\%$ & $12.3\%$ \\
            \addlinespace[0.6em]
            \multirow{5}{*}{$F$-statistic} & $4$ & $136.03$ & $135.65$ & $146.64$ & $158.12$ & $-0.3\%$ & $7.8\%$ & $16.2\%$ \\
             & $8$  & $134.97$ & $133.92$ & $145.51$ & $156.89$ & $-0.8\%$ & $7.8\%$ & $16.2\%$ \\
             & $12$ & $133.80$ & $132.22$ & $144.27$ & $155.55$ & $-1.2\%$ & $7.8\%$ & $16.3\%$ \\
             & $16$ & $132.72$ & $130.56$ & $143.10$ & $154.28$ & $-1.6\%$ & $7.8\%$ & $16.3\%$ \\
             & $20$ & $131.67$ & $128.98$ & $141.98$ & $153.08$ & $-2.0\%$ & $7.8\%$ & $16.3\%$ \\
            \bottomrule
        \end{tabular}
        \begin{tablenotes}[flushleft]
            \footnotesize
            \item \textit{Notes:} The four method columns report bias, standard deviation, root mean squared error, and first-stage $F$-statistics for LP-IV, aLP-IV, FA-LP-IV, and oracle FA-LP-IV, respectively, at horizons $h=4,8,12,16,20$. Oracle FA-LP-IV uses the true factors. The last three columns report percentage reductions in absolute bias, standard deviation, and root mean squared error, and percentage increases in the first-stage $F$-statistic, relative to LP-IV. Positive values indicate improvement. Results are based on 1000 Monte Carlo replications with a sample size of $T=1000$, $N=207$ series, and $N_f=6$ factors.
        \end{tablenotes}
    \end{threeparttable}
\end{table}

\begin{table}[!htbp]
    \centering
    \small
    \setlength{\tabcolsep}{2pt}
    \renewcommand{\arraystretch}{1.1}
    \begin{threeparttable}
        \caption{IV WITHOUT LAGGED SHOCKS ($T=1000$): CI COVERAGE AND LENGTH}
        \label{tab:iv-no-lagged-shocks-t1000-inference}
        \begin{tabular}{@{}lr*{8}{>{\centering\arraybackslash}p{1.6cm}}@{}}
            \toprule
            & & \multicolumn{4}{c}{EHW} & \multicolumn{4}{c}{HAR} \\
            \cmidrule(lr){3-6}\cmidrule(l){7-10}
            Statistic & $h$ & LP-IV & aLP-IV & FA-LP-IV & Oracle & LP-IV & aLP-IV & FA-LP-IV & Oracle \\
            \midrule
            \multirow{5}{*}{Coverage} & $4$ & $95.4$ & $94.5$ & $94.2$ & $93.3$ & $95.1$ & $94.6$ & $93.7$ & $92.8$ \\
             & $8$  & $94.2$ & $93.4$ & $93.4$ & $92.4$ & $93.8$ & $93.9$ & $93.1$ & $92.3$ \\
             & $12$ & $95.0$ & $93.8$ & $93.9$ & $93.4$ & $94.2$ & $93.7$ & $93.9$ & $93.6$ \\
             & $16$ & $94.5$ & $94.1$ & $93.9$ & $94.2$ & $94.2$ & $93.8$ & $93.9$ & $94.0$ \\
             & $20$ & $94.1$ & $93.4$ & $94.3$ & $95.1$ & $93.2$ & $93.1$ & $93.3$ & $93.9$ \\
            \addlinespace[0.6em]
            \multirow{5}{*}{CI length} & $4$ & $0.22$ & $0.22$ & $0.20$ & $0.20$ & $0.22$ & $0.22$ & $0.20$ & $0.20$ \\
             & $8$  & $0.24$ & $0.24$ & $0.22$ & $0.21$ & $0.24$ & $0.24$ & $0.22$ & $0.21$ \\
             & $12$ & $0.25$ & $0.25$ & $0.23$ & $0.22$ & $0.25$ & $0.25$ & $0.23$ & $0.22$ \\
             & $16$ & $0.26$ & $0.26$ & $0.24$ & $0.23$ & $0.26$ & $0.26$ & $0.24$ & $0.23$ \\
             & $20$ & $0.27$ & $0.27$ & $0.25$ & $0.24$ & $0.27$ & $0.27$ & $0.25$ & $0.24$ \\
            \bottomrule
        \end{tabular}
        \begin{tablenotes}[flushleft]
            \footnotesize
            \item \textit{Notes:} The table reports coverage rates and average lengths of nominal $95\%$ confidence intervals for LP-IV, aLP-IV, FA-LP-IV, and oracle FA-LP-IV at horizons $h=4,8,12,16,20$. Oracle FA-LP-IV uses the true factors. The first four method columns use Eicker--Huber--White (EHW) standard errors, and the last four use heteroskedasticity- and autocorrelation-robust (HAR) standard errors. Coverage is reported in percent. Results are based on 1000 Monte Carlo replications with a sample size of $T=1000$, $N=207$ series, and $N_f=6$ factors.
        \end{tablenotes}
    \end{threeparttable}
\end{table}
\clearpage

\section{Application Robustness}
\label{online apx: application robustness}

\begin{figure}[H]
    \centering
    \includegraphics[width=1\linewidth]{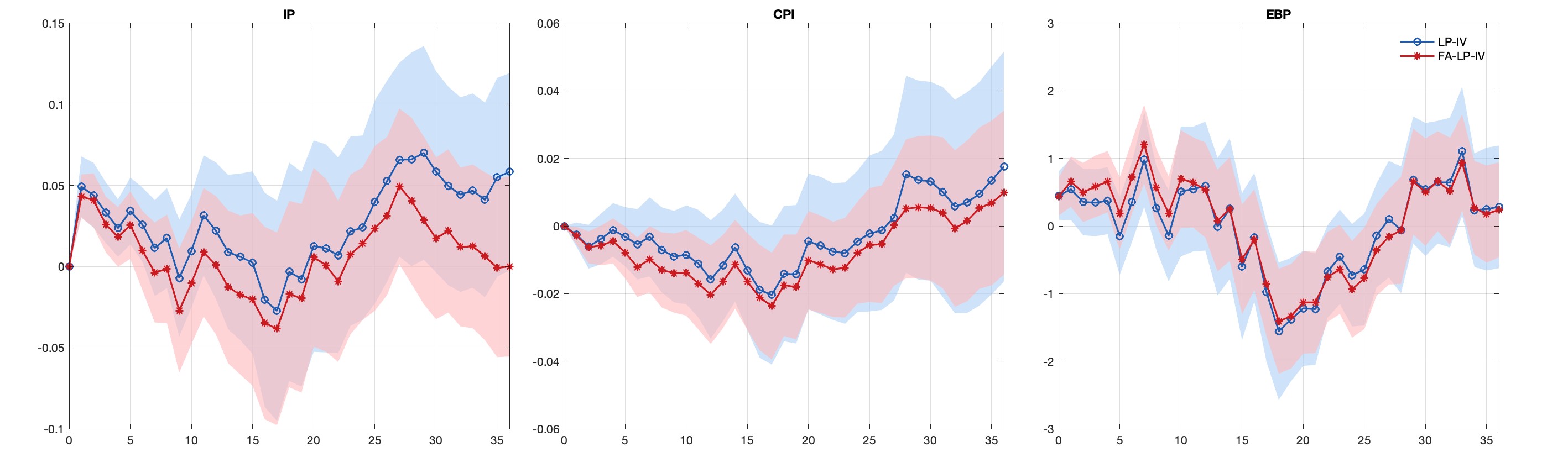}
    \caption{IRFS COMPARISON WITH FEWER FACTORS}
    \label{fig: IRFs_NF4_Nv4}
\end{figure}

\begin{figure}[H]
    \centering
    \includegraphics[width=1\linewidth]{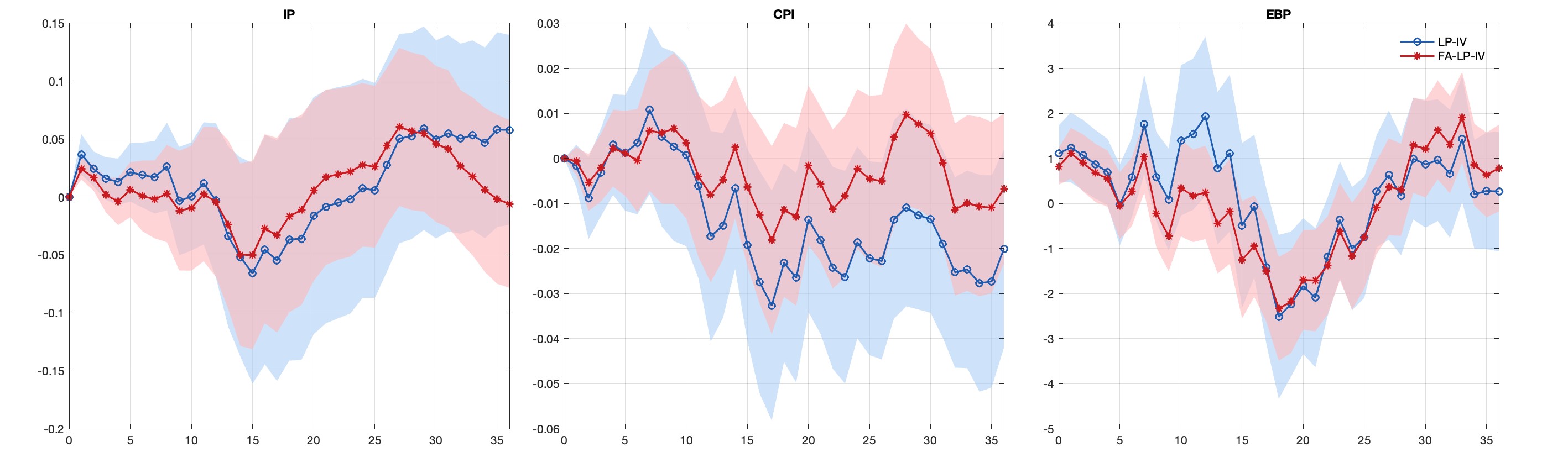}
    \caption{IRFS COMPARISON WITH THE PRE-COVID SAMPLE}
    \label{fig: IRFs_NF4_Nv4_preCOVID}
\end{figure}

\begin{figure}[H]
    \centering
    \includegraphics[width=1\linewidth]{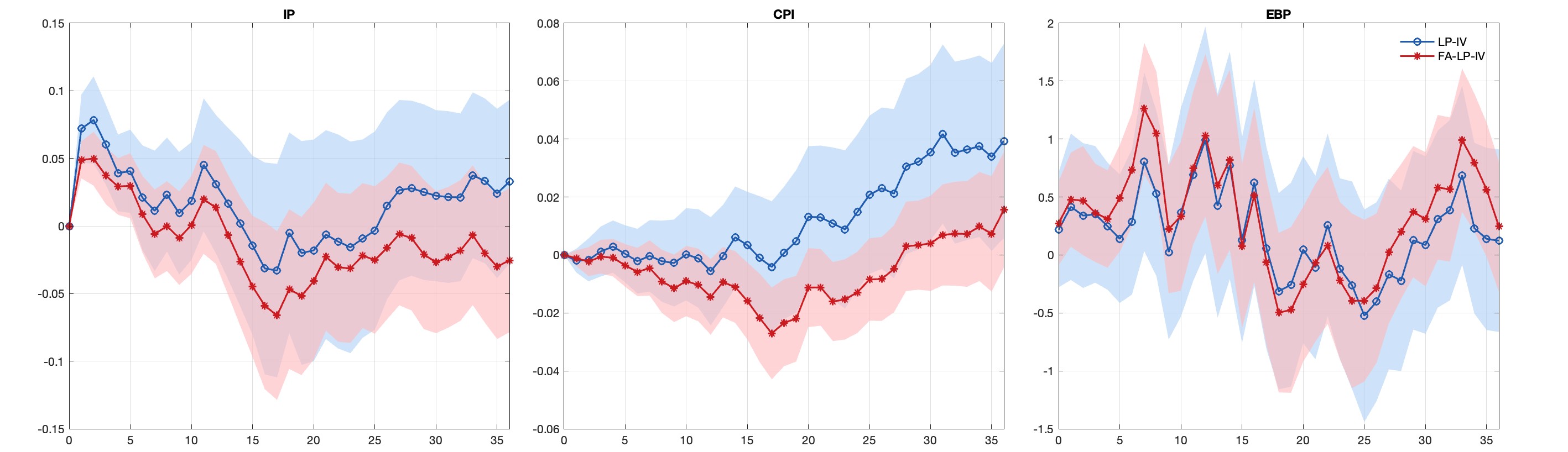}
    \caption{IRFS COMPARISON WITH BS SHOCKS}
    \label{fig: IRFs_NF8_Nv4_BSshocks}
\end{figure}

\begin{table}[!htbp]
    \centering
    \small
    \setlength{\tabcolsep}{2pt}
    \renewcommand{\arraystretch}{1.1}
    \begin{threeparttable}
        \caption{IRFS COMPARISON WITH FEWER FACTORS}
        \label{tab: IRFs_NF4_Nv4}
        \begin{tabular}{@{}lr*{8}{>{\centering\arraybackslash}p{1.6cm}}@{}}
            \toprule
            & & \multicolumn{2}{c}{IRF} & \multicolumn{3}{c}{CI length} & \multicolumn{3}{c}{First-stage $F$-statistic} \\
            \cmidrule(lr){3-4}\cmidrule(lr){5-7}\cmidrule(l){8-10}
            Variable & $h$ & LP-IV & FA-LP-IV & LP-IV & FA-LP-IV & Change & LP-IV & FA-LP-IV & Change \\
            \midrule
            \multirow{7}{*}{IP} & $1$ & $0.049$ & $0.043$ & $0.037$ & $0.027$ & $28.12\%$ & $19.90$ & $22.83$ & $14.75\%$ \\
             & $6$ & $0.026$ & $0.010$ & $0.046$ & $0.049$ & $-6.88\%$ & $19.28$ & $21.55$ & $11.80\%$ \\
             & $12$ & $0.022$ & $0.001$ & $0.084$ & $0.085$ & $-1.13\%$ & $19.40$ & $20.67$ & $6.58\%$ \\
             & $18$ & $-0.003$ & $-0.017$ & $0.135$ & $0.115$ & $14.60\%$ & $18.07$ & $19.64$ & $8.69\%$ \\
             & $24$ & $0.024$ & $0.014$ & $0.114$ & $0.094$ & $17.17\%$ & $20.04$ & $21.67$ & $8.16\%$ \\
             & $30$ & $0.058$ & $0.017$ & $0.124$ & $0.100$ & $19.57\%$ & $14.02$ & $16.35$ & $16.64\%$ \\
             & $36$ & $0.058$ & $0.000$ & $0.122$ & $0.111$ & $8.67\%$ & $13.60$ & $16.14$ & $18.67\%$ \\
            \addlinespace[0.6em]
            \multirow{7}{*}{CPI} & $1$ & $-0.003$ & $-0.003$ & $0.007$ & $0.005$ & $27.63\%$ & $19.90$ & $22.52$ & $13.18\%$ \\
             & $6$ & $-0.005$ & $-0.012$ & $0.021$ & $0.018$ & $15.47\%$ & $19.28$ & $21.82$ & $13.17\%$ \\
             & $12$ & $-0.016$ & $-0.020$ & $0.035$ & $0.029$ & $16.72\%$ & $19.40$ & $21.33$ & $9.96\%$ \\
             & $18$ & $-0.014$ & $-0.018$ & $0.040$ & $0.030$ & $24.94\%$ & $18.07$ & $20.01$ & $10.74\%$ \\
             & $24$ & $-0.005$ & $-0.008$ & $0.042$ & $0.030$ & $28.06\%$ & $20.04$ & $22.14$ & $10.50\%$ \\
             & $30$ & $0.013$ & $0.005$ & $0.059$ & $0.043$ & $27.10\%$ & $14.02$ & $17.24$ & $23.00\%$ \\
             & $36$ & $0.018$ & $0.010$ & $0.068$ & $0.049$ & $28.63\%$ & $13.60$ & $17.21$ & $26.51\%$ \\
            \addlinespace[0.6em]
            \multirow{7}{*}{EBP} & $1$ & $0.543$ & $0.655$ & $0.906$ & $0.741$ & $18.18\%$ & $19.90$ & $26.62$ & $33.80\%$ \\
             & $6$ & $0.356$ & $0.724$ & $1.183$ & $1.084$ & $8.40\%$ & $19.28$ & $26.03$ & $35.01\%$ \\
             & $12$ & $0.590$ & $0.531$ & $1.907$ & $1.405$ & $26.32\%$ & $19.40$ & $25.33$ & $30.60\%$ \\
             & $18$ & $-1.556$ & $-1.408$ & $2.031$ & $1.553$ & $23.52\%$ & $18.07$ & $24.15$ & $33.65\%$ \\
             & $24$ & $-0.728$ & $-0.936$ & $1.516$ & $1.430$ & $5.64\%$ & $20.04$ & $27.29$ & $36.21\%$ \\
             & $30$ & $0.540$ & $0.501$ & $1.967$ & $1.586$ & $19.38\%$ & $14.02$ & $19.35$ & $38.04\%$ \\
             & $36$ & $0.282$ & $0.239$ & $1.814$ & $1.411$ & $22.26\%$ & $13.60$ & $18.36$ & $34.98\%$ \\
            \bottomrule
        \end{tabular}
        \begin{tablenotes}[flushleft]
            \footnotesize
            \item \textit{Notes:} IRF denotes the estimated impulse response, and CI length denotes length of $68\%$ confidence interval. Changes in CI length are percentage reductions relative to LP-IV. Changes in the first-stage $F$-statistic are percentage increases relative to LP-IV. Positive changes indicate shorter confidence intervals or higher $F$-statistics.
        \end{tablenotes}
    \end{threeparttable}
\end{table}

\begin{table}[!htbp]
    \centering
    \small
    \setlength{\tabcolsep}{2pt}
    \renewcommand{\arraystretch}{1.1}
    \begin{threeparttable}
        \caption{IRFS COMPARISON WITH THE PRE-COVID SAMPLE}
        \label{tab: IRFs_NF4_Nv4_preCOVID}
        \begin{tabular}{@{}lr*{8}{>{\centering\arraybackslash}p{1.6cm}}@{}}
            \toprule
            & & \multicolumn{2}{c}{IRF} & \multicolumn{3}{c}{CI length} & \multicolumn{3}{c}{First-stage $F$-statistic} \\
            \cmidrule(lr){3-4}\cmidrule(lr){5-7}\cmidrule(l){8-10}
            Variable & $h$ & LP-IV & FA-LP-IV & LP-IV & FA-LP-IV & Change & LP-IV & FA-LP-IV & Change \\
            \midrule
            \multirow{7}{*}{IP} & $1$ & $0.037$ & $0.024$ & $0.035$ & $0.018$ & $47.08\%$ & $8.58$ & $12.10$ & $41.11\%$ \\
             & $6$ & $0.019$ & $0.001$ & $0.056$ & $0.061$ & $-8.80\%$ & $8.29$ & $11.03$ & $33.03\%$ \\
             & $12$ & $-0.003$ & $-0.004$ & $0.133$ & $0.129$ & $3.05\%$ & $7.32$ & $9.53$ & $30.30\%$ \\
             & $18$ & $-0.037$ & $-0.017$ & $0.209$ & $0.166$ & $20.84\%$ & $7.13$ & $9.56$ & $33.97\%$ \\
             & $24$ & $0.008$ & $0.028$ & $0.189$ & $0.141$ & $25.41\%$ & $7.10$ & $9.49$ & $33.77\%$ \\
             & $30$ & $0.050$ & $0.046$ & $0.171$ & $0.134$ & $21.40\%$ & $6.92$ & $9.20$ & $32.94\%$ \\
             & $36$ & $0.058$ & $-0.006$ & $0.164$ & $0.145$ & $11.76\%$ & $6.78$ & $9.08$ & $34.01\%$ \\
            \addlinespace[0.6em]
            \multirow{7}{*}{CPI} & $1$ & $-0.002$ & $-0.001$ & $0.009$ & $0.006$ & $34.02\%$ & $8.58$ & $11.86$ & $38.32\%$ \\
             & $6$ & $0.003$ & $-0.001$ & $0.032$ & $0.023$ & $27.64\%$ & $8.29$ & $11.00$ & $32.63\%$ \\
             & $12$ & $-0.017$ & $-0.008$ & $0.047$ & $0.039$ & $16.98\%$ & $7.32$ & $9.25$ & $26.39\%$ \\
             & $18$ & $-0.023$ & $-0.011$ & $0.044$ & $0.039$ & $12.61\%$ & $7.13$ & $9.06$ & $27.06\%$ \\
             & $24$ & $-0.019$ & $-0.002$ & $0.043$ & $0.035$ & $17.00\%$ & $7.10$ & $8.72$ & $22.89\%$ \\
             & $30$ & $-0.013$ & $0.006$ & $0.042$ & $0.037$ & $10.16\%$ & $6.92$ & $8.45$ & $22.09\%$ \\
             & $36$ & $-0.020$ & $-0.007$ & $0.044$ & $0.033$ & $24.29\%$ & $6.78$ & $8.80$ & $29.93\%$ \\
            \addlinespace[0.6em]
            \multirow{7}{*}{EBP} & $1$ & $1.240$ & $1.111$ & $1.549$ & $1.128$ & $27.22\%$ & $8.58$ & $13.38$ & $56.06\%$ \\
             & $6$ & $0.580$ & $0.261$ & $1.757$ & $1.517$ & $13.65\%$ & $8.29$ & $12.53$ & $51.13\%$ \\
             & $12$ & $1.935$ & $0.243$ & $3.540$ & $2.070$ & $41.53\%$ & $7.32$ & $11.24$ & $53.57\%$ \\
             & $18$ & $-2.516$ & $-2.337$ & $3.641$ & $2.302$ & $36.78\%$ & $7.13$ & $11.26$ & $57.91\%$ \\
             & $24$ & $-1.004$ & $-1.172$ & $2.735$ & $2.377$ & $13.11\%$ & $7.10$ & $11.02$ & $55.35\%$ \\
             & $30$ & $0.869$ & $1.214$ & $2.811$ & $2.167$ & $22.90\%$ & $6.92$ & $10.62$ & $53.46\%$ \\
             & $36$ & $0.266$ & $0.783$ & $2.650$ & $1.926$ & $27.33\%$ & $6.78$ & $10.37$ & $53.07\%$ \\
            \bottomrule
        \end{tabular}
        \begin{tablenotes}[flushleft]
            \footnotesize
            \item \textit{Notes:} IRF denotes the estimated impulse response, and CI length denotes length of $68\%$ confidence interval. Changes in CI length are percentage reductions relative to LP-IV. Changes in the first-stage $F$-statistic are percentage increases relative to LP-IV. Positive changes indicate shorter confidence intervals or higher $F$-statistics.
        \end{tablenotes}
    \end{threeparttable}
\end{table}

\begin{table}[!htbp]
    \centering
    \small
    \setlength{\tabcolsep}{2pt}
    \renewcommand{\arraystretch}{1.1}
    \begin{threeparttable}
        \caption{IRFS COMPARISON WITH BS SHOCKS}
        \label{tab: IRFs_NF8_Nv4_BSshocks}
        \begin{tabular}{@{}lr*{8}{>{\centering\arraybackslash}p{1.6cm}}@{}}
            \toprule
            & & \multicolumn{2}{c}{IRF} & \multicolumn{3}{c}{CI length} & \multicolumn{3}{c}{First-stage $F$-statistic} \\
            \cmidrule(lr){3-4}\cmidrule(lr){5-7}\cmidrule(l){8-10}
            Variable & $h$ & LP-IV & FA-LP-IV & LP-IV & FA-LP-IV & Change & LP-IV & FA-LP-IV & Change \\
            \midrule
            \multirow{7}{*}{IP} & $1$ & $0.072$ & $0.049$ & $0.050$ & $0.027$ & $45.41\%$ & $22.81$ & $22.62$ & $-0.81\%$ \\
             & $6$ & $0.021$ & $0.009$ & $0.077$ & $0.057$ & $26.60\%$ & $22.47$ & $22.90$ & $1.92\%$ \\
             & $12$ & $0.031$ & $0.014$ & $0.102$ & $0.083$ & $18.48\%$ & $19.46$ & $19.95$ & $2.54\%$ \\
             & $18$ & $-0.005$ & $-0.047$ & $0.148$ & $0.118$ & $20.47\%$ & $18.17$ & $17.13$ & $-5.73\%$ \\
             & $24$ & $-0.009$ & $-0.022$ & $0.147$ & $0.107$ & $26.98\%$ & $15.55$ & $18.58$ & $19.45\%$ \\
             & $30$ & $0.022$ & $-0.027$ & $0.127$ & $0.105$ & $17.06\%$ & $15.39$ & $18.80$ & $22.15\%$ \\
             & $36$ & $0.033$ & $-0.025$ & $0.121$ & $0.106$ & $12.03\%$ & $14.77$ & $18.78$ & $27.16\%$ \\
            \addlinespace[0.6em]
            \multirow{7}{*}{CPI} & $1$ & $-0.002$ & $-0.001$ & $0.008$ & $0.005$ & $33.71\%$ & $22.81$ & $21.68$ & $-4.92\%$ \\
             & $6$ & $-0.002$ & $-0.006$ & $0.022$ & $0.017$ & $25.35\%$ & $22.47$ & $21.82$ & $-2.90\%$ \\
             & $12$ & $-0.006$ & $-0.014$ & $0.037$ & $0.026$ & $30.03\%$ & $19.46$ & $19.15$ & $-1.58\%$ \\
             & $18$ & $0.001$ & $-0.023$ & $0.046$ & $0.030$ & $34.43\%$ & $18.17$ & $17.22$ & $-5.23\%$ \\
             & $24$ & $0.015$ & $-0.013$ & $0.054$ & $0.028$ & $47.60\%$ & $15.55$ & $19.26$ & $23.82\%$ \\
             & $30$ & $0.035$ & $0.004$ & $0.061$ & $0.033$ & $45.79\%$ & $15.39$ & $19.00$ & $23.45\%$ \\
             & $36$ & $0.039$ & $0.016$ & $0.067$ & $0.040$ & $40.44\%$ & $14.77$ & $17.48$ & $18.34\%$ \\
            \addlinespace[0.6em]
            \multirow{7}{*}{EBP} & $1$ & $0.416$ & $0.478$ & $1.263$ & $0.813$ & $35.63\%$ & $22.81$ & $25.19$ & $10.45\%$ \\
             & $6$ & $0.286$ & $0.734$ & $1.255$ & $0.979$ & $22.04\%$ & $22.47$ & $25.78$ & $14.74\%$ \\
             & $12$ & $0.992$ & $1.032$ & $1.956$ & $1.403$ & $28.30\%$ & $19.46$ & $22.55$ & $15.86\%$ \\
             & $18$ & $-0.313$ & $-0.498$ & $1.694$ & $1.376$ & $18.76\%$ & $18.17$ & $20.56$ & $13.14\%$ \\
             & $24$ & $-0.262$ & $-0.395$ & $1.793$ & $1.506$ & $16.00\%$ & $15.55$ & $22.39$ & $44.01\%$ \\
             & $30$ & $0.086$ & $0.308$ & $1.533$ & $1.157$ & $24.53\%$ & $15.39$ & $22.30$ & $44.85\%$ \\
             & $36$ & $0.124$ & $0.245$ & $1.575$ & $1.122$ & $28.76\%$ & $14.77$ & $20.56$ & $39.20\%$ \\
            \bottomrule
        \end{tabular}
        \begin{tablenotes}[flushleft]
            \footnotesize
            \item \textit{Notes:} IRF denotes the estimated impulse response, and CI length denotes length of $68\%$ confidence interval. Changes in CI length are percentage reductions relative to LP-IV. Changes in the first-stage $F$-statistic are percentage increases relative to LP-IV. Positive changes indicate shorter confidence intervals or higher $F$-statistics.
        \end{tablenotes}
    \end{threeparttable}
\end{table}

\end{document}